\documentclass[a4paper,11pt]{article}

\usepackage{jheppub}

\usepackage{amsmath}
\usepackage{amsfonts}
\usepackage{amssymb}

\usepackage{graphicx}
\usepackage{float}
\usepackage{multicol}
\usepackage{xcolor}

\usepackage{tcilatex}
\input{tcilatex}

\hypersetup{
    colorlinks=true,
    citecolor=blue,
    filecolor=blue,
    linkcolor=blue,
    urlcolor=blue
}

\title{
From Lie Superalgebra Root Lattices to
\newline
Generalized Narain-Chern-Simons Theory
}

\author[]{ \qquad El Hassan Saidi }

\affiliation[a]{
LPHE-MS, Science Faculty,
Mohammed V University in Rabat, Morocco
}

\affiliation[b]{
Centre of Physics and Mathematics (CPM), Morocco
}

\affiliation[c]{
Hassan II Academy of Science and Technology,
Kingdom of Morocco
}

\emailAdd{esaidi@um5r.ac.ma}

\abstract{
Using structural properties of finite-dimensional Lie superalgebras, we
develop a systematic construction of Narain lattices $\Lambda _{r,r}$ and
their generalized extensions $\Lambda _{p,q}$, with $p\neq q$, in terms of
root and weight lattices associated with the super $\mathfrak{gl}(p|q)$. The
construction provides an algebraic framework for realizing integral lattices
equipped with non-degenerate symmetric bilinear forms of signature (p,q).
We illustrate the approach through two applications. The first concerns
realizations of Narain-Chern-Simons theory on solid torus with Abelian gauge symmetry $%
U(1)_{L}^{r}\times U(1)_{R}^{r}$, associated with the balanced lattice $%
\Lambda _{r,r}$. The second extends this framework to generalized
Narain-Chern-Simons theories with gauge symmetry $U(1)_{L}^{r}\times
U(1)_{R}^{r}\times U(1)_{\mathrm{extra}}^{\nu }$, where $\nu =|p-q|$
characterizes the signature imbalance. This extension provides a natural
setting for investigating the interplay between Lie superalgebra lattices,
Abelian Chern-Simons theory on solid handlebodies, and chiral boundary
degrees of freedom.
}


\begin{document}

\maketitle



\section{Introduction}

\label{sec:Narain-solid-torus}

A generalized Narain lattice, denoted by $\Lambda _{\mathrm{gen\text{-}Narain%
}}$ or, more explicitly, by $\Lambda _{p,q}$, is an integral lattice
equipped with a non-degenerate, symmetric, integer-valued bilinear form $K$
of signature $(p,q)$ \textrm{\cite{1A}-\cite{1F}}; see also the foundational
works \textrm{\cite{1}-\cite{7}}. The difference between the numbers of
positive and negative directions,
\begin{equation}
\nu =p-q
\end{equation}%
defines an integer-valued signature index, which admits several possible
mathematical and physical interpretations. From a physical perspective, if
the positive- and negative-signature directions correspond, respectively, to
the left- and right-moving chiral sectors of the associated boundary theory,
this signature imbalance can be identified with the difference between the
left- and right-moving central charges: $c_{L}-c_{R}=\nu .$ In the present
study, we interpret $\nu $ as an anomalous index characterizing the
imbalance between the positive- and negative-signature sectors of the
associated boundary theory. This interpretation provides a useful framework
for investigating the possible connections between the arithmetic properties
of generalized Narain lattices, the topology of the bulk Chern-Simons
theory, and the chiral properties of the boundary degrees of freedom.

\textrm{The conventional Narain lattice}, denoted by $\Lambda _{\mathrm{%
Narain}}=\Lambda _{r,r}$, is recovered in the balanced limit $p=q=r,$ $\nu
=0.$ It is an even, unimodular lattice of signature $(r,r)$. These three
defining properties can be expressed in terms of its Gram matrix $K_{IJ}$ as
follows:%
\begin{equation}
\begin{tabular}{lll}
{\small Integrality} & $\text{:}$ & $K_{IJ}\in \mathbb{Z}$ \\
{\small Unimodularity} & $\text{:}$ & $\left \vert \det K\right \vert =1$ \\
{\small Evenness} & $\text{:}$ & $x^{T}Kx\in 2\mathbb{Z}\quad ,\quad x\in
\Lambda _{r,r}$%
\end{tabular}
\label{ob}
\end{equation}%
Together, these conditions characterize the familiar even self-dual Narain
lattice underlying toroidal compactifications and their associated conformal
field theories (CFTs) \textrm{\cite{8,9,10}}. It is important, however, to
distinguish integrality, unimodularity and evenness, since these are
independent requirements. In particular, an integral unimodular lattice need
not be even. A simple example is the one-dimensional lattice with Gram
matrix $K=(1)$, which is unimodular but odd. This elementary example will
reappear naturally in our construction of lattices associated with the $%
\mathfrak{gl}(\mathrm{1|0})$ and $\mathfrak{gl}(\mathrm{0|1})$ sectors.

Since the terminology "generalized Narain lattice" is not associated with a
unique mathematical definition, we introduce in this work a particular
family of extended indefinite lattices, which we call \emph{Super Narain
Lattices}. Our construction is based on integral quadratic forms of
signature $(p,q)$, with $p+q=N$, and is designed to incorporate a balanced
Narain sector as a distinguished sublattice. More precisely, we consider a
symmetric block decomposition of the full Gram matrix,%
\begin{equation}
\mathcal{K}=\left(
\begin{array}{cc}
K & M \\
M^{T} & L%
\end{array}%
\right) \quad ,\quad \det \mathcal{K}=\pm \det \left( L-MK^{-1}M^{T}\right)
\label{obey}
\end{equation}%
where $K$ is the Gram matrix of a non-degenerate balanced sublattice $%
\Lambda _{r,r}$, while $L$ and $M$ describe the additional directions and
their couplings to the balanced sector. The balanced block is required to
satisfy (\ref{ob}).

The full lattice, on the other hand, is required to be integral and
non-degenerate but is not necessarily unimodular or even. The \textrm{%
relation} (\ref{obey}) provides a useful criterion for examining the
unimodularity of the extended lattice. In particular, the full lattice can
be non-unimodular even when its balanced Narain sublattice is even and
unimodular. We shall refer to the resulting family of integral indefinite
lattices as \emph{Super Narain Lattices} because, as we demonstrate
throughout this work, their algebraic realization can be constructed from
root and weight lattices associated with finite-dimensional Lie
superalgebras \textrm{\cite{11}-\cite{14}} of the type
\begin{equation}
\mathfrak{gl}(p|q)\quad ,\quad p,q\in \mathbb{Z}_{>0}\quad ,\quad p+q=N
\label{glN}
\end{equation}%
This construction provides an algebraic route towards extending the
conventional Narain lattice framework beyond the balanced signature $(r,r)$,
while keeping track of the arithmetic properties of the underlying quadratic
forms.

\textrm{As a basic illustration,} consider the rank-two hyperbolic lattice $%
\Lambda _{1,1}$, whose Gram matrix is%
\begin{equation}
U=%
\begin{pmatrix}
0 & 1 \\
1 & 0%
\end{pmatrix}%
\quad ,\quad \det U=-1
\end{equation}%
This lattice is even, unimodular and of signature $(1,1)$. Within our
algebraic construction, it admits a realization in terms of the root lattice
associated with the semisimple $\mathfrak{gl}(1|1)$; or the simple Lie
superalgebra $\mathfrak{sl}(2|1)$, equivalently $\mathfrak{sl}(1|2)$, for a
suitable choice of simple-root system and normalization of the invariant
bilinear form. In particular, one can choose two isotropic odd simple roots,
$\mathbf{\alpha }_{1}$ and $\mathbf{\alpha }_{2}$, satisfying $\langle
\mathbf{\alpha }_{I},\mathbf{\alpha }_{I}\rangle =0$ and $\langle \mathbf{%
\alpha }_{1},\mathbf{\alpha }_{2}\rangle =1,$ their intersection matrix is
precisely
\begin{equation}
\langle \mathbf{\alpha }_{I},\mathbf{\alpha }_{J}\rangle =U\quad
\Leftrightarrow \quad U=K_{\mathrm{sl(2|1)}}\quad \text{\ or }\quad U=K_{%
\mathrm{gl(1|1)}}  \label{9}
\end{equation}%
Thus, the simplest even self-dual Narain lattice can already be interpreted
in terms of the root-lattice structure of a Lie superalgebra. This example
provides a natural starting point for the higher-rank constructions
developed below.

\textrm{From the viewpoint of topological field theory}, the proposed
extension admits a description in terms of an Abelian Chern-Simons (CS)
gauge theory defined on a compact three-dimensional manifold $M_{3}$ with a
nontrivial boundary $\partial M_{3}$. The gauge group is $U(1)_{R}^{p}\times
U(1)_{L}^{q}$, with the gauge fields organized into positive- and
negative-signature sectors according to the inertia of the quadratic form.
The topological data are encoded in the integral, non-degenerate CS level
matrix $\mathcal{K}_{IJ}$, which couples the Abelian gauge potentials $A^{I}$
and their field strengths $F^{I}=dA^{I}$ through the action \textrm{\cite{15}%
-\cite{16B}}:
\begin{equation}
\mathcal{S}_{\mathrm{CS}}=\frac{1}{4\pi }\int_{M_{3}}\mathcal{K}%
_{IJ}A^{I}\wedge dA^{J}\quad ,\quad \mathcal{K}_{IJ}\in \mathbb{Z}\quad
,\quad \det \mathcal{K}\neq 0  \label{sc}
\end{equation}%
For an even level matrix, this theory admits a bosonic definition without
requiring a choice of spin structure. Odd integral level matrices instead
lead, in general, to spin Chern-Simons theories. This distinction is
particularly relevant to the superalgebraic constructions considered in this
paper.

\textrm{The bulk-boundary correspondence} provides the physical link between
the three- dimensional CS theory and the two-dimensional boundary dynamics
\textrm{\cite{17}-\cite{18A}}. In the presence of a boundary, the variation
of the bulk action produces boundary contributions involving the gauge
potentials $A$ and their variations $\delta A$. The choice of boundary
conditions, together with the appropriate boundary terms, determines the
resulting edge dynamics. In particular, the CS matrix $\mathcal{K}$ controls
the quadratic form of the boundary chiral bosons and determines the
signature of their propagation. For a boundary theory without additional
counter- propagating sectors, the net chiral central charge is consequently
governed by the signature of the bulk matrix \textrm{\cite{19,20}}:
\begin{equation}
c_{L}-c_{R}=\func{sign}(\mathcal{K})=p-q=\nu  \label{ci}
\end{equation}%
This conformal field theory relation provides the physical interpretation of
the signature index introduced above.

\textrm{The construction developed in this paper has been also motivated by
recent progress in the study of Narain} CFTs, code-based lattice
constructions and their three-dimensional topological realizations. In
particular, the relation between additive codes, even self-dual lattices and
Narain CFTs has led to new algebraic constructions and a systematic
investigation of their spectral and modular properties \textrm{\cite%
{21,22,23,4}}. More recently, the holographic description of Narain CFT
ensembles \textrm{\cite{5,6}}, \textrm{\cite{23A}-\cite{23G}} has
established a direct connection between these theories and Abelian
Chern-Simons theories defined on three-dimensional handlebodies \textrm{\cite%
{5}}. Related investigations have further explored discrete gauging,
fermionization and the role of topological field theories in describing
Narain CFTs and their code-based generalizations \textrm{\cite{6,7,8}. }%
Furthermore, algebraic constructions based on root and weight lattices
provide a complementary approach to realizing code-based Narain conformal
field theories \textrm{\cite{9}}. These developments emphasize the
importance of identifying new algebraic structures capable of generating
lattice CFTs and their associated bulk topological theories.

\textrm{The present work }investigates the use of Lie superalgebra root and
weight lattices as a constructive framework for generalized
Narain-Chern-Simons theories. We develop explicit realizations of the
relevant integral quadratic forms in terms of the superalgebras $\mathfrak{gl%
}(p|q)$, paying particular attention to their simple-root systems, Gram
matrices, signatures, determinants and integral properties. We also examine
the corresponding boundary descriptions and their chiral bosonic degrees of
freedom. The objective is to establish a systematic algebraic connection
between Lie superalgebra lattices, indefinite quadratic forms and
three-dimensional Abelian CS theories, extending the conventional balanced
Narain construction to a broader class of lattice models.

\textrm{The paper is organized} as follows. \textrm{In Sections} \textbf{\ref%
{sec:2} }and\textbf{\  \ref{sec:3}}, we introduce the indefinite hypercubic
lattices $\mathbb{Z}^{p,q}$ and investigate their relevant sublattices and
their relations with the root-lattice structures of $\mathfrak{gl}(p|q)$. We
also discuss the limiting Euclidean cases obtained when either $p=0$ or $q=0$%
. In Section \textbf{\ref{sec:4}}, we develop explicit constructions based
on the superalgebra $\mathfrak{gl}(2|1)$, examining its simple-root systems
and associated quadratic forms. Section \textbf{\ref{sec:5}} presents the
first application, namely the superalgebraic realization of
Narain-Chern-Simons theory in the balanced setting. Section \textbf{\ref%
{sec:6}} is devoted to a second application, in which we extend the
construction to generalized Narain-Chern-Simons theories with non-balanced
signatures. Finally, Section \textbf{\ref{sec:7}} summarizes our results and
discusses possible extensions.

\section{Lattices and Finite Dimensional Lie Superalgebras}

\label{sec:2}

In this section, we investigate the properties of the hyperbolic-like
lattices $\mathbb{Z}^{p,q}$, with $p+q=N$, and construct distinguished
sublattices associated with the root and weight lattices of the general
linear Lie superalgebras
\begin{equation}
\mathfrak{gl}(p|q)\quad ,\quad \text{rank}\mathfrak{g}=p+q\quad ,\quad \dim
\mathfrak{g}=\left( p+q\right) ^{2}
\end{equation}%
These lattices provide an algebraic framework for describing integral
bilinear forms with both positive and negative signatures.\newline
For completeness, we consider the family of integral hypercubic lattices $%
\mathbb{Z}^{N}$, equipped with either Euclidean or indefinite bilinear
pairing forms. Our main objective is to establish the connection between
their Gram matrices and the root and weight structures of finite-dimensional
Lie superalgebras.
\begin{figure}[tbph]
\begin{center}
\includegraphics[width=8cm]{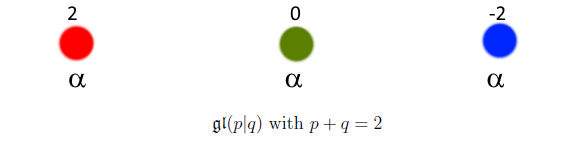}
\end{center}
\par
\vspace{-0.5cm}
\caption{Gram matrices $\langle \protect \alpha _{I},\protect \alpha %
_{J}\rangle $ constructed from the super Dynkin diagrams of $\mathfrak{sl}%
(p|q)$, with $p+q=2$. For this case, we also consider $\mathfrak{gl}(1|1)$,
whose central extension and lattice realization allow us to formulate a
non-degenerate integral pairing given by the Figure \textbf{\protect \ref%
{super0}}.}
\label{231A}
\end{figure}

\subsection{Gram Matrices from the Lie superalgebra $\mathfrak{gl}(p|q)$}

\begin{figure}[tbph]
\begin{center}
\includegraphics[width=12cm]{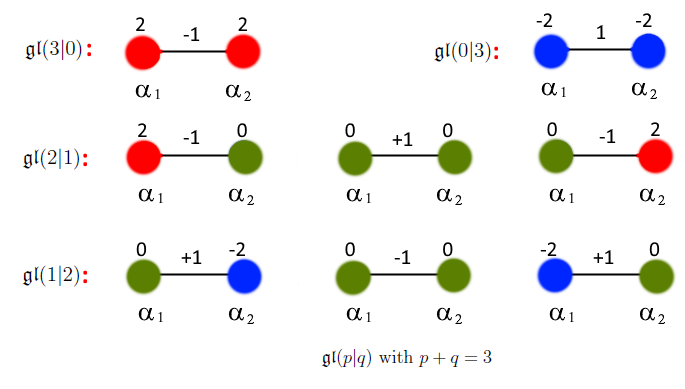}
\end{center}
\par
\vspace{-0.5cm}
\caption{Gram matrices $\langle \protect \alpha _{I},\protect \alpha %
_{J}\rangle $ constructed from the super Dynkin diagrams of $\mathfrak{sl}%
(p|q)$, with $p+q=3$. Quite similar\ super diagrams can be drawn for Lie
superalgebras $\mathfrak{gl}(p|q)$ with $p+q=N\geq 4.$}
\label{231B}
\end{figure}

To make the construction explicit, we begin with the lowest-dimensional
examples, namely, lattices of ranks $N=2$ and $N=3$. We construct the Gram
matrices $K_{IJ}$ associated with the hyperbolic-like lattices $\mathbb{Z}%
^{p,q}$ from the simple-root systems $\{ \alpha _{I}\}$ of the corresponding
Lie superalgebras $\mathfrak{gl}(p|q)$. In terms of these roots, the Gram
matrices are defined by
\begin{equation}
K_{IJ}=\left \langle \mathbf{\alpha }_{I},\mathbf{\alpha }_{J}\right \rangle
\quad ,\quad \mathbf{\alpha }_{I}\equiv \mathbf{\alpha }_{I}^{\mathfrak{gl}%
{\small p|q}}\quad ,\quad K_{IJ}=K_{IJ}^{\mathfrak{gl}{\small p|q}}
\end{equation}%
In our study, we distinguish between the Gram matrix $K_{IJ}=\left \langle
\mathbf{\alpha }_{I},\mathbf{\alpha }_{J}\right \rangle $ and the usual
Cartan matrix $C_{IJ}^{\text{Cartan}}=\frac{2}{\left \langle \mathbf{\alpha }%
_{I},\mathbf{\alpha }_{I}\right \rangle }\left \langle \mathbf{\alpha }_{I},%
\mathbf{\alpha }_{J}\right \rangle $ given by the pairing of the roots $%
\mathbf{\alpha }_{J}$ and the coroots $\mathbf{\alpha }_{I}^{\vee }=\frac{2}{%
\left \langle \mathbf{\alpha }_{I},\mathbf{\alpha }_{I}\right \rangle }\mathbf{%
\alpha }_{I}.$\newline
The resulting Gram matrices are integral and symmetric with respect to the chosen
invariant bilinear pairing. Their entries can be read from the corresponding
super Dynkin diagrams of $\mathfrak{gl}(p|q)$, illustrated in the Figures~%
\textbf{\ref{231A}} and\textbf{\  \ref{231B}}.
Although the Lie superalgebras $\mathfrak{gl}(p|q)$ generalize the ordinary
general linear Lie algebras $\mathfrak{gl}(n)$, they possess characteristic
algebraic properties that distinguish them from their purely bosonic
counterparts. In particular, their root systems exhibit the following
features:

\begin{itemize}
\item Two classes of simple roots distinguished by parity and algebraic
length (norm) as given below: \newline
\textbf{(i)} Even simple roots $\mathbf{\beta }$ with partity $p(\mathbf{%
\beta })=0$ and positive definite algebraic length, $\left \langle \mathbf{%
\beta },\mathbf{\beta }\right \rangle >0$. \newline
\textbf{(ii) }Odd simple roots $\mathbf{\gamma }$ with odd partity $p(%
\mathbf{\gamma })=1$ and negative algebraic length $\left \langle \mathbf{%
\gamma },\mathbf{\gamma }\right \rangle \leq 0$. The parity classification
extends naturally to composite roots and is determined by addition modulo
two. For example $\mathbf{\gamma }_{1}+\mathbf{\gamma }_{2}$ is even whereas
$\mathbf{\gamma }+\mathbf{\beta }$ has an odd parity.

\item The above odd simple roots $\mathbf{\gamma }$ can be further
distinguished according to their algebraic lengths: \newline
(\textbf{i}) the subclass of isotropic\ odd roots $\mathbf{\gamma }^{\prime
} $ having zero algebraic lengths, $\left \langle \mathbf{\gamma }^{\prime },%
\mathbf{\gamma }^{\prime }\right \rangle =0$; and \newline
(\textbf{ii}) the subclass of non isotropic\ odd roots $\mathbf{\gamma }%
^{\prime \prime }$ having negative definite algebraic lengths, $%
\left
\langle \mathbf{\gamma }^{\prime \prime },\mathbf{\gamma }^{\prime
\prime }\right \rangle <0.$

\item Several super Dynkin-like diagrams; generally speaking $p+q+1$ super
Dynkin-like diagrams up to automorphisms. For the illustration, in the
Figures~\textbf{\ref{231A}} and\textbf{\  \ref{231B}, }we have given:\newline
\textbf{(i)} The 3 super diagrams of the simple $\mathfrak{sl}(p|q)$ with $%
p+q=2.$ The three different values of the algebraic lengths of the simple
nodes of the 3 super diagrams are given by the colors red for the $\mathbf{%
\beta }$-type, green for the $\mathbf{\gamma }^{\prime }$-type and blue for
the $\mathbf{\gamma }^{\prime \prime }$-type.\newline
\textbf{(ii)} The 8 super diagrams of the simple $\mathfrak{sl}(p|q)$ with $%
p+q=3;$ each having two colored nodes. Because of the discrete symmetry $%
p\leftrightarrow q$ (red $\leftrightarrow $ blue) in the relation $p+q=3,$
some of these super diagrams are related by automorphisms.
\end{itemize}

The construction developed here for $p+q=2$ and $p+q=3$ extends naturally to
arbitrary rank,
\begin{equation*}
p+q=N\geq 4
\end{equation*}%
providing a systematic framework for constructing integral Gram matrices and
investigating the associated root and weight lattices of $\mathfrak{gl}(p|q)$%
.

\subsubsection{Euclidean lattices $\mathbb{Z}^{N}$}

For $N=2,3$, we consider the Euclidean hypercubic lattices $\mathbb{Z}%
^{N}\simeq \mathbb{Z}^{N,0}$, generated by bosonic basis vectors $b_{i}$,
satisfying
\begin{equation}
p(\mathbf{b}_{i})=0,
\end{equation}%
where $p(\mathbf{b}_{i})$ denotes their $\mathbb{Z}_{2}$-grading in the
terminology of Lie superalgebras. The corresponding lattice realizations are
summarized in the following table:%
\begin{equation}
\begin{tabular}{|c|c|c|c|c|}
\hline
N & p & q & $\mathbb{Z}^{N}\simeq \mathbb{Z}^{N,0}$ & $R_{\mathfrak{gl}%
(p|q)} $ \\ \hline
2 & 2 & 0 & $\mathbb{Z}\mathbf{b}_{1}\oplus \mathbb{Z}\mathbf{b}_{2}$ & $R_{%
\mathfrak{gl}(2|0)}$ \\ \hline
3 & 3 & 0 & $\mathbb{Z}\mathbf{b}_{1}\oplus \mathbb{Z}\mathbf{b}_{2}\oplus
\mathbb{Z}\mathbf{b}_{3}$ & $R_{\mathfrak{gl}(3|0)}$ \\ \hline
\end{tabular}%
\end{equation}%
with the positive-definite pairing $\langle \mathbf{b}_{i},\mathbf{b}%
_{j}\rangle =\delta _{ij}.$ Here, $\mathbb{Z}\mathbf{b}_{1}$ denotes the
one-dimensional sublattice generated by $\mathbf{b}_{1}$, namely,
\begin{equation}
\mathbb{Z}\mathbf{b}_{1}=\{ \boldsymbol{x}_{n}=n\mathbf{b}_{1}\mid n\in
\mathbb{Z}\quad ,\quad \langle \mathbf{b}_{1},\mathbf{b}_{1}\rangle =1\}
\end{equation}%
which consists of the lattice points lying along the $\mathbf{b}_{1}$%
-direction. Similarly, the direct sum $\mathbb{Z}\mathbf{b}_{1}\oplus
\mathbb{Z}\mathbf{b}_{2}$ defines a two-dimensional square lattice embedded
in $\mathbb{Z}^{2}$, whose lattice vectors are
\begin{equation}
\mathbf{r}_{\mathbf{n}}=n_{1}\mathbf{b}_{1}+n_{2}\mathbf{b}_{2}\quad ,\quad
\mathbf{n}=\left( n_{1},n_{2}\right) \quad ,\qquad n_{1},n_{2}\in \mathbb{Z}
\end{equation}%
More generally, the rank-$N$ hypercubic lattice is
\begin{equation}
\mathbb{Z}^{N}=\bigoplus_{i=1}^{N}\mathbb{Z}\mathbf{b}_{i}\quad ,\qquad
\langle \mathbf{b}_{i},\mathbf{b}_{j}\rangle =\delta _{ij}
\end{equation}

\subsubsection{Hyperbolic-like lattices $\mathbb{Z}^{p,q}$}

We now turn to the hyperbolic-like lattices $\mathbb{Z}^{p,q}$, which are
equipped with an indefinite bilinear pairing of signature $(p,q)$, with $%
p+q=N$. These lattices are generated by two distinct subsets of basis
vectors:

\begin{itemize}
\item An even subset $\{ \mathbf{b}_{i}\}_{i=1}^{p}$, whose elements have
even $\mathbb{Z}_{2}$-parity, $p(\mathbf{b}_{i})=0.$

\item An odd subset $\{ \mathbf{f}_{a}\}_{a=1}^{q}$, whose elements have odd
$\mathbb{Z}_{2}$-parity, $p(\mathbf{f}_{a})=1.$
\end{itemize}

In accordance with the even/odd decomposition underlying Lie superalgebras
\textrm{\cite{11A,12,24,25}}, we normalize the bilinear pairing as
\begin{equation}
\langle \mathbf{b}_{i},\mathbf{b}_{j}\rangle =+\delta _{ij}\quad ,\quad
\langle \mathbf{b}_{i},\mathbf{f}_{a}\rangle =0\quad ,\quad \langle \mathbf{f%
}_{a},\mathbf{f}_{b}\rangle =-\delta _{ab}.
\end{equation}%
Thus, the Gram matrix in the ordered basis $\{ \mathbf{b}_{1},\ldots ,%
\mathbf{b}_{p},\mathbf{f}_{1},\ldots ,\mathbf{f}_{q}\}$ is
\begin{equation}
\eta _{p,q}=%
\begin{pmatrix}
I_{p} & 0 \\
0 & -I_{q}%
\end{pmatrix}%
\quad ,\quad \text{\ signature(}\eta _{p,q})=(p,q)
\end{equation}%
and the corresponding quadratic form reads
\begin{equation}
\langle X,X\rangle =\sum_{i=1}^{p}x_{i}^{2}-\sum_{a=1}^{q}y_{a}^{2},
\end{equation}%
where
\begin{equation}
X=\sum_{i=1}^{p}x_{i}\mathbf{b}_{i}+\sum_{a=1}^{q}y_{a}\mathbf{f}_{a},\quad
,\quad x_{i},y_{a}\in \mathbb{Z}.
\end{equation}%
The resulting hyperbolic-like lattice is therefore
\begin{equation}
\mathbb{Z}^{p,q}=\bigoplus_{i=1}^{p}\mathbb{Z}\mathbf{b}_{i}\oplus
\bigoplus_{a=1}^{q}\mathbb{Z}\mathbf{f}_{a}
\end{equation}%
For the lowest ranks, namely $N=p+q=2,3$, the corresponding lattice
realizations and their associated Lie superalgebras are summarized in the
following table:%
\begin{equation}
\begin{tabular}{|c|c|c|c|c|}
\hline
N & p & q & $\mathbb{Z}^{p,q}$ & Lie superalgebra \\ \hline
2 & 1 & 1 & $\mathbb{Z}\mathbf{b}\oplus \mathbb{Z}\mathbf{f}$ & $\mathfrak{gl%
}(1|1)$ \\ \hline
3 & 2 & 1 & $\mathbb{Z}\mathbf{b}_{1}\oplus \mathbb{Z}\mathbf{b}_{2}\oplus
\mathbb{Z}\mathbf{f}$ & $\mathfrak{gl}(2|1)$ \\ \hline
3 & 1 & 2 & $\mathbb{Z}\mathbf{b}\oplus \mathbb{Z}\mathbf{f}_{1}\oplus
\mathbb{Z}\mathbf{f}_{2}$ & $\mathfrak{gl}(1|2)$ \\ \hline
\end{tabular}
\label{tt2}
\end{equation}

\subsection{Euclidean Square $\mathbb{Z}^{2}$ and Cubic $\mathbb{Z}^{3}$
Lattices}

This subsection has two main objectives. First, we establish the connection
between the Euclidean hypercubic lattice $\mathbb{Z}^{N}$ and the root and
weight lattices associated with the bosonic Lie algebra $\mathfrak{gl}(N)$.
Second, we use these results as a reference framework for comparison with
the corresponding constructions on the indefinite lattices $\mathbb{Z}^{p,q}$
and their relationship to the Lie superalgebras $\mathfrak{gl}(p|q)$ through
the inclusions%
\begin{equation*}
R_{\mathfrak{gl}(p|q)}\subset \mathbb{Z}^{p,q}\subset R_{\mathfrak{gl}%
(p|q)}^{\ast }
\end{equation*}%
We begin with the two-dimensional Euclidean square lattice $\mathbb{Z}^{2}=%
\mathbb{Z}\mathbf{b}_{1}\oplus \mathbb{Z}\mathbf{b}_{2}$, focusing on its
one-dimensional sublattices generated by the "simple roots" $\left \{ \mathbf{%
\alpha }_{0},\mathbf{\alpha }_{1}\right \} $ of the Lie algebra
\begin{equation*}
\mathfrak{gl}(2)\simeq \mathfrak{gl}(1)\oplus \mathfrak{sl}(2)
\end{equation*}%
We then proceed to the three-dimensional cubic lattice $\mathbb{Z}^{3}$,
investigating its one-dimensional and two-dimensional sublattices and their
connections with the root and weight lattices of
\begin{equation*}
\mathfrak{gl}(3)\simeq \mathfrak{gl}(1)\oplus \mathfrak{sl}(3)
\end{equation*}%
The same construction extends naturally to the $N$-dimensional hypercubic
lattice $\mathbb{Z}^{N}$, including its distinguished sublattices and their
relationships with $\mathfrak{gl}(N)$, its semi simple subalgebra $\mathfrak{%
sl}(N)$, and their relevant subalgebras. For the sake of concreteness and to
keep the discussion focused on the main ideas, we shall not develop the
general rank-$N$ construction here.

\subsubsection{The Euclidean Square Lattice $\mathbb{Z}^{2}$}

\begin{figure}[tbph]
\begin{center}
\includegraphics[width=12cm]{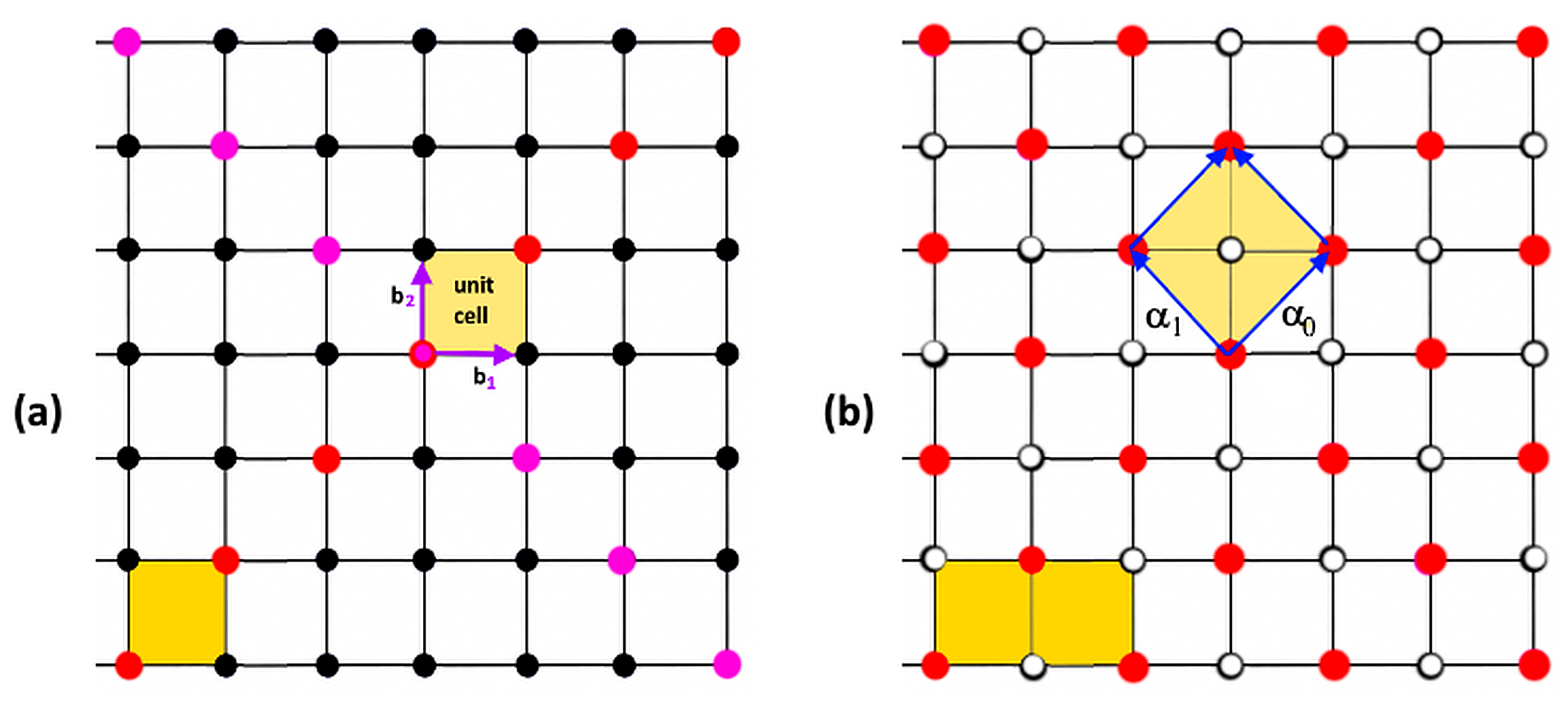}
\end{center}
\par
\vspace{-0.5cm}
\caption{\textbf{(a) }\textit{The lattice $\mathbb{Z}^{2}$ and its
one-dimensional sublattices associated with the $\mathfrak{gl}(1)_{\protect%
\alpha _{0}}$ central direction (red) and the $\mathfrak{sl}(2)_{\protect%
\alpha _{1}}$ root direction (magenta)}. (b) the 2D sublattice ($\protect%
\sqrt{2}\mathbb{Z}$)$^{2}$ in red sites (equivalently white sites). The
discriminant $\mathbb{Z}^{2}/(\protect \sqrt{2}\mathbb{Z})^{2}\simeq \mathbb{Z%
}_{2}$.}
\label{210}
\end{figure}

A schematic representation of the two-dimensional Euclidean square lattices $%
\mathbb{Z}^{2}$ and its 2D sublattice ($\sqrt{2}\mathbb{Z}$)$^{2}$ are
respectively displayed in the Figure \textbf{\ref{210}}-(\textbf{a})\textbf{%
\ }and \textbf{\ref{210}}-(\textbf{b}).
The $\mathbb{Z}^{2}$ is generated by two even (bosonic) basis vectors $%
\mathbf{b}_{1}$ and $\mathbf{b}_{2}$, satisfying the orthonormality
relations
\begin{equation}
\langle \mathbf{b}_{i},\mathbf{b}_{j}\rangle =\mathbf{\delta }_{ij}\quad
,\quad i,j=1,2
\end{equation}

\paragraph{\textbf{A.} Root and central directions.}

The one-dimensional sublattices of $\mathbb{Z}^{2}$ associated with the Lie
algebra $\mathfrak{gl}(2)\simeq $ $\mathfrak{gl}(1)_{\mathbf{\alpha }%
_{0}}\oplus \mathfrak{sl}(2)_{\mathbf{\alpha }_{1}}$ can be constructed by
introducing the following two orthogonal lattice vectors:
\begin{equation}
\begin{tabular}{lll}
$\mathbf{\alpha }_{0}$ & $=$ & $\mathbf{b}_{1}+\mathbf{b}_{2}$ \\
$\mathbf{\alpha }_{1}$ & $=$ & $\mathbf{b}_{1}-\mathbf{b}_{2}$%
\end{tabular}%
\quad \Rightarrow \quad
\begin{tabular}{lll}
$2\mathbf{b}_{1}$ & $=$ & $\mathbf{\alpha }_{0}+\mathbf{\alpha }_{1}$ \\
$2\mathbf{b}_{2}$ & $=$ & $\mathbf{\alpha }_{0}-\mathbf{\alpha }_{1}$%
\end{tabular}%
\end{equation}%
Notice that this transformation is an integral transformation of lattice
vectors, but not a unimodular change of basis: its determinant is $-2$.
Consequently, $\{ \mathbf{\alpha }_{0},\mathbf{\alpha }_{1}\}$ generates an
index-two sublattice ($\sqrt{2}\mathbb{Z}$)$^{2}$ of the original square
lattice $\mathbb{Z}^{2}$. The new generators are mutually orthogonal, and
have equal squared lengths,
\begin{equation}
\langle \mathbf{\alpha }_{0},\mathbf{\alpha }_{1}\rangle =0\quad ,\quad
\langle \mathbf{\alpha }_{0},\mathbf{\alpha }_{0}\rangle =\langle \mathbf{%
\alpha }_{1},\mathbf{\alpha }_{1}\rangle =2
\end{equation}%
In the ordered basis $(\mathbf{\alpha }_{0},\mathbf{\alpha }_{1})$, the Gram
matrix takes the block-diagonal form
\begin{equation}
K_{\alpha }=\left( \langle \mathbf{\alpha }_{i},\mathbf{\alpha }_{j}\rangle
\right) =%
\begin{pmatrix}
2 & 0 \\
0 & 2%
\end{pmatrix}%
\end{equation}%
The vector $\mathbf{\alpha }_{1}=\mathbf{b}_{1}-\mathbf{b}_{2}$ is the
simple root of $\mathfrak{sl}(2)_{\mathbf{\alpha }_{1}}$, whereas $\mathbf{%
\alpha }_{0}=\mathbf{b}_{1}+\mathbf{b}_{2}$ spans the central direction
associated with the $\mathfrak{gl}(1)_{\mathbf{\alpha }_{0}}$ factor of $%
\mathfrak{gl}(2)_{\mathbf{\alpha }_{1}};$ For the sake of
convenience---though technically imprecise---we will refer to $\mathbf{%
\alpha }_{0}$ as "root.". The corresponding one-dimensional sublattices are
\begin{equation}
\mathbb{L}_{\alpha _{1}}=\mathbb{Z}\mathbf{\alpha }_{1}\quad ,\quad \mathbb{L%
}_{\alpha _{0}}=\mathbb{Z}\mathbf{\alpha }_{0}
\end{equation}%
They are respectively realized as the anti-diagonal and diagonal $\pm \sqrt{2%
}\mathbb{Z}$ sublattices of $\mathbb{Z}^{2}$. Their lattice points are
represented in Figure~\textbf{\ref{210}} by magenta and red sites,
respectively.

\paragraph{\textbf{B. }Dual lattices and fundamental weights.}

We now introduce the dual generators $\mathbf{\lambda }_{1}$ and $\mathbf{%
\lambda }_{0}$, defined through the duality relations
\begin{equation}
\begin{tabular}{lll}
$\langle \mathbf{\lambda }_{1},\mathbf{\alpha }_{1}\rangle $ & $=$ & $1$ \\
$\langle \mathbf{\lambda }_{0},\mathbf{\alpha }_{0}\rangle $ & $=$ & $1$%
\end{tabular}%
\quad \Rightarrow \quad
\begin{tabular}{lll}
$\mathbf{\lambda }_{1}$ & $=$ & $\frac{1}{2}\mathbf{\alpha }_{1}$ \\
$\mathbf{\lambda }_{0}$ & $=$ & $\frac{1}{2}\mathbf{\alpha }_{0}$%
\end{tabular}%
\end{equation}%
The corresponding dual lattices are therefore
\begin{equation}
\mathbb{L}_{\alpha _{1}}^{\ast }=\mathbb{Z}\mathbf{\lambda }_{1}=\frac{1}{2}%
\mathbb{Z}\mathbf{\alpha }_{1}\quad ,\quad \mathbb{L}_{\alpha _{0}}^{\ast }=%
\mathbb{Z}\mathbf{\lambda }_{0}=\frac{1}{2}\mathbb{Z}\mathbf{\alpha }_{0}
\end{equation}%
The lattice $\mathbb{L}_{\alpha _{1}}^{\ast }$ is precisely the weight
lattice of $\mathfrak{sl}(2)_{\mathbf{\alpha }_{1}}$, while $\mathbb{L}%
_{\alpha _{0}}^{\ast }$ is the dual lattice associated with the central $%
\mathfrak{gl}(1)_{\mathbf{\alpha }_{0}}$ direction. Thus, the root and
dual-lattice structures associated with the two orthogonal directions can be
summarized as follows:%
\begin{equation}
\begin{tabular}{|c|c|c|c|}
\hline
{\small 1D sublattice} & {\small Algebraic direction} & {\small structure} &
{\small Lattice realization} \\ \hline
$\mathbb{L}_{\mathbf{\alpha }_{1}}=\mathbb{Z}\mathbf{\alpha }_{1}$ & $%
\mathfrak{sl}(2)$ & {\small Root lattice} & $R_{\mathfrak{sl}(2)}$ \\ \hline
$\mathbb{L}_{\mathbf{\alpha }_{0}}=\mathbb{Z}\mathbf{\alpha }_{0}$ & $%
\mathfrak{gl}(1)$ & {\small Central lattice} & $\mathbb{Z}\mathbf{\alpha }%
_{0}$ \\ \hline
$\mathbb{L}_{\mathbf{\alpha }_{1}}^{\ast }=\mathbb{Z}\mathbf{\lambda }_{1}$
& $\mathfrak{sl}(2)$ & {\small Weight lattice} & $W_{\mathfrak{sl}(2)}$ \\
\hline
$\mathbb{L}_{\mathbf{\alpha }_{0}}^{\ast }=\mathbb{Z}\mathbf{\lambda }_{0}$
& $\mathfrak{gl}(1)$ & {\small Dual central lattice} & $\mathbb{Z}\mathbf{%
\lambda }_{0}$ \\ \hline
\end{tabular}%
\end{equation}%
Here, the terminology central lattice and dual central lattice is used for
the $\mathfrak{gl}(1)$ factor, since $\mathfrak{gl}(1)$ has \emph{no nonzero
roots} in the usual Lie-theoretic sense.

\paragraph{\textbf{C. }Discriminant groups.}

\begin{figure}[tbph]
\begin{center}
\includegraphics[width=14cm]{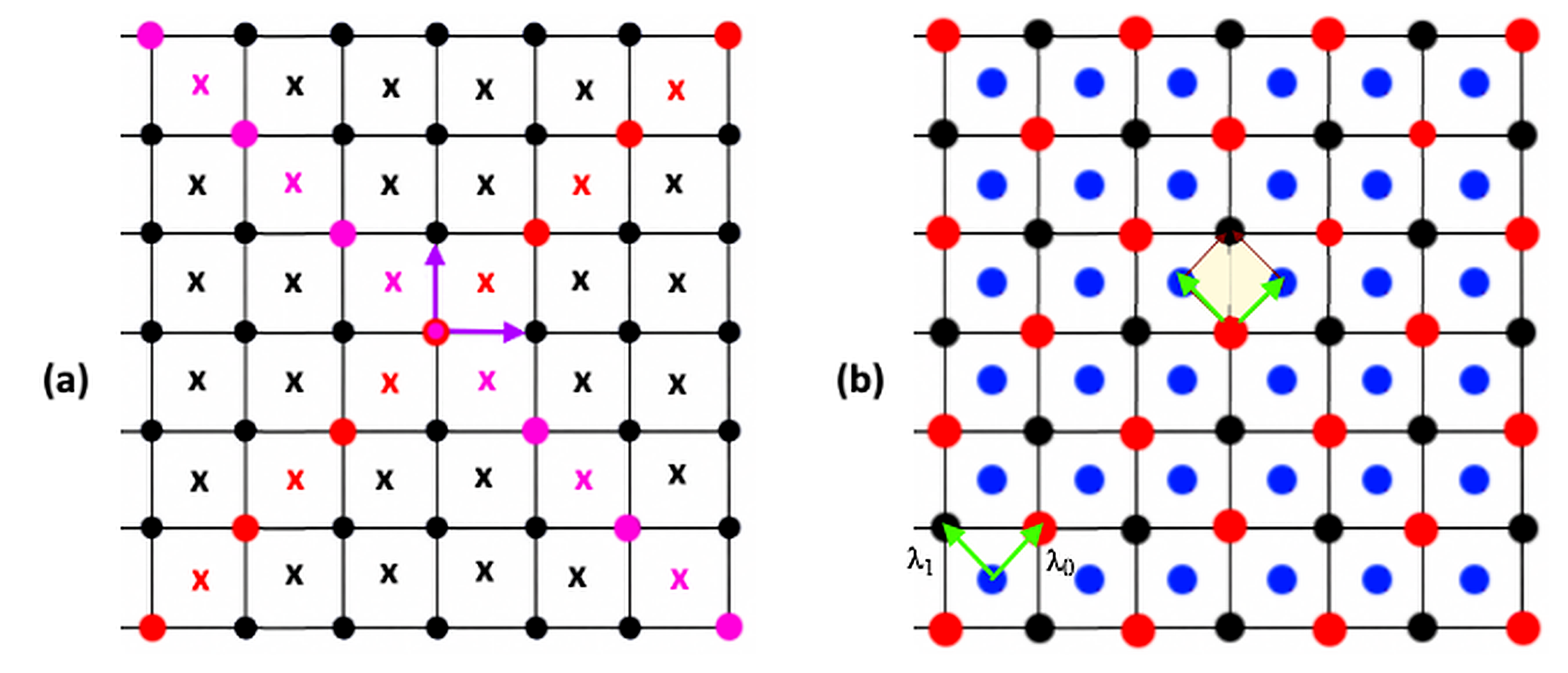}
\end{center}
\par
\vspace{-0.5cm}
\caption{\textbf{(a) }This picture collects several information concerning $%
\mathbb{Z}^{2}$, sublattices and duals. \textit{The 1D dual lattices }$%
\mathbb{L}_{\protect \alpha _{1}}^{\ast }$\textit{\ (magenta) and }$\mathbb{L}%
_{\protect \alpha _{0}}^{\ast }$\textit{\ (red), obtained by superposing the
original root or central lattice with its translated copy. \textbf{(b)} The
2D lattice (}$\mathbb{Z}/\protect \sqrt{2}\mathbb{)}^{2}$ thought of
successive stacks generated by the 1D sublattice $\mathbb{L}_{\protect \alpha %
_{1}}^{\ast }$.}
\label{220}
\end{figure}

The quotient of each one-dimensional dual lattice by its corresponding
original lattice defines a discriminant group. In the present case, we find
\begin{equation}
D_{\alpha _{1}}=\mathbb{L}_{\alpha _{1}}^{\ast }/\mathbb{L}_{\alpha
_{1}}\simeq \mathbb{Z}_{2}\quad ,\quad D_{\alpha _{0}}=\mathbb{L}_{\alpha
_{0}}^{\ast }/\mathbb{L}_{\alpha _{0}}\simeq \mathbb{Z}_{2}
\end{equation}%
The nontrivial elements of these two discriminant groups are represented
respectively by the fundamental vectors $\mathbf{\lambda }_{1}$ and $\mathbf{%
\lambda }_{0}$ with $2\mathbf{\lambda }_{1}=\mathbf{\alpha }_{1}$ and $2%
\mathbf{\lambda }_{0}=\mathbf{\alpha }_{0}.$ In particular, the
one-dimensional dual lattices $\mathbb{L}_{\alpha _{1}}^{\ast }$ and $%
\mathbb{L}_{\alpha _{0}}^{\ast }$ are obtained by adjoining the
corresponding fundamental vectors to their original lattices. Their
schematic representations are displayed in Figure~\textbf{\ref{220}-(a)}.
More explicitly, each dual lattice decomposes into two cosets:
\begin{eqnarray}
\mathbb{L}_{\alpha _{1}}^{\ast } &=&\mathbb{L}_{\alpha _{1}}\cup (\mathbb{L}%
_{\alpha _{1}}+\mathbf{\lambda }_{1})  \notag \\
\mathbb{L}_{\alpha _{0}}^{\ast } &=&\mathbb{L}_{\alpha _{0}}\cup (\mathbb{L}%
_{\alpha _{0}}+\mathbf{\lambda }_{0})
\end{eqnarray}%
Equivalently, introducing the notation $\mathbb{A}_{\alpha _{i}}=\mathbb{L}%
_{\alpha _{i}}$ and $\mathbb{B}_{\alpha _{i}}=\mathbb{L}_{\alpha _{i}}+%
\mathbf{\lambda }_{i},$ we obtain
\begin{equation}
\mathbb{L}_{\alpha _{1}}^{\ast }=\mathbb{A}_{\alpha _{1}}\cup \mathbb{B}%
_{\alpha _{1}}\quad ,\quad \mathbb{L}_{\alpha _{0}}^{\ast }=\mathbb{A}%
_{\alpha _{0}}\cup \mathbb{B}_{\alpha _{0}}
\end{equation}%
Thus, each dual lattice consists of two interpenetrating cosets: the
original lattice and a translated copy generated by the corresponding
fundamental weight or dual central vector. \newline
In the Figure~\textbf{\ref{220}-(b)}, we have depicted the bigger lattice $(%
\mathbb{Z}/\sqrt{2})^{2}$ dual to $(\sqrt{2}\mathbb{Z})^{2}.$ It is made by
the superposition of two $\mathbb{Z}^{2}$ sublattices [illustrated by the
circle and cross sites in the Figure~\textbf{\ref{220}-(a)}]; in agreement
with the embedding%
\begin{equation}
\left( \sqrt{2}\mathbb{Z}\right) ^{2}\subset \mathbb{Z}^{2}\subset \left(
\frac{1}{\sqrt{2}}\mathbb{Z}\right) ^{2}
\end{equation}

\subsubsection{The Euclidean Cubic Lattice $\mathbb{Z}^{3}$}

The three-dimensional Euclidean cubic lattice
\begin{equation}
\mathbb{Z}^{3}\simeq \mathbb{Z}\mathbf{b}_{1}\oplus \mathbb{Z}\mathbf{b}%
_{2}\oplus \mathbb{Z}\mathbf{b}_{3}
\end{equation}%
is generated by three even (bosonic) basis vectors $\{ \mathbf{b}_{1},%
\mathbf{b}_{2},\mathbf{b}_{3}\}$, equipped with the positive-definite
bilinear pairing $\langle \mathbf{b}_{i},\mathbf{b}_{j}\rangle =\delta _{ij}.
$ As in the two-dimensional case, the cubic lattice $\mathbb{Z}^{3}$ is
naturally related to the root and weight lattices of the Lie algebra $%
\mathfrak{gl}(3)$ through the embedding sequence
\begin{equation}
R_{\mathfrak{gl}_{3}}\subset \mathbb{Z}^{3}\subset W_{\mathfrak{gl}_{3}}
\end{equation}%
In particular, it contains distinguished one-dimensional and two-dimensional
sublattices associated with the decomposition
\begin{equation}
\mathfrak{gl}(3)\simeq \mathfrak{gl}(1)\oplus \mathfrak{sl}(3)\quad ,\quad
R_{\mathfrak{gl}(1)}=\mathbb{Z}\mathbf{\alpha }_{0}
\end{equation}%
where $\mathbf{\alpha }_{0}=\mathbf{b}_{1}+\mathbf{b}_{2}+\mathbf{b}_{3}.$

\paragraph{A. One- and two-dimensional sublattices.}

Our purpose is to investigate the relationships between the cubic lattice $%
\mathbb{Z}^{3}$ and the root and weight lattices associated with $\mathfrak{%
gl}(3)$. For this purpose, we introduce the "simple-root" basis $(\mathbf{%
\alpha }_{0},\mathbf{\alpha }_{1},\mathbf{\alpha }_{2})$ and the
corresponding dual basis of fundamental weight vectors $(\mathbf{\lambda }%
_{0},\mathbf{\lambda }_{1},\mathbf{\lambda }_{2})$. \newline
Since $\mathfrak{gl}(3)$ decomposes into a central $\mathfrak{gl}(1)$ factor
and a simple $\mathfrak{sl}(3)$ factor, we distinguish the corresponding
lattice directions:%
\begin{equation}
\begin{tabular}{lllll}
$R_{\mathrm{gl}_{3}}$ & $\equiv $ & $R_{\mathrm{gl}_{3}}^{\parallel }\oplus
R_{\mathrm{gl}_{3}}^{\perp }$ & $\simeq $ & $R_{\mathfrak{sl}_{3}}\oplus
\mathbb{L}_{\mathrm{gl}_{1}}$ \\
$W_{\mathrm{gl}_{3}}$ & $\equiv $ & $W_{\mathrm{gl}_{3}}^{\parallel }\oplus
W_{\mathrm{gl}_{3}}^{\perp }$ & $\simeq $ & $W_{\mathfrak{sl}_{3}}\oplus
\mathbb{L}_{\mathrm{gl}_{1}}^{\ast }$%
\end{tabular}%
\end{equation}%
Here, the superscripts $\parallel $ and $\perp $ refer respectively to the
traceless $\mathfrak{sl}(3)$ directions and the orthogonal central $%
\mathfrak{gl}(1)$ direction. We use $\mathbb{L}_{\mathrm{gl}_{1}}$ and $%
\mathbb{L}_{\mathrm{gl}_{1}}^{\ast }$ for the central lattice and its dual,
since the central $\mathfrak{gl}(1)$ factor has no nonzero roots in the
usual Lie-theoretic sense.\newline
We first describe the one-dimensional sublattices generated by the vectors $%
\mathbf{\alpha }_{i}$. We then construct the two-dimensional root and weight
lattices $R_{\mathfrak{sl}_{3}}$ and $W_{\mathfrak{sl}_{3}}$. An important
result will be that the weight lattice $W_{\mathfrak{sl}_{3}}$ can be
represented as the union of three translated copies of the root lattice:
\begin{equation}
W_{\mathfrak{sl}_{3}}=\mathbb{A}_{1}\cup \mathbb{A}_{2}\cup \mathbb{A}_{3}
\end{equation}%
where
\begin{equation}
\mathbb{A}_{1}\simeq \mathbb{A}_{2}\simeq \mathbb{A}_{3}\simeq R_{\mathfrak{%
sl}_{3}}
\end{equation}%
as lattices. These three cosets are related by translations and exhibit the
characteristic index-three structure of the $\mathfrak{sl}(3)$ root/weight
lattice inclusion.\newline
The permutation group $S_{3}$, acting by permutations of the three cubic
basis directions, provides the Weyl-group symmetry of the $\mathfrak{sl}(3)$
root system. Its elements and nontrivial proper subgroups are%
\begin{equation}
\begin{tabular}{|l|l|}
\hline
{\small Subgroups} & {\small Elements} \\ \hline
$S_{3}$ & $I_{\mathrm{id}},(12),(13),(23),(123),(132)$ \\ \hline
$\mathbb{Z}_{3}$ & $I_{\mathrm{id}},(123),(132)$ \\ \hline
$\mathbb{Z}_{2}$ & $I_{\mathrm{id}},(12)$ \\ \hline
$\mathbb{Z}_{2}$ & $I_{\mathrm{id}},(13)$ \\ \hline
$\mathbb{Z}_{2}$ & $I_{\mathrm{id}},(23)$ \\ \hline
\end{tabular}%
\end{equation}%
where $I_{\mathrm{id}}$ denotes the identity permutation.

\paragraph{(\textbf{a}) One-dimensional sublattices.}

We begin with the one-dimensional sublattices $\mathbb{L}_{\alpha _{i}}$ of $%
\mathbb{Z}^{3}$ associated with the central and simple-root directions of $%
\mathfrak{gl}(3)$. They are obtained by introducing the following three
lattice vectors:%
\begin{equation}
\begin{tabular}{lll}
$\mathbf{\alpha }_{1}$ & $=$ & $\mathbf{b}_{1}-\mathbf{b}_{2}$ \\
$\mathbf{\alpha }_{2}$ & $=$ & $\mathbf{b}_{2}-\mathbf{b}_{3}$ \\
$\mathbf{\alpha }_{0}$ & $=$ & $\mathbf{b}_{1}+\mathbf{b}_{2}+\mathbf{b}_{3}$%
\end{tabular}%
\quad ,\quad
\begin{tabular}{lll}
$3\mathbf{b}_{1}$ & $=$ & $2\mathbf{\alpha }_{1}+\mathbf{\alpha }_{2}+%
\mathbf{\alpha }_{0}$ \\
$3\mathbf{b}_{2}$ & $=$ & $-\mathbf{\alpha }_{1}+\mathbf{\alpha }_{2}+%
\mathbf{\alpha }_{0}$ \\
$3\mathbf{b}_{3}$ & $=$ & $-\mathbf{\alpha }_{1}-2\mathbf{\alpha }_{2}+%
\mathbf{\alpha }_{0}$%
\end{tabular}%
\end{equation}%
The transformation is integral but not unimodular: the absolute value of its
determinant is $3$. Consequently, the lattice generated by $\{ \mathbf{%
\alpha }_{0},\mathbf{\alpha }_{1},\mathbf{\alpha }_{2}\}$ is an index-three
sublattice of $\mathbb{Z}^{3}$.\newline
In the ordered basis $(\mathbf{\alpha }_{0},\mathbf{\alpha }_{1},\mathbf{%
\alpha }_{2})$, the Gram matrix takes the block-diagonal form
\begin{equation}
K_{\alpha }=\left( \langle \mathbf{\alpha }_{i},\mathbf{\alpha }_{j}\rangle
\right) =%
\begin{pmatrix}
3 & 0 & 0 \\
0 & 2 & -1 \\
0 & -1 & 2%
\end{pmatrix}%
\end{equation}%
The central vector $\mathbf{\alpha }_{0}$ is orthogonal to the two simple
roots $\mathbf{\alpha }_{1},\mathbf{\alpha }_{2}$. The lower-right $2\times
2 $ block is precisely the Cartan matrix of $\mathfrak{sl}(3)$.\newline
We now introduce the dual vectors $\mathbf{\lambda }_{0},\mathbf{\lambda }%
_{1},\mathbf{\lambda }_{2}$, defined by $\langle \mathbf{\lambda }_{i},%
\mathbf{\alpha }_{j}\rangle =\delta _{ij},$ $i,j=0,1,2.$ Their Gram matrix
is the inverse of $K_{\alpha }$:
\begin{equation}
K_{\lambda }=\left( \langle \mathbf{\lambda }_{i},\mathbf{\lambda }%
_{j}\rangle \right) =K_{\alpha }^{-1}=%
\begin{pmatrix}
\frac{1}{3} & 0 & 0 \\
0 & \frac{2}{3} & \frac{1}{3} \\
0 & \frac{1}{3} & \frac{2}{3}%
\end{pmatrix}%
\end{equation}%
The explicit expressions of the dual vectors in the original cubic basis are:%
\begin{equation}
\begin{tabular}{lll}
$3\mathbf{\lambda }_{1}$ & $=$ & $2\mathbf{b}_{1}-\mathbf{b}_{2}-\mathbf{b}%
_{3}$ \\
$3\mathbf{\lambda }_{2}$ & $=$ & $\mathbf{b}_{1}+\mathbf{b}_{2}-2\mathbf{b}%
_{3}$ \\
$3\mathbf{\lambda }_{0}$ & $=$ & $\mathbf{b}_{1}+\mathbf{b}_{2}+\mathbf{b}%
_{3}$%
\end{tabular}%
\quad \Leftrightarrow \quad
\begin{tabular}{lll}
$3\mathbf{\lambda }_{1}$ & $=$ & $2\mathbf{\alpha }_{1}+\mathbf{\alpha }_{2}$
\\
$3\mathbf{\lambda }_{2}$ & $=$ & $\mathbf{\alpha }_{1}+2\mathbf{\alpha }_{2}$
\\
$3\mathbf{\lambda }_{0}$ & $=$ & $\mathbf{\alpha }_{0}$%
\end{tabular}%
\end{equation}%
These relations provide the fundamental-weight realization of the $\mathfrak{%
sl}(3)$ root system, together with the dual generator of the central $%
\mathfrak{gl}(1)$ direction. The three distinguished one-dimensional
sublattices generated by the vectors $\mathbf{\alpha }_{i}$ are
\begin{equation}
\mathbb{L}_{\alpha _{0}}=\mathbb{Z}\alpha _{0}\quad ,\quad \mathbb{L}%
_{\alpha _{1}}=\mathbb{Z}\mathbf{\alpha }_{1}\quad ,\quad \mathbb{L}_{\alpha
_{2}}=\mathbb{Z}\mathbf{\alpha }_{2}
\end{equation}
The corresponding Lie subalgebras and their central counterpart are
summarized below:%
\begin{equation}
\begin{tabular}{|l|l|l|}
\hline
{\small 1D real lattice} & {\small Associated direction} & {\small Lie
subalgebra} \\ \hline
$\mathbb{L}_{\alpha _{0}}=\mathbb{Z}\mathbf{\alpha }_{0}$ & {\small Central
direction} & $\mathfrak{gl}(1)_{\alpha _{0}}$ \\ \hline
$\mathbb{L}_{\alpha _{1}}=\mathbb{Z}\mathbf{\alpha }_{1}$ & {\small Root
direction 1} & $\mathfrak{sl}(2)_{\alpha _{1}}$ \\ \hline
$\mathbb{L}_{\alpha _{2}}=\mathbb{Z}\mathbf{\alpha }_{2}$ & {\small Root
direction 2} & $\mathfrak{sl}(2)_{\alpha _{2}}$ \\ \hline
$\mathbb{L}_{\alpha _{3}}=\mathbb{Z}\mathbf{\alpha }_{3}$ & {\small Root
direction 3} & $\mathfrak{sl}(2)_{\alpha _{3}}$ \\ \hline
\end{tabular}%
\end{equation}%
Here, each $\mathfrak{sl}(2)_{\alpha _{i}}$ is the rank-one subalgebra
associated with the corresponding root pair $\pm \mathbf{\alpha }_{i}$. The $%
\mathbf{\alpha }_{3}$ is given by $\mathbf{\alpha }_{1}+\mathbf{\alpha }_{2}=%
\mathbf{b}_{1}-\mathbf{b}_{3}$

\paragraph{(b) Two-dimensional root and weight sublattices.}

\begin{figure}[tbph]
\begin{center}
\includegraphics[width=8cm]{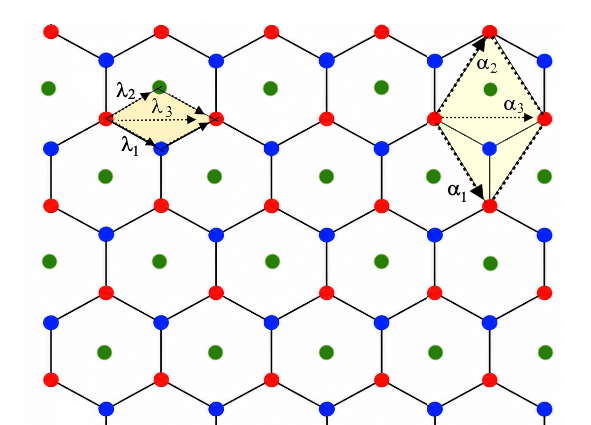}
\end{center}
\par
\vspace{-0.5cm}
\caption{\textit{The two-dimensional weight lattice $W_{\mathfrak{sl}_{3}}$,
represented as the union of three translated copies of the root lattice: $%
A_{1}^{\mathrm{red}}$, $A_{2}^{\mathrm{blue}}$ and $A_{3}^{\mathrm{green}}$.
The red lattice points form the original root lattice $R_{\mathfrak{sl}%
_{3}}\simeq A_{1}^{\mathrm{red}}$. We have also represented the fundamental
domains }$\mathbf{\protect \alpha }_{1}\wedge \mathbf{\protect \alpha }_{2}$
and $\mathbf{\protect \lambda }_{1}\wedge \mathbf{\protect \lambda }_{2}.$}
\label{a24}
\end{figure}

Two distinguished 2D lattices associated with the cubic lattice $\left
\langle \mathbb{Z}^{3}:\mathbf{b}_{1},\mathbf{b}_{2},\mathbf{b}_{3}\right
\rangle $ are the root lattice $\left \langle R_{\mathfrak{sl}_{3}}:\mathbf{%
\alpha }_{1},\mathbf{\alpha }_{2}\right \rangle $ and its dual weight
lattice $\left \langle W_{\mathfrak{sl}_{3}}:\mathbf{\lambda }_{1},\mathbf{%
\lambda }_{2}\right \rangle $ of the Lie algebra $\mathfrak{sl}(3)$. They
are generated respectively by the simple roots and the fundamental weights:
\begin{equation}
R_{\mathfrak{sl}_{3}}=\mathbb{Z}\mathbf{\alpha }_{1}\oplus \mathbb{Z}\mathbf{%
\alpha }_{2}\quad ,\quad R_{\mathfrak{sl}_{3}}^{\ast }=W_{\mathfrak{sl}_{3}}=%
\mathbb{Z}\mathbf{\lambda }_{1}\oplus \mathbb{Z}\mathbf{\lambda }_{2}
\end{equation}%
with the property $R_{\mathfrak{sl}_{3}}\subset W_{\mathfrak{sl}_{3}}$ and
the 3D inclusions $R_{\mathfrak{gl}_{3}}\subset $ $\mathbb{Z}^{3}$ $\subset
W_{\mathfrak{gl}_{3}}.$ The corresponding lattice structures are summarized
in the following table:%
\begin{equation}
\begin{tabular}{lll}
{\small Two-dimensional root lattice} & : & $R_{\mathfrak{sl}_{3}}=\mathbb{Z}%
\mathbf{\alpha }_{1}\oplus \mathbb{Z}\mathbf{\alpha }_{2}$ \\
{\small Two-dimensional weight lattice} & : & $W_{\mathfrak{sl}_{3}}=\mathbb{%
Z}\mathbf{\lambda }_{1}\oplus \mathbb{Z}\mathbf{\lambda }_{2}$ \\
{\small Discriminant group} & : & $\mathbb{Z}_{3}$ \\
{\small Lie algebra} & : & $\mathfrak{sl}(3)$%
\end{tabular}%
\end{equation}%
A schematic representation of the weight lattice $W_{\mathfrak{sl}%
_{3}}\simeq R_{\mathfrak{sl}_{3}}^{\ast }$ is displayed in \textbf{Figure}
\textbf{\ref{a24}}. For the the physical application in 2D graphene, see
\textrm{\cite{26}}.
The figure also illustrates the fundamental parallelograms generated by $%
\mathbf{\lambda }_{1},\mathbf{\lambda }_{2}$ for the weight lattice and by $%
\mathbf{\alpha }_{1},\mathbf{\alpha }_{2}$ for the root lattice. In this
geometric representation, three different colors are used to distinguish the
three cosets constituting the weight lattice. More precisely, we have
\begin{equation}
W_{\mathfrak{sl}_{3}}=\mathbb{A}_{1}^{\mathrm{red}}\cup \mathbb{A}_{2}^{%
\mathrm{blue}}\cup \mathbb{A}_{3}^{\mathrm{green}}  \label{3sll}
\end{equation}%
Each of these three sets is a translated copy of the root lattice, and hence
is isomorphic to it as a lattice. The weight lattice is therefore obtained
by superposing three isomorphic two-dimensional lattice configurations
related by global translations. This decomposition follows directly from the
fundamental-weight relations
\begin{equation}
\mathbf{\lambda }_{1}=\frac{2}{3}\mathbf{\alpha }_{1}+\frac{1}{3}\mathbf{%
\alpha }_{2}\quad ,\quad \mathbf{\lambda }_{2}=\frac{1}{3}\mathbf{\alpha }%
_{1}+\frac{2}{3}\mathbf{\alpha }_{2}
\end{equation}%
Indeed, the weight lattice admits several equivalent coset decompositions:
\begin{eqnarray}
W_{\mathfrak{sl}_{3}} &=&R_{\mathfrak{sl}_{3}}\cup (R_{\mathfrak{sl}_{3}}+%
\mathbf{\lambda }_{1})\cup (R_{\mathfrak{sl}_{3}}+2\mathbf{\lambda }_{1})
\notag \\
&=&R_{\mathfrak{sl}_{3}}\cup (R_{\mathfrak{sl}_{3}}+\mathbf{\lambda }%
_{2})\cup (R_{\mathfrak{sl}_{3}}+2\mathbf{\lambda }_{2}) \\
&=&R_{\mathfrak{sl}_{3}}\cup (R_{\mathfrak{sl}_{3}}+\mathbf{\lambda }%
_{1})\cup (R_{\mathfrak{sl}_{3}}+\mathbf{\lambda }_{2})  \notag
\end{eqnarray}%
Here, addition of a vector to a lattice denotes \emph{global translation} of
the entire lattice by that vector. The equivalence between these
decompositions follows from the fact that the fundamental weights represent
the two nontrivial elements of the discriminant group
\begin{equation}
D_{\mathfrak{sl}_{3}}=W_{\mathfrak{sl}_{3}}/R_{\mathfrak{sl}_{3}}\simeq
\mathbb{Z}_{3}
\end{equation}%
In particular, modulo root-lattice translations, we have
\begin{equation}
2\lambda _{1}\equiv \mathbf{\lambda }_{2},\qquad 2\mathbf{\lambda }%
_{2}\equiv \mathbf{\lambda }_{1}\text{ \ }\pmod{R_{\mathfrak{sl}_3}}
\end{equation}%
More explicitly,
\begin{eqnarray}
2\mathbf{\lambda }_{1} &=&\frac{4}{3}\mathbf{\alpha }_{1}+\frac{2}{3}\mathbf{%
\alpha }_{2}=\mathbf{\lambda }_{2}+\mathbf{\alpha }_{1} \\
2\mathbf{\lambda }_{2} &=&\frac{2}{3}\mathbf{\alpha }_{1}+\frac{4}{3}\mathbf{%
\alpha }_{2}=\mathbf{\lambda }_{1}+\mathbf{\alpha }_{2}
\end{eqnarray}%
Thus, the three cosets can be represented by
\begin{equation}
\mathbb{A}_{1}=R_{\mathfrak{sl}_{3}}\quad ,\quad \mathbb{A}_{2}=R_{\mathfrak{%
sl}_{3}}+\mathbf{\lambda }_{1}\quad ,\quad \mathbb{A}_{3}=R_{\mathfrak{sl}%
_{3}}+2\mathbf{\lambda }_{1}
\end{equation}%
Equivalently, introducing the notation $R_{\mathfrak{sl}_{3}}^{(0)}$, $R_{%
\mathfrak{sl}_{3}}^{(1)}$ and $R_{\mathfrak{sl}_{3}}^{(2)}$ for the three
translated copies, we obtain
\begin{equation}
W_{\mathfrak{sl}_{3}}=R_{\mathfrak{sl}_{3}}^{(0)}\cup R_{\mathfrak{sl}%
_{3}}^{(1)}\cup R_{\mathfrak{sl}_{3}}^{(2)}\newline
\equiv \mathbb{A}_{1}^{\mathrm{red}}\cup \mathbb{A}_{2}^{\mathrm{blue}}\cup
\mathbb{A}_{3}^{\mathrm{green}}
\end{equation}

\paragraph{\textbf{B.} \textbf{Relative areas of the fundamental cells}.}

The covolume of a lattice is the area of its fundamental parallelogram or
equivalently the unit cell. For the root lattice, the fundamental cell is
generated by $\mathbf{\alpha }_{1}$ and $\mathbf{\alpha }_{2}$; then $%
\mathcal{A}_{\mathrm{cell}}^{R_{\mathfrak{sl}_{3}}}=$ $\left \vert \mathbf{%
\alpha }_{1}\wedge \mathbf{\alpha }_{2}\right \vert .$ For the weight
lattice, it is generated by $\mathbf{\lambda }_{1}$ and $\mathbf{\lambda }%
_{2}$; then $\mathcal{A}_{\mathrm{cell}}^{W_{\mathfrak{sl}_{3}}}=$ $%
\left
\vert \mathbf{\lambda }_{1}\wedge \mathbf{\lambda }_{2}\right \vert .$
Using the fundamental- weight expressions, we find%
\begin{equation}
\mathbf{\lambda }_{1}\wedge \mathbf{\lambda }_{2}=\left( \frac{2}{3}\mathbf{%
\alpha }_{1}+\frac{1}{3}\mathbf{\alpha }_{2}\right) \wedge \left( \frac{1}{3}%
\mathbf{\alpha }_{1}+\frac{2}{3}\mathbf{\alpha }_{2}\right) =\frac{1}{3}%
\mathbf{\alpha }_{1}\wedge \mathbf{\alpha }_{2}
\end{equation}%
The fundamental cell of the weight lattice has one-third the area of the
fundamental cell of the root lattice. This is precisely consistent with the
index-three inclusion
\begin{equation}
R_{\mathfrak{sl}_{3}}\subset W_{\mathfrak{sl}_{3}}\quad ,\quad \lbrack W_{%
\mathfrak{sl}_{3}}:R_{\mathfrak{sl}_{3}}]=3
\end{equation}%
and with the discriminant group $D_{\mathfrak{sl}_{3}}\simeq \mathbb{Z}_{3}.$
Thus, the weight lattice is three times denser than the root lattice, and
its points can be organized into three interpenetrating translated copies of
the $\mathfrak{sl}_{3}$ root lattice.\textbf{\ }

\subsubsection{Two-Dimensional Honeycombs $H_{\mathfrak{sl}_{3}}^{(ij)}$}

\begin{figure}[tbph]
\begin{center}
\includegraphics[width=6cm]{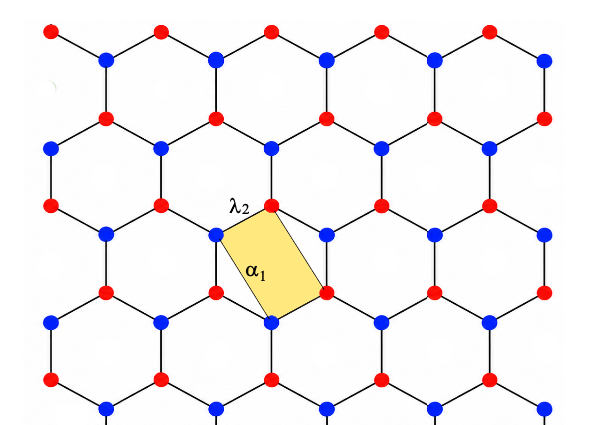}
\end{center}
\par
\vspace{-0.5cm}
\caption{2D Honeycomb Lattice $\mathcal{H}_{sl_{3}}^{\left( 12\right)
}\simeq \mathbb{A}_{1}^{\text{{\protect \small red}}}\cup \mathbb{A}_{2}^{%
\text{{\protect \small blue}}}.$}
\label{a25}
\end{figure}

The weight lattice $W_{\mathfrak{sl}_{3}}=R_{\mathfrak{sl}_{3}}^{\ast }$ can
be decomposed into three \textrm{cosets} of the root lattice $R_{\mathfrak{sl%
}_{3}}$. Denoting these three translated copies by $\mathbb{A}_{1}^{\mathrm{%
red}}$, $\mathbb{A}_{2}^{\mathrm{blue}}$, and $\mathbb{A}_{3}^{\mathrm{green}%
}$, we may write $W_{\mathfrak{sl}_{3}}=$ $\mathbb{A}_{1}^{\mathrm{red}}\cup
$ $\mathbb{A}_{2}^{\mathrm{blue}}\cup $ $\mathbb{A}_{3}^{\mathrm{green}}.$
Here, each $\mathbb{A}_{i}$ is a \textrm{coset} of the $\mathfrak{sl}_{3}$
root lattice, rather than a distinct sublattice in the strict algebraic
sense.\newline
Besides this three-coset decomposition, one can construct three two-colour
point configurations by taking the union of any two distinct cosets. These
configurations are isomorphic to the two-dimensional honeycomb lattice. We
denote them by $H_{\mathfrak{sl}_{3}}^{(ij)}$, with $i\neq j$, and define
\begin{align}
H_{\mathfrak{sl}_{3}}^{(12)}& =\mathbb{A}_{1}^{\mathrm{red}}\cup \mathbb{A}%
_{2}^{\mathrm{blue}}  \notag \\
H_{\mathfrak{sl}_{3}}^{(13)}& =\mathbb{A}_{1}^{\mathrm{red}}\cup \mathbb{A}%
_{3}^{\mathrm{green}} \\
H_{\mathfrak{sl}_{3}}^{(23)}& =\mathbb{A}_{2}^{\mathrm{blue}}\cup \mathbb{A}%
_{3}^{\mathrm{green}}  \notag
\end{align}%
Thus, each honeycomb is obtained by superposing two translated copies of the
triangular $\mathbb{A}_{2}$ root lattice. As an illustration, Figure~\textbf{%
\ref{a25}}
displays the honeycomb $H_{\mathfrak{sl}_{3}}^{(12)}$, formed by the
superposition of the red and blue cosets:
\begin{equation}
H_{\mathfrak{sl}_{3}}^{(12)}=\mathbb{A}_{1}^{\mathrm{red}}\cup \mathbb{A}%
_{2}^{\mathrm{blue}}
\end{equation}%
The honeycomb $H_{\mathfrak{sl}_{3}}^{(12)}$ possesses a $\mathbb{Z}_{2}$
symmetry that exchanges its two colours. In particular, if the two cosets
are written as $\mathbb{A}_{1}=R_{\mathfrak{sl}_{3}}$ and $\mathbb{A}_{2}=R_{%
\mathfrak{sl}_{3}}+\mathbf{\lambda }_{2}$, this symmetry is implemented by
the point reflection $\boldsymbol{x}\longmapsto \mathbf{\lambda }_{2}-%
\boldsymbol{x}.$ It exchanges the two cosets and leaves their union
invariant. The underlying Bravais translation lattice of the honeycomb is $%
R_{\mathfrak{sl}_{3}}$, with a two-point basis $\{0,\lambda _{2}\}$.
Consequently, its primitive-cell area is the area of a primitive cell of the
$R_{\mathfrak{sl}_{3}}$ root lattice:
\begin{equation}
\mathcal{A}_{\mathrm{cell}}^{R_{\mathfrak{sl}_{3}}}=\left \vert \mathbf{%
\alpha }_{1}\wedge \mathbf{\alpha }_{2}\right \vert
\end{equation}%
The displacement between the two sublattices is given by $\mathbf{\lambda }%
_{2}=\left( \mathbf{\alpha }_{1}+2\mathbf{\alpha }_{2}\right) /3.$ For
example, the parallelogram spanned by $\mathbf{\alpha }_{1}$ and $\mathbf{%
\lambda }_{2}$ has area
\begin{equation}
\left \vert \mathbf{\alpha }_{1}\wedge \mathbf{\lambda }_{2}\right \vert
=\left \vert \mathbf{\alpha }_{1}\wedge \left( \frac{1}{3}\mathbf{\alpha }%
_{1}+\frac{2}{3}\mathbf{\alpha }_{2}\right) \right \vert =\frac{2}{3}\left
\vert \mathbf{\alpha }_{1}\wedge \mathbf{\alpha }_{2}\right \vert
\end{equation}%
This is the area of the parallelogram generated by the root vector $\mathbf{%
\alpha }_{1}$ and the displacement vector $\mathbf{\lambda }_{2}$.

\section{Hyperbolic $\mathbb{Z}^{1,1}$ and cubic $\mathbb{Z}^{p,3-p}$
Lattices}

\label{sec:3}

In this section, we first consider the hyperbolic-like Square $\mathbb{Z}%
^{1,1}$ and 1D and 2D sublattices generated by the graded "simple roots" of
the Lie superalgebra
\begin{equation}
gl(1\mathrm{|}1)\simeq gl(1)\oplus sl(1\mathrm{|}1)
\end{equation}%
Then, we turn to the hyperbolic-like cubic $\mathbb{Z}^{p,q},$ with $p+q=3,$
and its 1D-, 2D- and 3D sublattices in link the Lie superalgebras
\begin{equation}
gl(p\mathrm{|}q)\simeq gl(1)\oplus sl(p\mathrm{|}q)\quad \text{\ with \quad
\ }p+q=3
\end{equation}%
The construction extends straightforwardly to hyper cubic $\mathbb{Z}^{p,q},$
with $p+q=N;$ its sublattices and their links with the superalgebra gl($p%
\mathrm{|}q$) and its sub-superalgebras. We will not cover this
generalisation here.\newline
Recall that compared to the usual Lie algebras gl$\left( n\right) $ and its
fundamental representations $\mathbf{n}$ and $\mathbf{\bar{n}}$, the super
gl($p\mathrm{|}q$) has two basic sectors (even an odd) with the following
structure \textrm{\cite{11A,24,25}}:%
\begin{equation}
\begin{tabular}{lll}
$gl(p\mathrm{|}q)$ & $=$ & $gl(p\mathrm{|}q)_{\bar{0}}\oplus gl(p\mathrm{|}%
q)_{\bar{1}}$ \\
$gl(p\mathrm{|}q)_{\bar{0}}$ & $=$ & $gl(p)\oplus gl(q)$ \\
$gl(p\mathrm{|}q)_{\bar{1}}$ & $=$ & $(\mathbf{p},\mathbf{\bar{q}})\oplus (%
\mathbf{\bar{p}},\mathbf{q})$%
\end{tabular}%
\end{equation}%
with%
\begin{equation}
\begin{tabular}{lll}
$gl(p\mathrm{|}q)_{\bar{0}}$ & $\equiv $ & $gl(p\mathrm{|}0)\oplus gl(0%
\mathrm{|}q)$ \\
$gl(p\mathrm{|}0)$ & $\equiv $ & $gl(p)$ \\
$gl(0\mathrm{|}q)$ & $\equiv $ & $gl(q)$%
\end{tabular}%
\end{equation}

\subsection{Hyperbolic Square Lattice $\mathbb{Z}^{1,1}$}

\begin{figure}[tbph]
\begin{center}
\includegraphics[width=14cm]{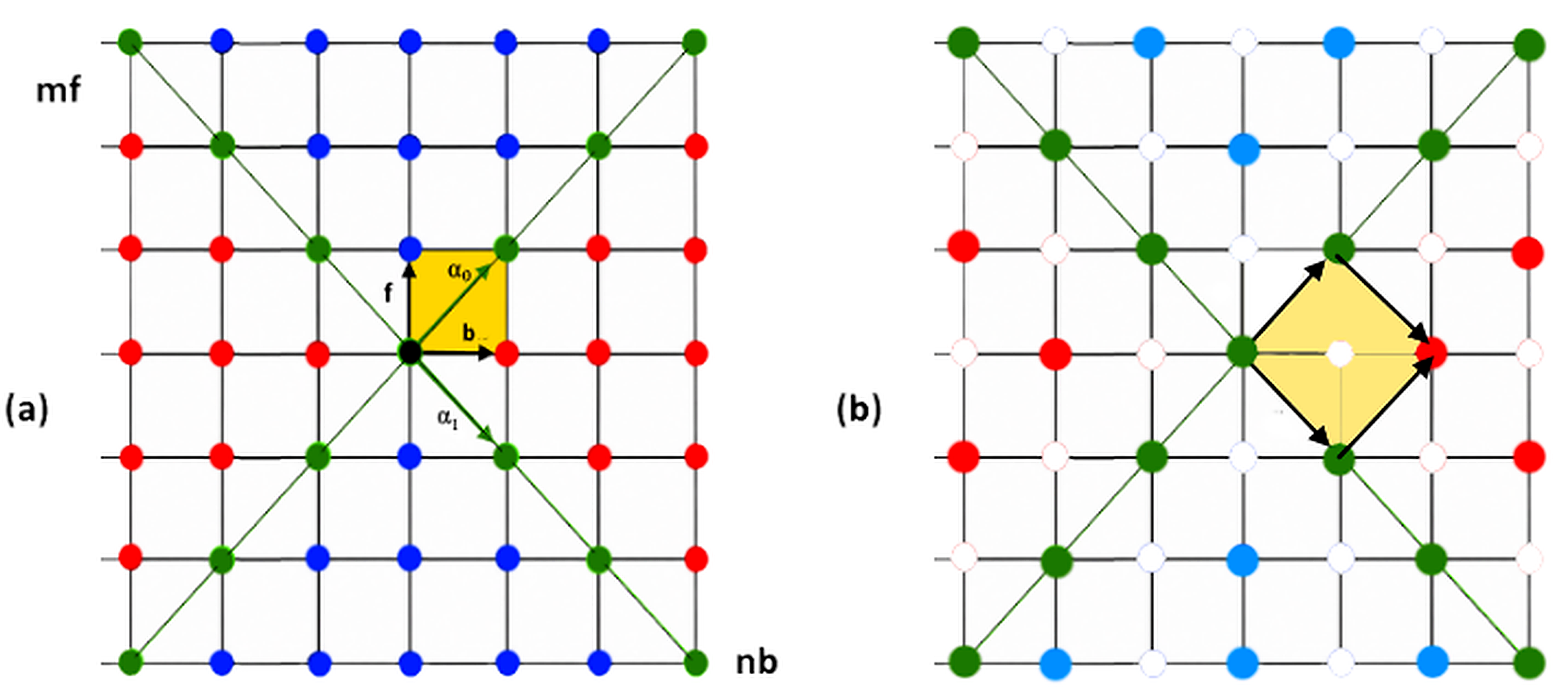}
\end{center}
\par
\vspace{-0.5cm}
\caption{The lattice $\mathbb{Z}^{1,1}$ and its three regions. The green
directions represent the null lines generated by the isotropic "roots". (%
\textbf{a}) The red sites correspond to vectors of positive norm (time-like
region), whereas the blue sites correspond to vectors of negative norm
(space-like region). The two isotropic directions form the light cone of the
two-dimensional lattice. (\textbf{b}) The "root" lattice of gl(1$\mathrm{|}$%
1), it is a 2D sublatice of $\mathbb{Z}^{1,1}.$}
\label{260}
\end{figure}

The hyperbolic-like lattice $\mathbb{Z}^{1,1}$ is given by the 2D super
lattice $\mathbb{Z}\mathbf{b}\oplus \mathbb{Z}\mathbf{f}$ generated by the
vector generators $\left \{ \mathbf{b},\mathbf{f}\right \} $ with the
quadratic pairing
\begin{equation}
\left \langle \mathbf{b},\mathbf{b}\right \rangle =+1\quad ,\quad \left
\langle \mathbf{b},\mathbf{f}\right \rangle =0\quad ,\quad \left \langle
\mathbf{f},\mathbf{f}\right \rangle =-1  \label{pai}
\end{equation}%
where $\mathbf{b}$ is an even (bosonic-like) vector and $\mathbf{f}$ is an
odd (fermionic-like) vector. \newline
A schematic representation of this hyperbolic-like square lattice is
displayed in Figure~\textbf{\ref{260}-(a)}.
According to the sign of the quadratic form $\eta _{p,q}=\left( 1\right)
\oplus \left( -1\right) $, the lattice sites $\boldsymbol{x}_{\mathbf{n}%
}=n_{1}\mathbf{b}+n_{2}\mathbf{f}$ are distributed among three regions:

(\textbf{i}) the light-like directions, represented in green;

(\textbf{ii}) the time-like region, represented in red; and

(\textbf{iii}) the space-like region, represented in blue. \newline
These regions are defined by the vanishing, positivity, and negativity,
respectively, of the quadratic form $\left \langle \boldsymbol{x}_{\mathbf{n}%
},\boldsymbol{x}_{\mathbf{n}}\right \rangle $. In the Figure~\textbf{\ref%
{260}-(b), }we have depicted the "root" lattice $R_{gl(1\mathrm{|}1)}$ of
gl(1$\mathrm{|}$1) generated by ($\mathbf{\alpha }_{0},\mathbf{\alpha }_{1}).
$ This is a sublattice of $\mathbb{Z}^{1,1}$,%
\begin{equation}
R_{gl(1\mathrm{|}1)}\subset \mathbb{Z}^{1,1}\subset R_{gl(1\mathrm{|}%
1)}^{\ast }
\end{equation}%
where $R_{gl(1\mathrm{|}1)}^{\ast }$ is the dual lattice.

\subsubsection{\textbf{\ Root }$R_{\mathfrak{gl}(1\mathrm{|}1)}$\textbf{\
and Weight }$W_{\mathfrak{gl}(1\mathrm{|}1)}$\textbf{\ Lattices}}

\begin{figure}[tbph]
\begin{center}
\includegraphics[width=14cm]{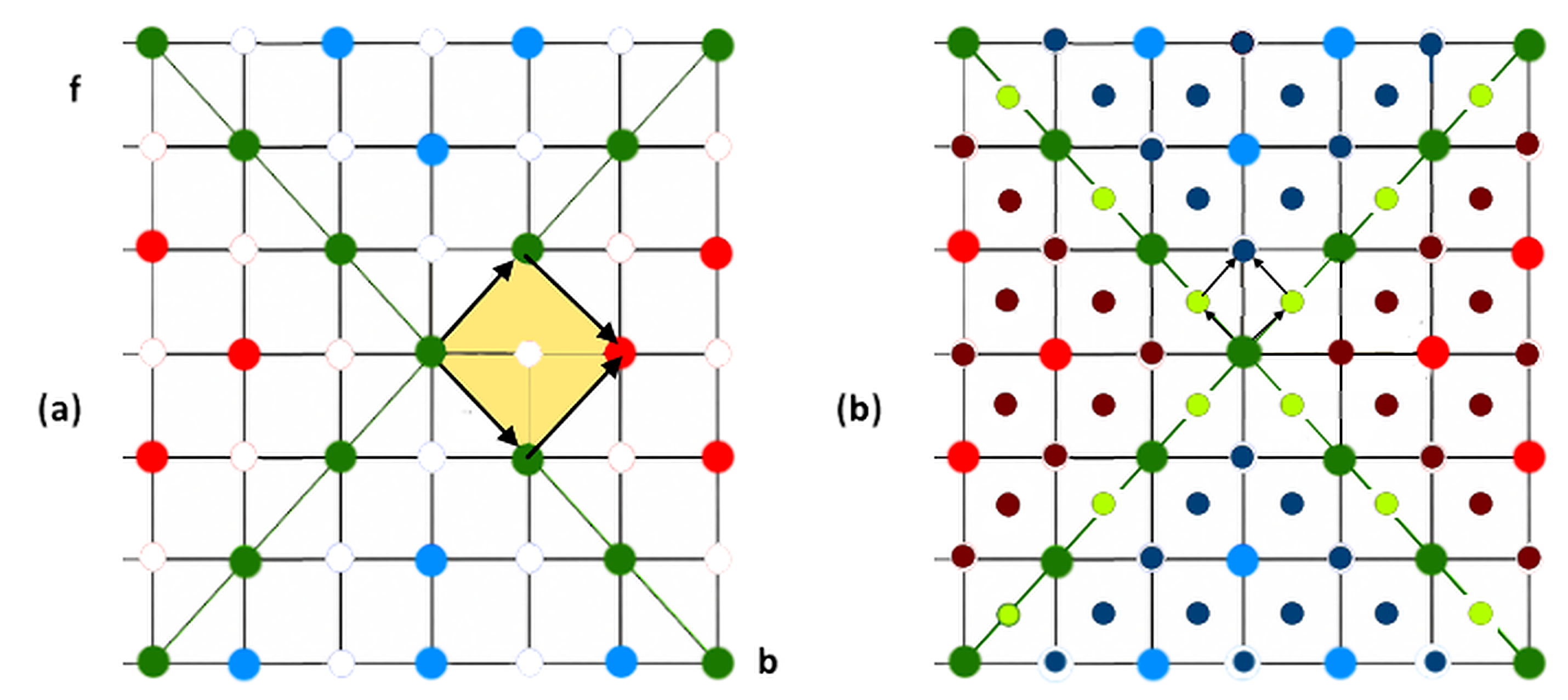}
\end{center}
\par
\vspace{-0.5cm}
\caption{The figure \textbf{(b)} describes the weight lattice $W_{\mathfrak{%
gl}(1,1)}=\mathbb{Z}\mathbf{\protect \lambda }_{0}\oplus \mathbb{Z}\mathbf{%
\protect \lambda }_{1}$ of gl(1/1). It is the dual of the "root" lattice $R_{%
\mathfrak{gl}(1,1)}=\mathbb{Z}\mathbf{\protect \alpha }_{0}\oplus \mathbb{Z}%
\mathbf{\protect \alpha }_{1}$ represented by the figure \textbf{(a)}. }
\label{zz}
\end{figure}

To deal with the link between $\mathbb{Z}^{1\mathrm{|}1}$ and the $\mathfrak{%
gl}(1\mathrm{|}1)$ superalgebra splitting like
\begin{equation}
\begin{tabular}{lll}
$\mathfrak{gl}(1\mathrm{|}1)$ & $=$ & $\mathfrak{gl}(1\mathrm{|}1)_{\bar{0}%
}\oplus \mathfrak{gl}(1\mathrm{|}1)_{\bar{1}}$ \\
$\mathfrak{gl}(1\mathrm{|}1)_{\bar{0}}$ & $=$ & $\mathfrak{gl}(1)_{b}\oplus
\mathfrak{gl}(1)_{f}$ \\
$\mathfrak{gl}(1\mathrm{|}1)_{\bar{1}}$ & $=$ & $(\mathbf{1}_{b},\mathbf{%
\bar{1}}_{f})\oplus (\mathbf{\bar{1}}_{b},\mathbf{1}_{f})$%
\end{tabular}%
\end{equation}%
we use the graded basis vector change
\begin{equation}
\begin{tabular}{lll}
$\mathbf{\alpha }_{0}$ & $=$ & $\mathbf{b+f}$ \\
$\mathbf{\alpha }_{1}$ & $=$ & $\mathbf{b}-\mathbf{f}$%
\end{tabular}%
\quad ,\quad
\begin{tabular}{lll}
$2\mathbf{b}$ & $=$ & $\mathbf{\alpha }_{0}+\mathbf{\alpha }_{1}$ \\
$2\mathbf{f}$ & $=$ & $\mathbf{\alpha }_{0}-\mathbf{\alpha }_{1}$%
\end{tabular}%
\end{equation}%
with lengths%
\begin{equation}
\mathbf{\alpha }_{0}^{2}=\mathbf{\alpha }_{1}^{2}=0\quad ,\quad \left
\langle \mathbf{\alpha }_{0},\mathbf{\alpha }_{1}\right \rangle =2
\end{equation}%
showing that $\mathbf{\alpha }_{0}$ and $\mathbf{\alpha }$ are isotropic
"roots". The associated pairing matrix is%
\begin{equation}
\left \langle \mathbf{\alpha }_{i},\mathbf{\alpha }_{j}\right \rangle
=\left(
\begin{array}{cc}
0 & 2 \\
2 & 0%
\end{array}%
\right)  \label{beta}
\end{equation}%
The dual vectors solving $\left \langle \mathbf{\lambda }_{i},\mathbf{\alpha
}_{j}\right \rangle =\delta _{ij}$ are given by
\begin{equation}
\begin{tabular}{lll}
$\left \langle \mathbf{\lambda }_{0},\mathbf{\alpha }_{0}\right \rangle $ & $%
=$ & $+1$ \\
$\left \langle \mathbf{\lambda }_{1},\mathbf{\alpha }_{1}\right \rangle $ & $%
=$ & $+1$%
\end{tabular}%
\quad \Rightarrow \quad
\begin{tabular}{lll}
$\mathbf{\lambda }_{0}$ & $=$ & $\frac{1}{2}\mathbf{\alpha }_{1}$ \\
$\mathbf{\lambda }_{1}$ & $=$ & $\frac{1}{2}\mathbf{\alpha }_{0}$%
\end{tabular}%
\quad \Rightarrow \quad \left \langle \mathbf{\lambda }_{i},\mathbf{\lambda }%
_{j}\right \rangle =\frac{1}{2}\left(
\begin{array}{cc}
0 & 1 \\
1 & 0%
\end{array}%
\right)
\end{equation}%
\textbf{(a) The Frame \{}$\mathbf{b;f}$ \textbf{\}}: Using the pairings (\ref%
{pai}), generic site vectors $\boldsymbol{x}_{n,m}=n\mathbf{b+}m\mathbf{f}$
in\ the hyperbolic $\mathbb{Z}^{1,1}$ have indefinite lengths
\begin{equation}
\boldsymbol{x}_{n,m}^{2}=n^{2}-m^{2}
\end{equation}%
showing that $\mathbb{Z}\mathbf{b}\oplus \mathbb{Z}\mathbf{f}$ with origin $%
\mathbf{r}_{0,0}$ has three regions given by the sign of $\boldsymbol{x}%
_{n,m}^{2}$.%
\begin{equation}
\begin{tabular}{|c|c|c|c|}
\hline
$\boldsymbol{x}_{n,m}^{2}$ & $n^{2}>m^{2}$ & $n^{2}=m^{2}$ & $n^{2}<m^{2}$
\\ \hline
{\small Quadratic form} & $+$ & $0$ & $-$ \\ \hline
{\small Causal character} & {\small Time-like } & {\small Light-like} &
{\small Space-like} \\ \hline
\end{tabular}%
\end{equation}%
The corresponding regions are shown in Figure~\textbf{\ref{260}-(a)}: the
time-like sites have positive norm and are represented in red; the
light-like sites have vanishing norm and lie along the two null directions,
represented in green; and the space-like sites have negative norm and are
represented in blue. In particular, the light-like condition
\begin{equation}
r_{n,m}^{\,2}=0\qquad \Leftrightarrow \qquad n=\pm m
\end{equation}%
defines the two isotropic directions generated by $\mathbf{\alpha }_{0}$ and
$\mathbf{\alpha }_{1}$.\newline
Finally, expressing a generic lattice vector $\boldsymbol{x}_{n,m}$ in terms
of the isotropic roots or the fundamental weights gives%
\begin{eqnarray}
\boldsymbol{x}_{n,m} &=&n\mathbf{b}+m\mathbf{f}  \notag \\
&=&\frac{n+m}{2}\mathbf{\alpha }_{0}+\frac{n-m}{2}\mathbf{\alpha }_{1} \\
&=&(n-m)\mathbf{\lambda }_{0}+(n+m)\mathbf{\lambda }_{1}  \notag
\end{eqnarray}%
This expression makes explicit the relation between the original
square-lattice coordinates $(n,m)$, the isotropic-root basis $(\mathbf{%
\alpha }_{0},\mathbf{\alpha }_{1})$, and the dual basis $(\mathbf{\lambda }%
_{0},\mathbf{\lambda }_{1})$. \newline
\textbf{(b) Root \{}$\mathbf{\alpha }_{0};\mathbf{\alpha }_{1}$ \} \textbf{\
and Weight \{}$\mathbf{\lambda }_{0};\mathbf{\lambda }_{1}$ \} \textbf{\
Frames}: Site vectors $\boldsymbol{x}_{n,m}$ on the super root lattice $R_{%
\mathfrak{gl}(1,1)}$ of $\mathfrak{gl}$(1,1)
\begin{equation}
R_{\mathfrak{gl}(1,1)}=\mathbb{Z}\mathbf{\alpha }_{0}\oplus \mathbb{Z}%
\mathbf{\alpha }_{1}\quad ,\quad R_{\mathfrak{gl}(1,1)}\subset \mathbb{Z}%
^{1,1}
\end{equation}%
are given by $n\mathbf{\alpha }_{0}+m\mathbf{\alpha }_{1}$ with algebraic
lengths $\boldsymbol{x}_{n,m}^{2}=2mn.$ A schematic representation of the
extended super root $R_{\mathfrak{gl}(1,1)}$ and the super weight $W_{%
\mathfrak{gl}(1,1)}$ lattices are depicted by the Figure \textbf{\ref{zz}-(a)%
} and the Figure \textbf{\ref{zz}-(b).}
In terms of the canonical \textbf{\{}$\mathbf{b;f}$ \textbf{\}}, the site
vectors $\boldsymbol{x}_{n,m}$ are read as $\left( n+m\right) \mathbf{b}+$ $%
\left( n-m\right) \mathbf{f.}$\newline
Similarly, site vectors $\boldsymbol{y}_{n,m}$ in the extended weight
lattice $W_{\mathfrak{gl}(1,1)}$ of the rank 2 superalgebra $\mathfrak{gl}%
(1,1)$
\begin{equation}
W_{\mathfrak{gl}(1,1)}=\mathbb{Z}\mathbf{\lambda }_{0}\oplus \mathbb{Z}%
\mathbf{\lambda }_{1}\quad ,\quad \mathbb{Z}^{1,1}\subset W_{\mathfrak{gl}%
(1,1)}
\end{equation}%
are generated by the fundamental weight vectors $n\mathbf{\lambda }_{0}+m%
\mathbf{\lambda }_{1}$ with n and m integers. Their algebraic lengths $%
\boldsymbol{y}_{n,m}^{2}=\frac{1}{2}mn$ versus $\boldsymbol{x}_{n,m}=2mn$
for roots lattice and $\left \langle \boldsymbol{x}_{n,m},\boldsymbol{y}%
_{n^{\prime },m^{\prime }}\right \rangle =$ $nn^{\prime }+mm^{\prime }\in $ $%
\mathbb{Z}$.

\subsubsection{One-dimensional sublattices}

The hyperbolic-like square lattice $\mathbb{Z}^{1,1}$ contains two
distinguished 1D isotropic sublattices, namely the diagonal lattice $\mathbb{%
L}_{\alpha _{0}}$ and the anti-diagonal lattice $\mathbb{L}_{\alpha _{1}}$,
generated respectively by the isotropic roots $\mathbf{\alpha }_{0}=\mathbf{b%
}+\mathbf{f}$ and $\mathbf{\alpha }_{1}=\mathbf{b}-\mathbf{f}.$ These two 1D
sublattices are represented by the green lattice sites in Figure~\textbf{\ref%
{260}-(a)}. They are defined by
\begin{equation}
\mathbb{L}_{\alpha _{0}}=\mathbb{Z}\mathbf{\alpha }_{0}\subset \mathbb{Z}%
^{1,1}\quad ,\qquad \mathbb{L}_{\alpha _{1}}=\mathbb{Z}\mathbf{\alpha }%
_{1}\subset \mathbb{Z}^{1,1}
\end{equation}%
Their associated dual lattices are generated by the corresponding dual
vectors:
\begin{equation}
\mathbb{L}_{\alpha _{0}}^{\ast }=\mathbb{Z}\mathbf{\lambda }_{1}\quad
,\qquad \mathbb{L}_{\alpha _{1}}^{\ast }=\mathbb{Z}\mathbf{\lambda }_{0}
\end{equation}%
where $\mathbf{\lambda }_{0}=\frac{1}{2}\mathbf{\alpha }_{1}$ and $\mathbf{%
\lambda }_{1}=\frac{1}{2}\mathbf{\alpha }_{0}.$ These 1D sublattices are
shown by the green sites on the Figure~\textbf{\ref{zz}-(b)}. The
correspondence between these one-dimensional lattices and the associated Lie
(super)algebraic structures can be summarised as follows:
\begin{equation}
\begin{tabular}{|c|c|c|}
\hline
{\small One-dimensional lattice} & {\small Associated algebraic sector} &
{\small Lattice structure} \\ \hline \hline
$\mathbb{L}_{\mathbf{\alpha }_{0}}=\mathbb{Z}\mathbf{\alpha }_{0}$ & $%
\mathfrak{gl}(1)_{\mathbf{\alpha }_{0}}$ & {\small Root lattice} \\ \hline
$\mathbb{L}_{\mathbf{\alpha }_{1}}=\mathbb{Z}\mathbf{\alpha }_{1}$ & $%
\mathfrak{sl}(1\mathrm{|}1)_{\mathbf{\alpha }_{1}}$ & {\small Root lattice}
\\ \hline \hline
$\mathbb{L}_{\mathbf{\alpha }_{0}}^{\ast }=\mathbb{Z}\mathbf{\lambda }_{1}$
& $\mathfrak{sl}(1\mathrm{|}1)_{\mathbf{\alpha }_{1}}$ & {\small Dual lattice%
} \\ \hline
$\mathbb{L}_{\mathbf{\alpha }_{1}}^{\ast }=\mathbb{Z}\mathbf{\lambda }_{0}$
& $\mathfrak{gl}(1)_{\mathbf{\alpha }_{0}}$ & {\small Dual lattice} \\
\hline \hline
\end{tabular}%
\end{equation}%
The 1D dual lattices can also be viewed as weight-lattice extensions of the
corresponding isotropic- root lattices. More precisely, they admit the
following coset decompositions:
\begin{equation}
\mathbb{L}_{\alpha _{1}}^{\ast }=\mathbb{L}_{\alpha _{0}}\cup (\mathbb{L}%
_{\alpha _{0}}+\mathbf{\lambda }_{0})\quad ,\quad \mathbb{L}_{\alpha
_{0}}^{\ast }=\mathbb{L}_{\alpha _{1}}\cup (\mathbb{L}_{\alpha _{1}}+\mathbf{%
\lambda }_{1})
\end{equation}%
Thus, each dual lattice is obtained by superposing two cosets of the
corresponding isotropic-root sublattice. The associated quotient groups are
therefore
\begin{equation}
\mathbb{L}_{\alpha _{1}}^{\ast }/\mathbb{L}_{\alpha _{0}}\simeq \mathbb{Z}%
_{2}\quad ,\quad \mathbb{L}_{\alpha _{0}}^{\ast }/\mathbb{L}_{\alpha
_{1}}\simeq \mathbb{Z}_{2}
\end{equation}%
These $\mathbb{Z}_{2}$ quotient groups characterize the two index-two
lattice extensions.

\subsection{The hyperbolic-like Cubic Lattice $\mathbb{Z}^{p,3-p}$}

For $p+q=3$, we distinguish four possible signatures of the
three-dimensional hyperbolic-like cubic lattice $\mathbb{Z}^{p,q}$ with the
embedding sequence%
\begin{equation*}
R_{\mathfrak{gl}(p|q)}\subset \mathbb{Z}^{p,q}\subset R_{\mathfrak{gl}%
(p|q)}^{\ast }
\end{equation*}
According to the number of even and odd generators, these lattices are
associated with the defining representations of the Lie superalgebras $%
\mathfrak{gl}(p|q)$, as summarized in the following table; see also the
super Dynkin diagrams depicted by the Figure \textbf{\ref{231B} }regarding
the case $\mathfrak{gl}(p|3-p)$:
\begin{equation}
\begin{tabular}{|c|c|c|c|c|c|}
\hline
N & p & q & $\text{Cubic lattice }\mathbb{Z}^{p,q}$ & Lie superalgebra &
Signature \\ \hline
3 & 3 & 0 & $\mathbb{Z}\mathbf{b}_{1}\oplus \mathbb{Z}\mathbf{b}_{2}\oplus
\mathbb{Z}\mathbf{b}_{3}$ & $\mathfrak{gl}(3|0)$ & $(3,0)$ \\ \hline
3 & 2 & 1 & $\mathbb{Z}\mathbf{b}_{1}\oplus \mathbb{Z}\mathbf{b}_{2}\oplus
\mathbb{Z}\mathbf{f}$ & $\mathfrak{gl}(2|1)$ & $(2,1)$ \\ \hline
3 & 1 & 2 & $\mathbb{Z}\mathbf{b}\oplus \mathbb{Z}\mathbf{f}_{1}\oplus
\mathbb{Z}\mathbf{f}_{2}$ & $\mathfrak{gl}(1\mathrm{|}2)$ & $(1\mathrm{,}2)$
\\ \hline
3 & 1 & 2 & $\mathbb{Z}\mathbf{f}_{1}\oplus \mathbb{Z}\mathbf{f}_{2}\oplus
\mathbb{Z}\mathbf{f}_{3}$ & $\mathfrak{gl}(0\mathrm{|}3)$ & $(0\mathrm{,}3)$
\\ \hline
\end{tabular}%
\end{equation}%
Here, the generators $\mathbf{b}_{i}$ and $\mathbf{f}_{a}$ are respectively
assigned even and odd $\mathbb{Z}_{2}$ gradings, with positive and negative
unit norms: $\langle \mathbf{b}_{i},\mathbf{b}_{j}\rangle =\delta _{ij},$ $%
\langle \mathbf{f}_{a},\mathbf{f}_{b}\rangle =-\delta _{ab}$ and $\langle
\mathbf{b}_{i},\mathbf{f}_{a}\rangle =0.$Thus, the corresponding Gram matrix
is
\begin{equation}
\eta _{p,q}=\func{diag}(\underbrace{+1,\ldots ,+1}_{p},\underbrace{-1,\ldots
,-1}_{q})
\end{equation}%
and has signature $(p,q)$.\newline
\textbf{A. Cubic lattice} $\mathbb{Z}^{2,1}:$ In what follows, we
concentrate on the hyperbolic-like cubic lattice $\mathbb{Z}^{2,1}$ and
investigate its relation to the graded simple-root system $\{ \mathbf{\alpha
}_{0},\mathbf{\alpha }_{1},\mathbf{\alpha }_{2}\}$ and the corresponding
fundamental weights $\{ \mathbf{\lambda }_{0},\mathbf{\lambda }_{1},\mathbf{%
\lambda }_{2}\}$ of the Lie superalgebra
\begin{equation}
\begin{tabular}{lll}
$\mathfrak{gl}(2|1)$ & $=$ & $\mathfrak{gl}(2|1)_{\bar{0}}\oplus \mathfrak{gl%
}(2|1)_{\bar{1}}$ \\
$\mathfrak{gl}(2|1)_{\bar{0}}$ & $=$ & $\mathfrak{gl}(2|0)_{\mathbf{b}_{1},%
\mathbf{b}_{2}}\oplus \mathfrak{gl}(0|1)_{\mathbf{f}}$ \\
$\mathfrak{gl}(2|1)_{\bar{1}}$ & $=$ & $(2,\bar{1})\oplus (\bar{2}|1)$%
\end{tabular}%
\end{equation}%
We shall make use of the algebraic decomposition
\begin{equation}
\mathfrak{gl}(2|1)_{\mathbf{b}_{1},\mathbf{b}_{2},\mathbf{f}}\simeq
\mathfrak{gl}(1)_{\mathbf{\alpha }_{0}}\oplus \mathfrak{sl}(2|1)_{\mathbf{%
\alpha }_{1},\mathbf{\alpha }_{2}}
\end{equation}%
which allows us to distinguish the central $\mathfrak{gl}(1)_{\mathbf{\alpha
}_{0}}$ sector from the $\mathfrak{sl}(2|1)_{\mathbf{\alpha }_{1},\mathbf{%
\alpha }_{2}}$ sector. \newline
\textbf{B. Cubic lattice }$\mathbb{Z}^{1,2}:$ A similar construction can be
carried out for the opposite-signature cubic lattice $\mathbb{Z}^{1,2}$,
associated with $\mathfrak{gl}(1|2)$.
\begin{equation}
\begin{tabular}{lll}
$\mathfrak{gl}(1|2)$ & $=$ & $\mathfrak{gl}(1|2)_{\bar{0}}\oplus \mathfrak{gl%
}(1|2)_{\bar{1}}$ \\
$\mathfrak{gl}(1|2)_{\bar{0}}$ & $=$ & $\mathfrak{gl}(1|2)_{\mathbf{b}%
}\oplus \mathfrak{gl}(1|2)_{\mathbf{f}_{1},\mathbf{f}_{2}}$ \\
$\mathfrak{gl}(1|2)_{\bar{1}}$ & $=$ & $(1,\bar{2})\oplus (|\bar{1},2)$%
\end{tabular}%
\end{equation}%
and%
\begin{equation}
\mathfrak{gl}(1|2)_{\mathbf{b},\mathbf{f}_{1},\mathbf{f}_{2}}\simeq
\mathfrak{gl}(1)_{\mathbf{\alpha }_{0}}\oplus \mathfrak{sl}(1|2)_{\mathbf{%
\alpha }_{1},\mathbf{\alpha }_{2}}
\end{equation}%
Rather than repeating the complete analysis, we shall restrict ourselves to
presenting the main results for this case.

\subsubsection{The Hyperbolic-like Lattice $\mathbb{Z}^{2,1}$}

\begin{figure}[tbph]
\begin{center}
\includegraphics[width=16cm]{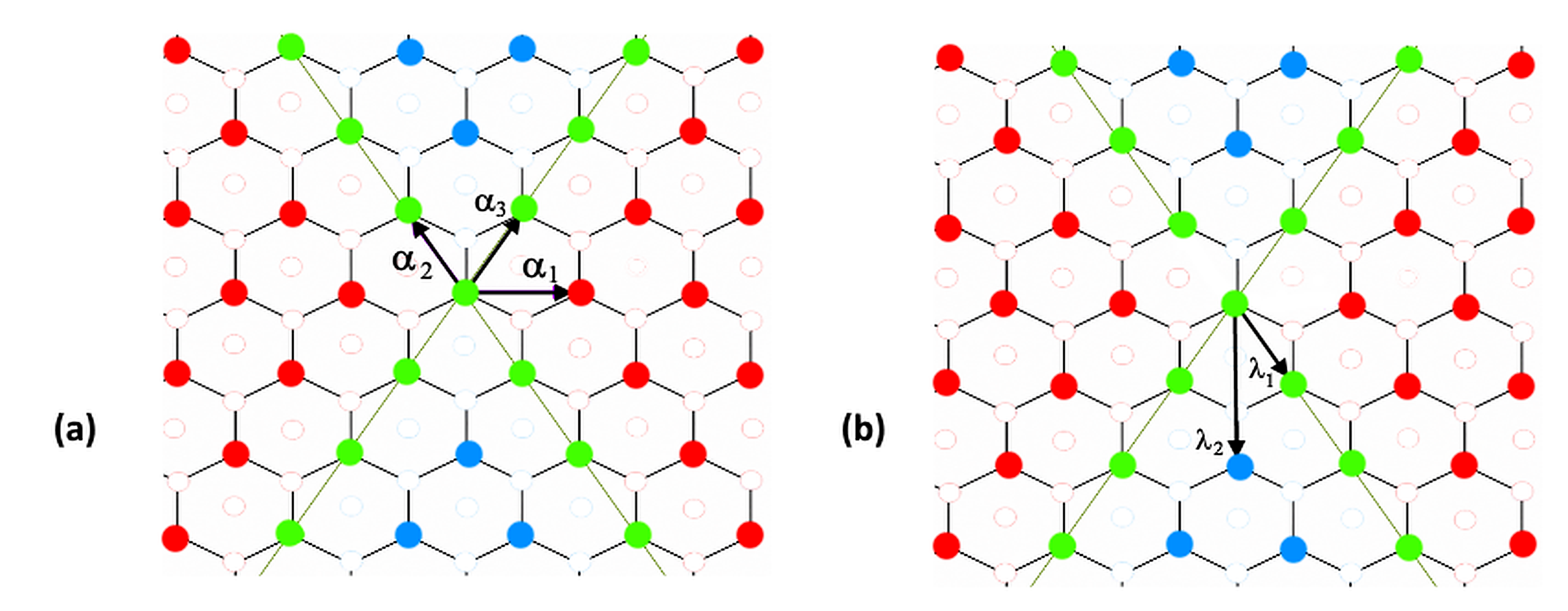}
\end{center}
\par
\vspace{-0.5cm}
\caption{\textbf{(a) }Root lattice R$_{sl(2|1)}$ of sl($2|1$) generated by
the simple root basis ($\mathbf{\protect \alpha }_{1},\mathbf{\protect \alpha }%
_{2}$). This lattice has three region: (\textbf{i}) in green color a light
like cone generated by odd isotropic roots. (ii) a time-like region in blue
generated by odd non isotropic roots. (iii) a space-like in red color
generated by bosonic roots. (\textbf{b}) the Dual lattice R$_{sl(2|1)}^{\ast
}$ is isomorphic to R$_{sl(2|1)}$.}
\label{251}
\end{figure}

We now consider particular 1D- and 2D- sublattices embedded in the
three-dimensional hyperbolic-like cubic lattice
\begin{equation}
\mathbb{Z}^{2,1}=\mathbb{Z}\mathbf{b}_{1}\oplus \mathbb{Z}\mathbf{b}%
_{2}\oplus \mathbb{Z}\mathbf{f}
\end{equation}%
\textbf{A. One-dimensional Sublattices}:\newline
One-dimensional sublattices of the cubic $\mathbb{Z}^{2,1}$ that are
directly linked with the Lie sub-superalgebras of $gl(2|1)\simeq \mathfrak{gl%
}(1)_{\mathbf{\alpha }_{0}}\oplus \mathfrak{sl}(2|1)_{\mathbf{\alpha }_{1},%
\mathbf{\alpha }_{2}}$ can be obtained by performing the basis change
\begin{equation}
\begin{tabular}{lll}
$\mathbf{\alpha }_{1}$ & $=$ & $\mathbf{b}_{1}-\mathbf{b}_{2}$ \\
$\mathbf{\alpha }_{2}$ & $=$ & $\mathbf{b}_{2}-\mathbf{f}$ \\
$\mathbf{\alpha }_{0}$ & $=$ & $\mathbf{b}_{1}+\mathbf{b}_{2}-\mathbf{f}$%
\end{tabular}%
\quad ,\quad
\begin{tabular}{lll}
$\mathbf{b}_{1}$ & $=$ & $\mathbf{\alpha }_{0}-\mathbf{\alpha }_{2}$ \\
$\mathbf{b}_{2}$ & $=$ & $\mathbf{\alpha }_{0}-\mathbf{\alpha }_{1}-\mathbf{%
\alpha }_{2}$ \\
$\mathbf{f}$ & $=$ & $\mathbf{\alpha }_{0}-\mathbf{\alpha }_{1}-2\mathbf{%
\alpha }_{2}$%
\end{tabular}%
\end{equation}%
with intersection matrix in the basis $\left( \mathbf{\alpha }_{0},\mathbf{%
\alpha }_{1},\mathbf{\alpha }_{2}\right) :$%
\begin{equation}
\left \langle \mathbf{\alpha }_{i},\mathbf{\alpha }_{j}\right \rangle
=\left(
\begin{array}{ccc}
1 & 0 & 0 \\
0 & 2 & -1 \\
0 & -1 & 0%
\end{array}%
\right) \quad ,\quad \det \left( \left \langle \mathbf{\alpha }_{i},\mathbf{%
\alpha }_{j}\right \rangle \right) =-1
\end{equation}%
showing that $\mathbf{\alpha }_{1}$ is an even root ($\mathbf{\alpha }%
_{1}^{2}=2$); while $\mathbf{\alpha }_{2}$ is an odd isotropic simple root ($%
\mathbf{\alpha }_{2}^{2}=0$). Notice that $\mathbf{\alpha }_{3}\equiv
\mathbf{\alpha }_{1}+\mathbf{\alpha }_{2}$ is an odd isotropic root $\mathbf{%
b}_{3}-\mathbf{f}$ indicating that the positive root system $\Delta
_{sl(2|1)}^{+}=\left \{ \mathbf{\alpha }_{1},\mathbf{\alpha }_{2},\mathbf{%
\alpha }_{3}\right \} $ of $\mathfrak{sl}(2|1)_{\mathbf{\alpha }_{1},\mathbf{%
\alpha }_{2}}$ has one bosonic-like root and two odd isotropic ones. The
fundamental weight vectors are:
\begin{equation}
\begin{tabular}{lll}
$\mathbf{\lambda }_{0}$ & $=$ & $+\mathbf{\alpha }_{0}$ \\
$\mathbf{\lambda }_{1}$ & $=$ & $-\mathbf{\alpha }_{2}$ \\
$\mathbf{\lambda }_{2}$ & $=$ & $-\mathbf{\alpha }_{1}-2\mathbf{\alpha }_{2}$%
\end{tabular}%
\quad ,\quad \left \langle \mathbf{\lambda }_{i},\mathbf{\lambda }_{j}\right
\rangle =\left(
\begin{array}{ccc}
1 & 0 & 0 \\
0 & 0 & -1 \\
0 & -1 & -2%
\end{array}%
\right)
\end{equation}%
with $\det \left \langle \mathbf{\lambda }_{i},\mathbf{\lambda }_{j}\right
\rangle =-1$ and $\mathbf{\lambda }_{1}-\mathbf{\lambda }_{2}=\mathbf{\alpha
}_{1}+\mathbf{\alpha }_{2}$. Particular one- dimensional sublattices of $%
\mathbb{Z}^{2,1}$ are given by
\begin{equation}
\mathbb{L}_{\mathbf{\alpha }_{0}}=\mathbb{Z}\mathbf{\alpha }_{0}\quad ,\quad
\mathbb{L}_{\mathbf{\alpha }_{1}}=\mathbb{Z}\mathbf{\alpha }_{1}\quad ,\quad
\mathbb{L}_{\mathbf{\alpha }_{2}}=\mathbb{Z}\mathbf{\alpha }_{2}
\end{equation}%
Their duals $\mathbb{L}_{\mathbf{\alpha }_{i}}^{\ast }$ are%
\begin{equation}
\begin{tabular}{lllll}
$\mathbb{L}_{\mathbf{\alpha }_{0}}^{\ast }$ & $=$ & $\mathbb{Z}\mathbf{%
\lambda }_{0}$ & $=$ & $\mathbb{Z}\mathbf{\alpha }_{0}$ \\
$\mathbb{L}_{\mathbf{\alpha }_{1}}^{\ast }$ & $=$ & $\mathbb{Z}\mathbf{%
\lambda }_{1}$ & $=$ & $\mathbb{Z}\mathbf{\alpha }_{2}$ \\
$\mathbb{L}_{\mathbf{\alpha }_{2}}^{\ast }$ & $=$ & $\mathbb{Z}\mathbf{%
\lambda }_{2}$ & $=$ & $\mathbb{Z}\left( \mathbf{\alpha }_{1}+2\mathbf{%
\alpha }_{2}\right) $%
\end{tabular}%
\end{equation}%
These 1D sublattices are associated with the root and weight lattices of
subalgebras of gl($2|1$) as collected below.%
\begin{equation}
\begin{tabular}{|c|c|c|}
\hline
1D root sublattice & 1D weight sublattice & Lie algebra \\ \hline
$\mathbb{L}_{\mathbf{\alpha }_{0}}=\mathbb{Z}\mathbf{\alpha }_{0}$ & $%
\mathbb{L}_{\mathbf{\alpha }_{0}}^{\ast }=\mathbb{Z}\mathbf{\lambda }_{0}$ &
gl(1)$_{\mathbf{\alpha }_{0}}$ \\ \hline
$\mathbb{L}_{\mathbf{\alpha }_{1}}=\mathbb{Z}\mathbf{\alpha }_{1}$ & $%
\mathbb{L}_{\mathbf{\alpha }_{1}}^{\ast }=\mathbb{Z}\mathbf{\lambda }_{1}$ &
sl(2)$_{\mathbf{\alpha }_{1}}$ \\ \hline
$\mathbb{L}_{\mathbf{\alpha }_{2}}=\mathbb{Z}\mathbf{\alpha }_{2}$ & $%
\mathbb{L}_{\mathbf{\alpha }_{2}}^{\ast }=\mathbb{Z}\mathbf{\lambda }_{2}$ &
sl($1|1$)$_{\mathbf{\alpha }_{2}}$ \\ \hline
\end{tabular}%
\end{equation}%
\textbf{B. Two-dimensional Sublattices}:\newline
Special examples of two- dimensional lattices of $\mathbb{Z}^{2,1}$ are
given by the root $R_{sl_{2|1}}$ and the $R_{sl_{2|1}}^{\ast }$ lattices of
sl($2|1$)$_{\mathbf{\alpha }_{1},\mathbf{\alpha }_{2}}$.%
\begin{equation}
R_{sl_{2|1}}=\mathbb{Z}\mathbf{\alpha }_{1}\oplus \mathbb{Z}\mathbf{\alpha }%
_{2}\quad ,\quad R_{sl_{2|1}}^{\ast }=\mathbb{Z}\mathbf{\lambda }_{1}\oplus
\mathbb{Z}\mathbf{\lambda }_{2}
\end{equation}%
with pairing matrices%
\begin{equation*}
\left \langle \mathbf{\alpha }_{i},\mathbf{\alpha }_{j}\right \rangle
_{sl_{2|1}}=\left(
\begin{array}{cc}
{\small 2} & {\small -1} \\
{\small -1} & {\small 0}%
\end{array}%
\right) ,\quad \left \langle \mathbf{\lambda }_{i},\mathbf{\lambda }%
_{j}\right \rangle _{sl_{2|1}}=\left(
\begin{array}{cc}
{\small 0} & {\small -1} \\
{\small -1} & {\small -2}%
\end{array}%
\right) ,\quad \left \langle \mathbf{\lambda }_{i},\mathbf{\alpha }%
_{j}\right \rangle _{sl_{2|1}}=\left(
\begin{array}{cc}
{\small 1} & {\small 0} \\
{\small 0} & {\small 1}%
\end{array}%
\right)
\end{equation*}%
with $\mathbf{\lambda }_{1}=-\mathbf{\alpha }_{2},$ $\mathbf{\lambda }_{2}=-%
\mathbf{\alpha }_{1}-2\mathbf{\alpha }_{2}$ and $\mathbf{\lambda }_{1}-%
\mathbf{\lambda }_{2}=\mathbf{\alpha }_{1}+\mathbf{\alpha }_{2}$; and the
unimodular property%
\begin{equation}
\left \vert \det \left \langle \mathbf{\alpha }_{i},\mathbf{\alpha }%
_{j}\right \rangle _{sl_{2|1}}\right \vert =1\quad ,\quad \left \vert \det
\left \langle \mathbf{\lambda }_{i},\mathbf{\lambda }_{j}\right \rangle
_{sl_{2|1}}\right \vert =1
\end{equation}%
Unlike the root lattice $R_{sl_{3}}$ of sl(3) for which,
\begin{equation*}
\det \left \langle \mathbf{\alpha }_{i},\mathbf{\alpha }_{j}\right \rangle
_{sl_{3}}=1
\end{equation*}%
the root lattice $R_{sl_{2|1}}$ of the super sl($2|1$) is an even integer
unimodular (self dual) lattice. This lattice is depicted by the \textbf{%
Figure \ref{251} }where here the three colors designate the parity of the
roots and their isotropy or not. The red color designates bosonic-like roots
with positive length; they live outside the vertical cone. The green color
designates odd isotropic root; they live on the light-like cone. The blue
color designates odd non isotropic roots; they live inside the vertical
cone.
To exhibit this feature, we calculate the algebraic lengths of the site
vectors $\boldsymbol{x}_{\mathbf{n}}=n_{1}\mathbf{\alpha }_{1}+n_{2}\mathbf{%
\alpha }_{2}$ in $R_{sl_{2|1}}$ and the $\mathbf{k}_{\mathbf{m}}=m_{1}%
\mathbf{\lambda }_{1}+m_{2}\mathbf{\lambda }_{2}$ in $R_{sl_{2|1}}^{\ast }$.
They are given by%
\begin{equation}
\boldsymbol{x}_{\mathbf{n}}^{2}=2n_{1}\left( n_{1}-n_{2}\right) \in 2\mathbb{%
Z}\quad ,\quad \mathbf{k}_{\mathbf{m}}^{2}=-2m_{2}\left( m_{2}+m_{1}\right)
\in 2\mathbb{Z}
\end{equation}%
They are even integers; but they have indefinite sign. Indeed, the $%
\boldsymbol{x}_{\mathbf{n}}^{2}$ vanish for%
\begin{equation}
\boldsymbol{x}_{\mathbf{n}}^{2}=0\quad \Rightarrow \quad \boldsymbol{x}_{%
\mathbf{n}}=\left \{
\begin{array}{c}
n_{2}\mathbf{\alpha }_{2} \\
n_{3}\mathbf{\alpha }_{3}%
\end{array}%
\right. \quad ,\quad \mathbf{\alpha }_{3}=\mathbf{\alpha }_{1}+\mathbf{%
\alpha }_{2}
\end{equation}%
and%
\begin{equation}
\begin{tabular}{llll}
sign$\left( \boldsymbol{x}_{\mathbf{n}}^{2}\right) $ & $\boldsymbol{x}_{%
\mathbf{n}}^{2}=0$ & $\boldsymbol{x}_{\mathbf{n}}^{2}>0$ & $\boldsymbol{x}_{%
\mathbf{n}}^{2}<0$ \\
constraints & $n_{1}^{2}=n_{1}n_{2}$ & $n_{1}^{2}>n_{1}n_{2}$ & $%
n_{1}^{2}<n_{1}n_{2}$%
\end{tabular}
\label{sign}
\end{equation}%
Similarly, we have%
\begin{equation}
\mathbf{k}_{\mathbf{m}}^{2}=0\quad \Rightarrow \quad \mathbf{k}_{\mathbf{m}%
}=\left \{
\begin{array}{l}
m_{1}\mathbf{\lambda }_{1} \\
m\left( \mathbf{\lambda }_{1}-\mathbf{\lambda }_{2}\right)%
\end{array}%
\right. =\left \{
\begin{array}{c}
-m_{1}\mathbf{\alpha }_{2} \\
m\mathbf{\alpha }_{3}%
\end{array}%
\right.
\end{equation}

\subsubsection{The Hyperbolic-like Lattice $\mathbb{Z}^{1,2}$}

In this subsection, we give the results for the cubic lattice
\begin{equation}
\mathbb{Z}^{1,2}=\mathbb{Z}\mathbf{b}\oplus \mathbb{Z}\mathbf{f}_{1}\oplus
\mathbb{Z}\mathbf{f}_{2}
\end{equation}%
with%
\begin{equation}
\left \langle \mathbf{f}_{i},\mathbf{f}_{j}\right \rangle =-\delta
_{ij},\quad \left \langle \mathbf{f}_{i},\mathbf{b}\right \rangle =0,\quad
\mathbf{b}^{2}=1
\end{equation}%
in link with the Lie superalgebra gl($1|2$) which is isomorphic to $gl(1)_{%
\mathbf{\alpha }_{0}}\oplus sl(1|2)_{\mathbf{\alpha }_{1},\mathbf{\alpha }%
_{2}}.$ \newline
As for $sl(3)$ and the super $sl(2|1)$, the Lie superalgebra $sl(1|2)$ has a
quite similar simple root basis sets $\Pi _{sl_{1|2}}^{\text{(a)}}$ and
positive root systems $\Delta _{sl_{1|2}}^{+\text{(a)}}$. Recall that cubic
lattices for $sl(3)$ and $sl(2|1)$ are as%
\begin{equation}
\begin{tabular}{lllll}
$sl(3)$ & : & $\mathbb{Z}^{3,0}$ & $=$ & $\mathbb{Z}\mathbf{b}_{1}\oplus
\mathbb{Z}\mathbf{b}_{2}\oplus \mathbb{Z}\mathbf{b}_{3}$ \\
$sl(2|1)$ & : & $\mathbb{Z}^{2,1}$ & $=$ & $\mathbb{Z}\mathbf{b}_{1}\oplus
\mathbb{Z}\mathbf{b}_{2}\oplus \mathbb{Z}\mathbf{f}$%
\end{tabular}%
\end{equation}%
and the associated root sets are like%
\begin{equation}
\begin{tabular}{lll}
$\Pi _{sl_{3}}$ & $=$ & $\left \{ \mathbf{\alpha }_{1}^{sl_{3}},\mathbf{%
\alpha }_{2}^{sl_{3}}\right \} $ \\
$\Pi _{sl_{2|1}}^{\text{(a)}}$ & $=$ & $\left \{ \mathbf{\alpha }%
_{1}^{sl_{2|1}},\mathbf{\alpha }_{2}^{sl_{2|1}}\right \} ^{\text{(a)}}$%
\end{tabular}%
\quad ,\quad
\begin{tabular}{lll}
$\Delta _{sl_{3}}^{+}$ & $=$ & $\left \{ \mathbf{\alpha }_{1}^{sl_{3}},%
\mathbf{\alpha }_{2}^{sl_{3}},\mathbf{\alpha }_{3}^{sl_{3}}\right \} $ \\
$\Pi _{sl_{2|1}}^{+\text{(a)}}$ & $=$ & $\left \{ \mathbf{\alpha }%
_{1}^{sl_{2|1}},\mathbf{\alpha }_{2}^{sl_{2|1}},\mathbf{\alpha }%
_{3}^{sl_{2|1}}\right \} ^{\text{(a)}}$%
\end{tabular}%
\end{equation}%
The sets $\Pi _{sl_{1|2}}^{\text{(a)}}$ and $\Delta _{sl_{1|2}}^{+\text{(a)}%
} $ of the Lie superalgebra $sl(1|2)$ are given by
\begin{equation}
\Pi _{sl_{1|2}}^{\text{(a)}}=\left \{ \mathbf{\alpha }_{1}^{sl_{2|1}},%
\mathbf{\alpha }_{2}^{sl_{2|1}}\right \} ^{\text{(a)}}\quad ,\quad \Delta
_{sl_{1|2}}^{+\text{(a)}}=\left \{ \mathbf{\alpha }_{1}^{sl_{1|2}},\mathbf{%
\alpha }_{2}^{sl_{1|2}},\mathbf{\alpha }_{3}^{sl_{1|2}}\right \} ^{\text{(a)}%
}
\end{equation}%
but they are realised differently; for illustration, see the super Dynkin
diagrams depicted by the Figure \textbf{\ref{231B} }from which we lean the
corresponding Gram matrices.

\paragraph{\textbf{A.} Realisation of Roots and Weights of $\mathfrak{sl}%
(1|2):$}

\begin{figure}[tbph]
\begin{center}
\includegraphics[width=14cm]{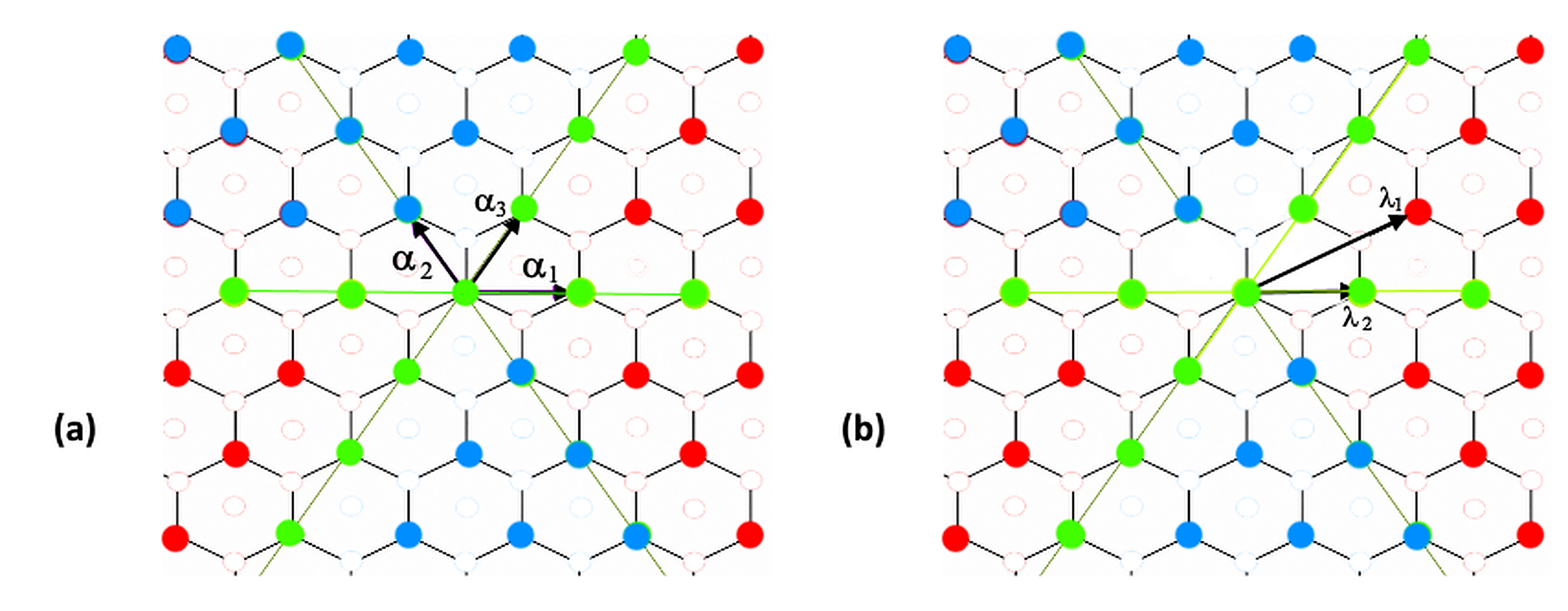}
\end{center}
\par
\vspace{-0.5cm}
\caption{\textbf{(a) }Root lattice R$_{sl(1|2)}$ of sl($1|2$) generated by
the simple root basis ($\mathbf{\protect \alpha }_{1},\mathbf{\protect \alpha }%
_{2}$). (\textbf{b}) the Dual lattice R$_{sl(1|2)}^{\ast }$ is isomorphic to
R$_{sl(2|1)}$.}
\label{252}
\end{figure}

The construction of the root and weight systems of $\mathfrak{sl}(1|2)$
follows the same general strategy as that developed for $\mathfrak{sl}(2|1)$%
, but with the roles of the even and odd basis directions interchanged. More
precisely, the defining $(1|2)$-dimensional superspace of $\mathfrak{sl}%
(1|2) $ contains one even basis direction and two odd basis directions.
Accordingly, its associated hyperbolic-like lattice is realised using one
positive-norm generator $\mathbf{b}$ and two negative-norm generators $%
\mathbf{f}_{1},\mathbf{f}_{2}$:
\begin{equation}
\mathbb{Z}^{1,2}=\mathbb{Z}\mathbf{b}\oplus \mathbb{Z}\mathbf{f}_{1}\oplus
\mathbb{Z}\mathbf{f}_{2}
\end{equation}%
This should be contrasted with the corresponding realisations of $\mathfrak{%
sl}(2|1)$ and $\mathfrak{sl}(3)$:%
\begin{equation}
\begin{tabular}{lll}
$\mathfrak{sl}(1|2)$ & $:$ & $\{ \mathbf{b};\mathbf{f}_{1},\mathbf{f}_{2}\}$
\\
$\mathfrak{sl}(2|1)$ & $:$ & $\{ \mathbf{b}_{1},\mathbf{b}_{2};\mathbf{f}\}$
\\
$\mathfrak{sl}(3)$ & $:$ & $\{ \mathbf{b}_{1},\mathbf{b}_{2},b_{3}\}$%
\end{tabular}%
\end{equation}%
Thus, the numbers of positive- and negative-norm generators are respectively
$(1,2)$ for $\mathfrak{sl}(1|2)$, $(2,1)$ for $\mathfrak{sl}(2|1)$, and $%
(3,0)$ for $\mathfrak{sl}(3)$.\newline
These different signatures lead to distinct realisations of the graded root
systems and their associated weight vectors. In particular, they affect the
quadratic norms of the roots, $\langle \mathbf{\alpha }_{I},\mathbf{\alpha }%
_{I}\rangle $, as well as the off-diagonal pairings between distinct roots.
The corresponding Gram matrices are defined by $K_{IJ}=\langle \mathbf{%
\alpha }_{I},\mathbf{\alpha }_{J}\rangle .$ \newline
The purpose of this subsection is to construct explicitly the simple-root
and fundamental-weight systems of $\mathfrak{sl}(1|2)$, determine their
pairing matrices, and compare the resulting lattice structures with those
previously obtained for $\mathfrak{sl}(2|1)$ and $\mathfrak{sl}(3)$.\newline
\textbf{(a). Realisation I with odd roots} $\left \{ \mathbf{\alpha }_{1},%
\mathbf{\alpha }_{3}\right \} $\textbf{: }\newline
A first realisation of the simple roots $\left \{ \mathbf{\alpha }_{1},%
\mathbf{\alpha }_{2}\right \} $ of $\mathfrak{sl}(1|2)$ is given by the one
associated with the basis vector ordering $\left( \mathbf{b},\mathbf{f}_{1},%
\mathbf{f}_{2}\right) $. It reads as%
\begin{equation}
\begin{tabular}{lll}
$\mathbf{\alpha }_{1}$ & $=$ & $\mathbf{b}-\mathbf{f}_{1}$ \\
$\mathbf{\alpha }_{2}$ & $=$ & $\mathbf{f}_{1}-\mathbf{f}_{2}$ \\
$\mathbf{\alpha }_{0}$ & $=$ & $\mathbf{b}-\mathbf{f}_{1}-\mathbf{f}_{2}$%
\end{tabular}%
\quad ,\quad
\begin{tabular}{lll}
$\mathbf{b}$ & $=$ & $2\mathbf{\alpha }_{1}+\mathbf{\alpha }_{2}-\mathbf{%
\alpha }_{0}$ \\
$\mathbf{f}_{1}$ & $=$ & $\mathbf{\alpha }_{1}+\mathbf{\alpha }_{2}-\mathbf{%
\alpha }_{0}$ \\
$\mathbf{f}_{2}$ & $=$ & $\mathbf{\alpha }_{1}-\mathbf{\alpha }_{0}$%
\end{tabular}%
\end{equation}%
The Gram matrix in the basis $\left( \mathbf{\alpha }_{0},\mathbf{\alpha }%
_{1},\mathbf{\alpha }_{2}\right) $ is given by:
\begin{equation}
\left \langle \mathbf{\alpha }_{i},\mathbf{\alpha }_{j}\right \rangle ^{%
\text{(1)}}=\left(
\begin{array}{ccc}
-1 & 0 & 0 \\
0 & 0 & +1 \\
0 & +1 & -2%
\end{array}%
\right) \quad ,\quad \det \left( \left \langle \mathbf{\alpha }_{i},\mathbf{%
\alpha }_{j}\right \rangle ^{\text{(1)}}\right) =1
\end{equation}%
This quadratic pairing shows that $\mathbf{\alpha }_{1}$ is an odd isotropic
root
\begin{equation}
\mathbf{\alpha }_{1}^{2}=0\quad ,\quad p\left( \mathbf{\alpha }_{1}\right) =1
\end{equation}%
while $\mathbf{\alpha }_{2}$ is an odd non isotropic simple root%
\begin{equation}
\mathbf{\alpha }_{2}^{2}=-2\quad ,\quad p\left( \mathbf{\alpha }_{2}\right)
=1
\end{equation}%
Notice that the composed root $\mathbf{\alpha }_{3}\equiv \mathbf{\alpha }%
_{1}+\mathbf{\alpha }_{2}$ is also an odd isotropic root $\mathbf{b}-\mathbf{%
f}_{2}$ indicating the the positive root system $\Delta _{\mathfrak{sl}%
(1|2)}^{+^{\text{(1)}}}=\left \{ \mathbf{\alpha }_{1},\mathbf{\alpha }_{2},%
\mathbf{\alpha }_{3}\right \} ^{^{\text{(1)}}}$ has three odd roots, two of
them isotropic. The fundamental weight vectors $\mathbf{\lambda }_{i}$ dual
to $\mathbf{\alpha }_{i}$ are given by
\begin{equation}
\begin{tabular}{lll}
$\mathbf{\lambda }_{0}$ & $=$ & $-\mathbf{\alpha }_{0}$ \\
$\mathbf{\lambda }_{1}$ & $=$ & $2\mathbf{\alpha }_{1}+\mathbf{\alpha }_{2}$
\\
$\mathbf{\lambda }_{2}$ & $=$ & $\mathbf{\alpha }_{1}$%
\end{tabular}%
,\quad \left \langle \mathbf{\lambda }_{i},\mathbf{\lambda }_{j}\right
\rangle ^{^{\text{(1)}}}=\left(
\begin{array}{ccc}
-1 & 0 & 0 \\
0 & 2 & 1 \\
0 & 1 & 0%
\end{array}%
\right) ,\quad \det \left \langle \mathbf{\lambda }_{i},\mathbf{\lambda }%
_{j}\right \rangle ^{^{\text{(1)}}}=1
\end{equation}%
with $\mathbf{\lambda }_{1}=2\mathbf{\alpha }_{1}+\mathbf{\alpha }_{2},$ $%
\mathbf{\lambda }_{2}=\mathbf{\alpha }_{1}$ and $\mathbf{\lambda }_{1}-%
\mathbf{\lambda }_{2}=\mathbf{\alpha }_{1}+\mathbf{\alpha }_{2}$.\newline
The root and weight lattices of $\mathfrak{sl}(1|2)$\ are depicted by the
Figure \textbf{\ref{252}-(a) and (b).}

\textbf{(b). Realisation II with odd roots} $\left \{ \mathbf{\alpha }_{1},%
\mathbf{\alpha }_{2}\right \} $:\newline
Here, the simple roots $\left \{ \mathbf{\alpha }_{1},\mathbf{\alpha }%
_{2}\right \} $ of $\mathfrak{sl}(1|2)$ are associated with the ordering $%
\left( \mathbf{f}_{1},\mathbf{b},\mathbf{f}_{2}\right) $.
\begin{equation}
\begin{tabular}{lll}
$\mathbf{\alpha }_{1}$ & $=$ & $\mathbf{f}_{1}-\mathbf{b}$ \\
$\mathbf{\alpha }_{2}$ & $=$ & $\mathbf{b}-\mathbf{f}_{2}$ \\
$\mathbf{\alpha }_{0}$ & $=$ & $\mathbf{f}_{1}-\mathbf{b}-\mathbf{f}_{2}$%
\end{tabular}%
,\quad \left \langle \mathbf{\alpha }_{i},\mathbf{\alpha }_{j}\right \rangle
^{\text{(2)}}=\left(
\begin{array}{ccc}
-1 & 0 & 0 \\
0 & 0 & -1 \\
0 & -1 & 0%
\end{array}%
\right) ,\quad \det \left( \left \langle \mathbf{\alpha }_{i},\mathbf{\alpha
}_{j}\right \rangle ^{\text{(2)}}\right) =1
\end{equation}%
\textbf{(c). Realisation III with odd roots} $\left \{ \mathbf{\alpha }_{2},%
\mathbf{\alpha }_{3}\right \} $\textbf{:}\newline
In this case, the simple roots $\left \{ \mathbf{\alpha }_{1},\mathbf{\alpha
}_{2}\right \} $ of $\mathfrak{sl}(1|2)$ are associated with the ordering $%
\left( \mathbf{f}_{1},\mathbf{f}_{2},\mathbf{b}\right) $.
\begin{equation}
\begin{tabular}{lll}
$\mathbf{\alpha }_{1}$ & $=$ & $\mathbf{f}_{1}-\mathbf{f}_{2}$ \\
$\mathbf{\alpha }_{2}$ & $=$ & $\mathbf{f}_{2}-\mathbf{b}$ \\
$\mathbf{\alpha }_{0}$ & $=$ & $\mathbf{f}_{1}+\mathbf{f}_{2}-\mathbf{b}$%
\end{tabular}%
,\quad \left \langle \mathbf{\alpha }_{i},\mathbf{\alpha }_{j}\right \rangle
^{\text{(3)}}=\left(
\begin{array}{ccc}
-1 & 0 & 0 \\
0 & -2 & +1 \\
0 & +1 & 0%
\end{array}%
\right) ,\quad \det \left( \left \langle \mathbf{\alpha }_{i},\mathbf{\alpha
}_{j}\right \rangle ^{\text{(3)}}\right) =1
\end{equation}

\paragraph{\textbf{B.} Root parings in $\mathfrak{sl}(p|q)$ with $p+q=3:$}

Here we collect the results regarding the quadratic pairings $\left \langle
\mathbf{\alpha }_{I},\mathbf{\alpha }_{J}\right \rangle $ of the the simple
roots $\mathbf{\alpha }_{1}$ and $\mathbf{\alpha }_{2}$ of the Lie
superalgebras%
\begin{equation}
sl(p|q)\quad \text{with\quad }p+q=3
\end{equation}%
As we various types, we label these pairings like%
\begin{equation}
C_{sl_{p|q}}^{\text{(a)}}=\left \langle \mathbf{\alpha }_{I},\mathbf{\alpha }%
_{J}\right \rangle ^{\text{(a)}}
\end{equation}%
(\textbf{a). case of} $\mathfrak{sl}(3|0)$ \textbf{and} $\mathfrak{sl}(0|3)$%
\newline
For these algebras, we have one type of paring for each,%
\begin{equation}
C_{sl_{3|0}}=\left(
\begin{array}{cc}
2 & -1 \\
-1 & 2%
\end{array}%
\right) \quad \text{,\quad }C_{sl_{0|3}}=\left(
\begin{array}{cc}
-2 & 1 \\
1 & -2%
\end{array}%
\right)
\end{equation}%
from which we learn $C_{sl_{0|3}}=-C_{sl_{3|0}}$ and%
\begin{equation}
\det C_{sl_{3|0}}=3=\det C_{sl_{0|3}}
\end{equation}%
\textbf{(b). case of} $\mathfrak{sl}(2|1)$\newline
For this superalgebra, we have three types of pairings%
\begin{equation}
C_{sl_{2|1}}^{\text{(1)}}=\left(
\begin{array}{cc}
2 & -1 \\
-1 & 0%
\end{array}%
\right) \text{,\quad }C_{sl_{2|1}}^{\text{(2)}}=\left(
\begin{array}{cc}
0 & 1 \\
1 & 0%
\end{array}%
\right) \text{,\quad }C_{sl_{2|1}}^{\text{(3)}}=\left(
\begin{array}{cc}
0 & -1 \\
-1 & 2%
\end{array}%
\right)
\end{equation}%
with%
\begin{equation}
\det C_{sl_{2|1}}^{\text{(a)}}=-1
\end{equation}%
\textbf{(c). case of} $\mathfrak{sl}(1|2)$\newline
For this superalgebra, we have three types of pairings%
\begin{equation}
C_{sl_{1|2}}^{\text{(1)}}=\left(
\begin{array}{cc}
0 & +1 \\
+1 & -2%
\end{array}%
\right) \text{,\quad }C_{sl_{1|2}}^{\text{(2)}}=\left(
\begin{array}{cc}
0 & -1 \\
-1 & 0%
\end{array}%
\right) \text{,\quad }C_{sl_{1|2}}^{\text{(3)}}=\left(
\begin{array}{cc}
-2 & +1 \\
+1 & 0%
\end{array}%
\right)
\end{equation}%
with%
\begin{equation}
\det C_{sl_{1|2}}^{\text{(a)}}=-1
\end{equation}

\paragraph{\textbf{C.} Root $R_{sl_{1|2}}$ and Weight $W_{sl_{1|2}}$
Lattices:\newline
}

\textbf{(a). One-dimensional Sublattices}: Particular one- dimensional
sublattices in $\mathbb{Z}^{1,2}$ with links to gl($1|2$) are collected below%
\begin{equation}
\begin{tabular}{|c|c|}
\hline
{\small 1D root sublattice} & {\small 1D weight sublattice} \\ \hline
$\mathbb{L}_{\mathbf{\alpha }_{0}}=\mathbb{Z}\mathbf{\alpha }_{0}$ & $%
\mathbb{L}_{\mathbf{\alpha }_{0}}^{\ast }=\mathbb{Z}\mathbf{\lambda }_{0}$
\\ \hline
$\mathbb{L}_{\mathbf{\alpha }_{1}}=\mathbb{Z}\mathbf{\alpha }_{1}$ & $%
\mathbb{L}_{\mathbf{\alpha }_{1}}^{\ast }=\mathbb{Z}\mathbf{\lambda }_{1}$
\\ \hline
$\mathbb{L}_{\mathbf{\alpha }_{2}}=\mathbb{Z}\mathbf{\alpha }_{2}$ & $%
\mathbb{L}_{\mathbf{\alpha }_{2}}^{\ast }=\mathbb{Z}\mathbf{\lambda }_{2}$
\\ \hline
$\mathbb{L}_{\mathbf{\alpha }_{3}}=\mathbb{Z}\mathbf{\alpha }_{3}$ & $%
\mathbb{L}_{\mathbf{\alpha }_{2}}^{\ast }=\mathbb{Z}\mathbf{\lambda }_{3}$
\\ \hline
\end{tabular}%
\end{equation}%
with%
\begin{equation}
\mathbf{\alpha }_{3}\equiv \mathbf{\alpha }_{1}+\mathbf{\alpha }_{2}\quad
,\quad \mathbf{\lambda }_{3}\equiv \mathbf{\lambda }_{1}-\mathbf{\lambda }%
_{2}=\mathbf{\alpha }_{1}+\mathbf{\alpha }_{2}
\end{equation}%
\textbf{(b).} \textbf{Two-dimensional Sublattices}: Special examples of two-
dimensional sublattices of $\mathbb{Z}^{1,2}$ are given by the root $%
R_{sl_{1|2}}$ and weight $W_{sl_{1|2}}$ lattices of sl($1|2$).%
\begin{equation}
R_{sl_{1|2}}=\mathbb{Z}\mathbf{\alpha }_{1}\oplus \mathbb{Z}\mathbf{\alpha }%
_{2}\quad ,\quad R_{sl_{1|2}}^{\ast }=\mathbb{Z}\mathbf{\lambda }_{1}\oplus
\mathbb{Z}\mathbf{\lambda }_{2}
\end{equation}%
with pairing matrices%
\begin{equation}
\left \langle \mathbf{\alpha }_{i},\mathbf{\alpha }_{j}\right \rangle
=\left(
\begin{array}{cc}
0 & 1 \\
1 & -2%
\end{array}%
\right) \quad ,\quad \left \langle \mathbf{\lambda }_{i},\mathbf{\lambda }%
_{j}\right \rangle =\left(
\begin{array}{cc}
2 & 1 \\
1 & 0%
\end{array}%
\right)
\end{equation}%
with the unimodular property $\left \vert \det \left \langle \mathbf{\alpha }%
_{i},\mathbf{\alpha }_{j}\right \rangle \right \vert =1$ and $\left \vert
\det \left \langle \mathbf{\lambda }_{i},\mathbf{\lambda }_{j}\right \rangle
\right \vert =1.$ \newline
Because $\mathbf{\alpha }_{1}$ and $\mathbf{\alpha }_{3}$ are isotropic, the
axes $\mathbb{Z}\mathbf{\alpha }_{1}$ and $\mathbb{Z}\mathbf{\alpha }_{3}$
define a light-like cone in the root lattice $R_{sl_{112}}$. Its schematic
representation is similar to the \textbf{Figure \ref{252}}.

\section{Three Models within Superalgebra $\mathfrak{gl}(2|1)$}

\label{sec:4}

Unlike the ordinary Lie algebra $\mathfrak{sl}$($3$) which have one simple
root basis $\Pi _{sl_{3}}$ and one positive root system $\Delta
_{sl_{3}}^{+} $ whose elements $\mathbf{\alpha }$ have even parity
\begin{eqnarray}
\Pi _{sl_{3}} &=&\left \{ \mathbf{\alpha }_{1},\mathbf{\alpha }_{2}\right \}
\quad \quad ,\quad p\left( \mathbf{\alpha }_{1}\right) =p\left( \mathbf{%
\alpha }_{2}\right) =0 \\
\Delta _{sl_{3}}^{+} &=&\left \{ \mathbf{\alpha }_{1},\mathbf{\alpha }_{2},%
\mathbf{\alpha }_{3}\right \} \quad ,\quad \mathbf{\alpha }_{3}=\mathbf{%
\alpha }_{1}+\mathbf{\alpha }_{2}
\end{eqnarray}%
the Lie superalgebra $\mathfrak{sl}$($2|1$) has three root basis sets $\Pi
_{sl_{2|1}}^{(a)}$ as%
\begin{eqnarray}
\Pi _{sl_{2|1}}^{(1)} &=&\left \{ \mathbf{\alpha }_{1}^{\left( 1\right) },%
\mathbf{\alpha }_{2}^{\left( 1\right) }\right \} \quad ,\quad p\left(
\mathbf{\alpha }_{1}\right) =1\quad ,\quad p\left( \mathbf{\alpha }%
_{2}\right) =0  \notag \\
\Pi _{sl_{2|1}}^{(2)} &=&\left \{ \mathbf{\alpha }_{1}^{\left( 2\right) },%
\mathbf{\alpha }_{2}^{\left( 2\right) }\right \} \quad ,\quad p\left(
\mathbf{\alpha }_{1}\right) =1\quad ,\quad p\left( \mathbf{\alpha }%
_{2}\right) =1 \\
\Pi _{sl_{2|1}}^{(3)} &=&\left \{ \mathbf{\alpha }_{1}^{\left( 3\right) },%
\mathbf{\alpha }_{2}^{\left( 3\right) }\right \} \quad ,\quad p\left(
\mathbf{\alpha }_{1}\right) =0\quad ,\quad p\left( \mathbf{\alpha }%
_{2}\right) =1  \notag
\end{eqnarray}%
These simple basis sets depend on the parity $p\left( \mathbf{\alpha }%
_{i}\right) $ of the simple roots $\mathbf{\alpha }_{i}$. Moreover, because $%
\mathfrak{sl}(2|1)$ has three positive roots, we have three positive root
systems given by
\begin{eqnarray}
I &:&\Delta _{sl_{2|1}}^{(1)}=\left \{ \mathbf{\alpha }_{1}^{\left( 1\right)
},\mathbf{\alpha }_{2}^{\left( 1\right) },\mathbf{\alpha }_{3}^{\left(
1\right) }\right \} \quad ,\quad p\left( \mathbf{\alpha }_{3}\right) =1
\notag \\
II &:&\Delta _{sl_{2|1}}^{(2)}=\left \{ \mathbf{\alpha }_{1}^{\left(
2\right) },\mathbf{\alpha }_{2}^{\left( 2\right) },\mathbf{\alpha }%
_{3}^{\left( 2\right) }\right \} \quad ,\quad p\left( \mathbf{\alpha }%
_{3}\right) =0 \\
III &:&\Delta _{sl_{2|1}}^{(3)}=\left \{ \mathbf{\alpha }_{1}^{\left(
3\right) },\mathbf{\alpha }_{2}^{\left( 3\right) },\mathbf{\alpha }%
_{3}^{\left( 3\right) }\right \} \quad ,\quad p\left( \mathbf{\alpha }%
_{3}\right) =1  \notag
\end{eqnarray}%
it follows that all the three systems $\Delta _{sl_{2|1}}^{(a)}$ have one
even root and two odd ones. As we will see, the two odd isotropic roots
define precisely light-like cones in the root lattices of $\mathfrak{sl}$($%
2|1$).

\subsection{Model I with Gram Matrix $K_{ij}^{\left( 1\right) }$}

In this model, one of the two simple roots of sl($2|1$) is even and the
other is odd. Here, we take $\mathbf{\alpha }_{1}$ an even root while $%
\mathbf{\alpha }_{2}$ is odd; so $\mathbf{\alpha }_{1}+\mathbf{\alpha }_{2}$
is odd. They are realised in terms of the basis vectors $\left \{ \mathbf{b}%
_{1},\mathbf{b}_{2},\mathbf{f}\right \} $ as follows%
\begin{equation}
\begin{tabular}{lll}
$\mathbf{\alpha }_{1}$ & $=$ & $\mathbf{b}_{1}-\mathbf{b}_{2}$ \\
$\mathbf{\alpha }_{2}$ & $=$ & $\mathbf{b}_{2}-\mathbf{f}$ \\
$\mathbf{\alpha }_{0}$ & $=$ & $\mathbf{b}_{1}+\mathbf{b}_{2}-\mathbf{f}$%
\end{tabular}%
\quad ,\quad
\begin{tabular}{lll}
$\mathbf{\lambda }_{0}$ & $=$ & $\mathbf{\alpha }_{0}$ \\
$\mathbf{\lambda }_{1}$ & $=$ & $\mathbf{f}-\mathbf{b}_{2}$ \\
$\mathbf{\lambda }_{2}$ & $=$ & $2\mathbf{f}-\mathbf{b}_{1}-\mathbf{b}_{2}$%
\end{tabular}
\label{abf}
\end{equation}%
where $\mathbf{\alpha }_{0}$ is the generator of $\mathfrak{gl}$(1)$_{%
\mathbf{\alpha }_{0}}$ lattice and where we have also given the realisation
of the corresponding fundamental weight vectors $\mathbf{\lambda }_{i}$. The
intersection matrix $\left \langle \mathbf{\alpha }_{i},\mathbf{\alpha }%
_{j}\right \rangle $ in the basis ordered like $\left( \mathbf{\alpha }_{0},%
\mathbf{\alpha }_{1},\mathbf{\alpha }_{2}\right) $ is:%
\begin{equation}
\left \langle \mathbf{\alpha }_{i},\mathbf{\alpha }_{j}\right \rangle
=\left(
\begin{array}{ccc}
1 & 0 & 0 \\
0 & 2 & -1 \\
0 & -1 & 0%
\end{array}%
\right) \quad ,\quad \det \left( \left \langle \mathbf{\alpha }_{i},\mathbf{%
\alpha }_{j}\right \rangle \right) =-1
\end{equation}%
and where%
\begin{equation}
K_{ij}^{\left( 1\right) }=\left(
\begin{array}{cc}
2 & -1 \\
-1 & 0%
\end{array}%
\right) \quad ,\quad \det \left( K_{ij}^{\left( 1\right) }\right) =-1
\end{equation}%
is the super Cartan matrix of sl($2|1$) with simple roots $\left \{ \mathbf{%
\alpha }_{1},\mathbf{\alpha }_{2}\right \} $ as specified (\ref{abf}).
\newline
$\bullet $ \emph{Root Lattice} $\mathbb{L}_{sl(2|1)}^{\left( 1\right) }$:
The root lattice%
\begin{equation}
\mathbb{L}_{sl(2|1)}^{\left( 1\right) }=\left \{ \mathbf{r}_{\mathbf{n}%
}=n_{1}\mathbf{\alpha }_{1}+n_{2}\mathbf{\alpha }_{2};\quad \left \langle
\mathbf{\alpha }_{i},\mathbf{\alpha }_{j}\right \rangle =K_{ij}^{\left(
1\right) },\quad n_{i}\in \mathbb{Z}\right \}
\end{equation}%
is an even integer unimodular lattice. Its light-like cone is generated by
the isotropic ($\mathbf{\alpha }_{1},\mathbf{\alpha }_{3}$); it has the same
structure as the Figure \textbf{\ref{251}-(a)}.\newline
Because $\mathbf{r}_{\mathbf{n}}^{2}=\left \langle \mathbf{r}_{\mathbf{n}},%
\mathbf{r}_{\mathbf{n}}\right \rangle $ has an indefinite sign given by (\ref%
{sign}), the lattice $\mathbb{L}_{sl(2|1)}^{\left( 1\right) }$ can be
divided into three regions designated by three different colors in the
Figure \textbf{\ref{251}}. \newline
$\bullet $ \emph{Comment: }Notice that here, the two odd isotropic roots are
given by:%
\begin{equation}
\mathbf{\alpha }_{2}=\mathbf{b}_{2}-\mathbf{f\quad ,\quad \alpha }_{3}=%
\mathbf{b}_{3}-\mathbf{f\quad ,\quad }\left \langle \mathbf{\alpha }_{2},%
\mathbf{\alpha }_{3}\right \rangle =-1
\end{equation}%
they define the axes of a light- like cone in the root lattice of the
Figures \textbf{\ref{251}}. \newline
Notice also that the usual Euclidean formula defining angles $\theta _{ij}$
\begin{equation}
\theta _{ij}\equiv \left( \widehat{\mathbf{\alpha }_{i},\mathbf{\alpha }_{j}}%
\right) =\frac{\mathbf{\alpha }_{i}.\mathbf{\alpha }_{j}}{\left \vert
\mathbf{\alpha }_{i}\right \vert .\left \vert \mathbf{\alpha }_{j}\right
\vert }
\end{equation}%
in not defined for the graded roots; just because $\mathbf{\alpha }%
_{2}^{2}=0.$ To draw the root lattice axes in the Figure \textbf{\ref{251}},
we have used the Euclidean form of sl(3) and inserted $\mathfrak{sl}(2|1)$
by using the colors to designate the indefiniteness of the $\mathbf{r}_{%
\mathbf{n}}^{2}$ lengths.

\subsection{Model II with Intersection Matrix $K_{ij}^{\left( 2\right) }$}

\begin{figure}[tbph]
\begin{center}
\includegraphics[width=16cm]{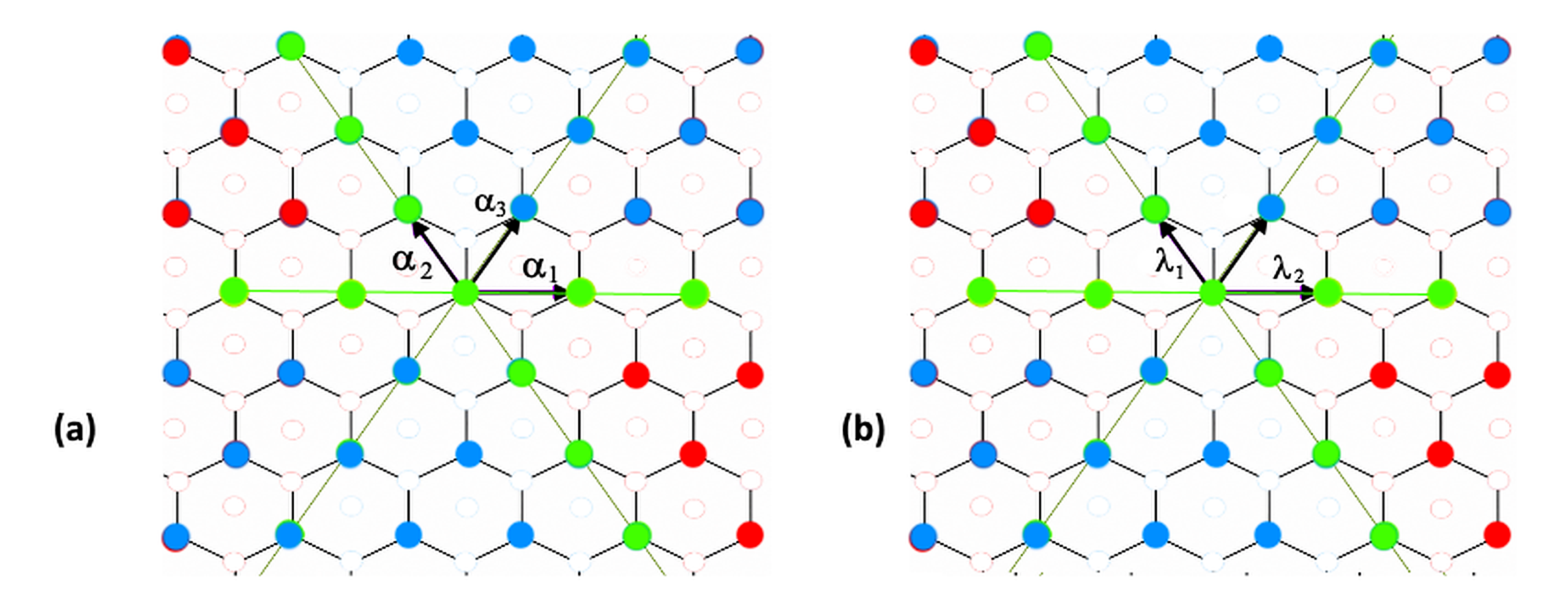}
\end{center}
\par
\vspace{-0.5cm}
\caption{Root and weight lattices of sl($2|1$) for the pairing matrix $%
K_{ij}^{\left( 2\right) }.$ Here $\mathbf{\protect \alpha }_{1}$ and $\mathbf{%
\protect \alpha }_{2}$ are isotropic roots; the define the light-like cone.}
\label{253}
\end{figure}

Here, both of the two simple roots $\mathbf{\alpha }_{1}$ and $\mathbf{%
\alpha }_{2}$ of $\mathfrak{sl}(2|1)$ are odd isotropic roots realised in
terms of the basis vectors as follows%
\begin{equation}
\begin{tabular}{lll}
$\mathbf{\alpha }_{1}$ & $=$ & $\mathbf{b}_{1}-\mathbf{f}$ \\
$\mathbf{\alpha }_{2}$ & $=$ & $\mathbf{f}-\mathbf{b}_{2}$ \\
$\mathbf{\alpha }_{0}$ & $=$ & $\mathbf{b}_{1}-\mathbf{f}+\mathbf{b}_{2}$%
\end{tabular}%
\quad ,\quad
\begin{tabular}{lll}
$\mathbf{\lambda }_{1}$ & $=$ & $\mathbf{\alpha }_{2}$ \\
$\mathbf{\lambda }_{2}$ & $=$ & $\mathbf{\alpha }_{1}$ \\
$\mathbf{\lambda }_{0}$ & $=$ & $\mathbf{\alpha }_{0}$%
\end{tabular}%
\end{equation}%
where we have also given the realisation of the fundamental weight vectors
dual to the simple roots. The intersection matrix in the basis $\left(
\mathbf{\alpha }_{0},\mathbf{\alpha }_{1},\mathbf{\alpha }_{2}\right) :$
\begin{equation}
\left \langle \mathbf{\alpha }_{i},\mathbf{\alpha }_{j}\right \rangle
=\left(
\begin{array}{ccc}
1 & 0 & 0 \\
0 & 0 & +1 \\
0 & +1 & 0%
\end{array}%
\right) \quad ,\quad \det \left( \left \langle \mathbf{\alpha }_{i},\mathbf{%
\alpha }_{j}\right \rangle \right) =-1  \label{al}
\end{equation}%
with super Cartan matrix of $\mathfrak{sl}$($2|1$) as%
\begin{equation}
K_{ij}^{\left( 2\right) }=\left(
\begin{array}{cc}
0 & +1 \\
+1 & 0%
\end{array}%
\right) \quad ,\quad \det \left( K_{ij}^{\left( 2\right) }\right) =-1
\end{equation}%
The root lattice is depicted by the \textbf{Figure \ref{253}}. Site vectors $%
\mathbf{r}_{\mathbf{n}}=n_{1}\mathbf{\alpha }_{1}+n_{2}\mathbf{\alpha }_{2}$
in the root lattice of this sl($2|1$) with $\left \langle \mathbf{\alpha }%
_{i},\mathbf{\alpha }_{j}\right \rangle $ as in (\ref{al}) have the
algebraic length
\begin{equation}
\mathbf{r}_{\mathbf{n}}^{2}=2n_{1}n_{2}\quad \Rightarrow \quad \mathbf{r}_{%
\mathbf{n}}^{2}\in 2\mathbb{Z}
\end{equation}%
with sign as follows
\begin{equation}
\begin{tabular}{llll}
sign$\left( \mathbf{r}_{\mathbf{n}}^{2}\right) $ & $\mathbf{r}_{\mathbf{n}%
}^{2}=0$ & $\mathbf{r}_{\mathbf{n}}^{2}>0$ & $\mathbf{r}_{\mathbf{n}}^{2}<0$
\\
sign$\left( n_{1}n_{2}\right) $ & $n_{1}n_{2}=0$ & $n_{1}n_{2}>0$ & $%
n_{1}n_{2}<0$%
\end{tabular}%
\end{equation}%
The light-lke cone is generated by the odd isotropic roots namely $\mathbf{r}%
_{n}=n\mathbf{\alpha }_{1}$ and $\mathbf{r}_{m}=n\mathbf{\alpha }_{2}.$
Roots with positive algebraic lengths require $n_{1}n_{2}>0$ and then $%
n_{1}, $ $n_{2}$\ having the same sign.

\subsection{Model III with Pairing Form $K_{ij}^{\left( 3\right) }$}

In this model, the simple roots $\mathbf{\alpha }_{1}$ is odd and the $%
\mathbf{\alpha }_{2}$ even; but the sum $\mathbf{\alpha }_{1}+\mathbf{\alpha
}_{2}$ is odd. They are realised in terms of the basis vectors as follows%
\begin{equation}
\begin{tabular}{lll}
$\mathbf{\alpha }_{1}$ & $=$ & $\mathbf{f}-\mathbf{b}_{1}$ \\
$\mathbf{\alpha }_{2}$ & $=$ & $\mathbf{b}_{1}-\mathbf{b}_{2}$ \\
$\mathbf{\alpha }_{0}$ & $=$ & $\mathbf{b}_{1}+\mathbf{b}_{2}-\mathbf{f}$%
\end{tabular}%
\quad ,\quad
\begin{tabular}{lll}
$\mathbf{\lambda }_{1}$ & $=$ & $\mathbf{\alpha }_{1}+\mathbf{\alpha }_{2}+%
\mathbf{\alpha }_{1}$ \\
$\mathbf{\lambda }_{2}$ & $=$ & $\mathbf{\alpha }_{1}+\mathbf{\alpha }_{2}+%
\mathbf{\alpha }_{1}$ \\
$\mathbf{\lambda }_{0}$ & $=$ & $\mathbf{\alpha }_{0}$%
\end{tabular}%
\end{equation}%
with%
\begin{equation}
\mathbf{\alpha }_{3}\equiv \mathbf{\alpha }_{1}+\mathbf{\alpha }_{2}=\mathbf{%
f}-\mathbf{b}_{3}\quad ,\quad \mathbf{\alpha }_{3}^{2}=0
\end{equation}%
where we have also given the realisation of the fundamental weight vectors.
The intersection matrix in the basis $\left( \mathbf{\alpha }_{0},\mathbf{%
\alpha }_{1},\mathbf{\alpha }_{2}\right) :$
\begin{equation}
\left \langle \mathbf{\alpha }_{i},\mathbf{\alpha }_{j}\right \rangle
=\left(
\begin{array}{ccc}
1 & 0 & 0 \\
0 & 0 & -1 \\
0 & -1 & 2%
\end{array}%
\right) \quad ,\quad \det \left( \left \langle \mathbf{\alpha }_{i},\mathbf{%
\alpha }_{j}\right \rangle \right) =-1  \label{ala}
\end{equation}%
with super Cartan matrix of sl($2|1$) as%
\begin{equation}
K_{ij}^{\left( 3\right) }=\left(
\begin{array}{cc}
0 & -1 \\
-1 & 2%
\end{array}%
\right) \quad ,\quad \det \left( K_{ij}^{\left( 2\right) }\right) =-1
\end{equation}%
\textrm{The root and the weight lattices are similar to the one in the }%
\textbf{Figure \ref{252} }for which the light-like cone is generated by the
isotropic roots $\mathbf{\alpha }_{1},\mathbf{\alpha }_{3}$. Site vectors $%
\mathbf{r}_{\mathbf{n}}=n_{1}\mathbf{\alpha }_{1}+n_{2}\mathbf{\alpha }_{2}$
in the root lattice of this sl($2|1$) have the algebraic length
\begin{equation*}
\mathbf{r}_{\mathbf{n}}^{2}=2\left( n_{2}^{2}-n_{1}n_{2}\right) \quad
\Rightarrow \quad \mathbf{r}_{\mathbf{n}}^{2}\in 2\mathbb{Z}
\end{equation*}%
with sign as follows%
\begin{equation}
\begin{tabular}{llll}
sign$\left( \mathbf{r}_{\mathbf{n}}^{2}\right) $ & $\mathbf{r}_{\mathbf{n}%
}^{2}=0$ & $\mathbf{r}_{\mathbf{n}}^{2}>0$ & $\mathbf{r}_{\mathbf{n}}^{2}<0$
\\
sign$\left( n_{2}^{2}-n_{1}n_{2}\right) $ & $n_{2}^{2}=n_{1}n_{2}$ & $%
n_{2}^{2}>n_{1}n_{2}$ & $n_{2}^{2}<n_{1}n_{2}$%
\end{tabular}%
\end{equation}%
The light-like cone is generated by the odd isotropic roots namely $\mathbf{r%
}_{n}=n\mathbf{\alpha }_{1}$ and $\mathbf{r}_{m}=n\mathbf{\alpha }_{3}.$

\section{Narain-Chern-Simons Theory: First Application}

\label{sec:5}

\begin{figure}[h]
\begin{center}
\includegraphics[width= 18 cm]{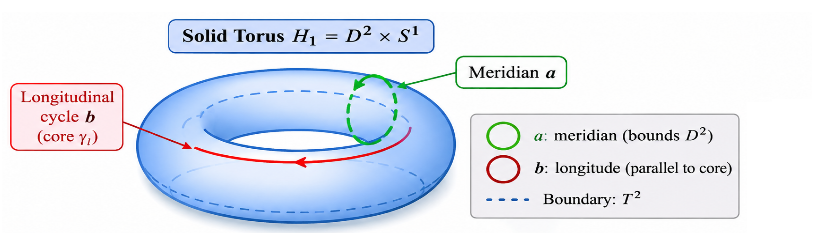}
\end{center}
\par
\vspace{-0.5cm}
\caption{Solid genus-one Handlebody = Three dimensional Solid Torus =
Compactification of a solid cylindre.}
\label{01-torus}
\end{figure}

In this section, we apply the above Lie-superalgebra construction to
Narain-Chern-Simons theory on a compact, oriented three-dimensional manifold
$M_{3}$ \textrm{\cite{16}, \cite{27}-\cite{33}}. We take $M_{3}$ to be a
solid handlebody, with the solid torus providing the simplest and most
illustrative example:
\begin{equation}
M_{3}=D_{2}\times \mathbb{S}^{1}\quad ,\quad \partial M_{3}=\partial
D_{2}\times \mathbb{S}^{1}\quad ,\quad \partial D_{2}=\mathbb{S}^{1}
\end{equation}%
The bulk dynamics is governed by an Abelian Chern-Simons gauge theory
defined on $M_{3}$, as briefly reviewed in Subsection \textbf{\ref%
{subsec:csth}}. Its boundary degrees of freedom are described by a
two-dimensional Narain conformal field theory (CFT$_{2}$) on $\Sigma
=\partial M_{3}.$ In the solid-torus example, the $\Sigma =T^{2}$ as
exhibited by the Figure \textbf{\ref{01-torus}}.
The boundary theory is characterized by an even, integral, unimodular
lattice of signature $(r,r)$, namely the Narain lattice
\begin{equation}
\Lambda _{\mathrm{Narain}}^{(r,r)}=\left \{ \boldsymbol{x}\in \mathbb{R}%
^{2r}\  \text{ }|\text{ \ }\boldsymbol{x}^{T}K\boldsymbol{y}\in \mathbb{Z}%
\quad ,\quad \boldsymbol{x}^{T}K\boldsymbol{x}\in 2\mathbb{Z}\  \quad \  \text{%
for all \quad \ }\boldsymbol{x},\boldsymbol{y}\in \Lambda _{\mathrm{Narain}%
}^{(r,r)}\right \}
\end{equation}%
where $K$ is the integral Gram matrix of the lattice in a chosen basis. Its
unimodularity condition reads $\left \vert \det K\right \vert =1,$ and its
signature is $(r,r)$. Equivalently, one may represent the lattice as
\begin{equation}
\Lambda _{\mathrm{Narain}}^{(r,r)}\simeq \mathbb{Z}^{2r}\quad ,\quad K\in
\func{Mat}_{2r}(\mathbb{Z})
\end{equation}%
with $K$ symmetric, even and unimodular.\newline
The connection with the Lie-superalgebra construction is established by
interpreting the integral CS level matrix $K_{IJ}$ as the Gram matrix of a
set of graded lattice generators, chosen here to be simple-root vectors $\{%
\mathbf{\alpha }_{I}\}_{I=1}^{2r}$:
\begin{equation}
K_{IJ}=\langle \mathbf{\alpha }_{I},\mathbf{\alpha }_{J}\rangle \quad ,\quad
I,J=1,\ldots ,2r.
\end{equation}%
The vectors $\mathbf{\alpha }_{I}$ generate the corresponding integral root
lattice,
\begin{equation}
R_{\mathfrak{g}}=\bigoplus_{I=1}^{2r}\mathbb{Z}\, \mathbf{\alpha }_{I}
\end{equation}%
equipped with the bilinear pairing induced by $K$. Their grading
distinguishes the even and odd generators and thereby encodes the super
algebraic structure underlying the lattice realization.\newline
In this way, the CS level matrix provides a bridge between the bulk
topological gauge theory and the algebraic data of the boundary Narain CFT.
In particular, when the root vectors form an integral basis of the Narain
lattice, the two Gram matrices coincide, and the bulk CS bilinear form
reproduces the lattice pairing that controls the conformal dimensions and
mutual locality of the boundary vertex operators.

\subsection{Chern-Simons Theory on Compact M$_{3}$}

\label{subsec:csth}

Chern-Simons theory on compact 3D spacetime M$_{3}$ with Abelian gauge
symmetry U$\left( 1\right) ^{2r}\simeq $ U$\left( 1\right) _{R}^{r}\times $U$%
\left( 1\right) _{L}^{r}$ is described by the gauge field action
\begin{equation}
\mathcal{S}_{\mathrm{CS}}[A]=\frac{1}{4\pi }\int_{M_{3}}K_{IJ}A^{I}\wedge
F^{J}\quad ,\quad F^{J}=dA^{J}  \label{cs}
\end{equation}%
where the CS level $K_{IJ}$ is an invertible integer matrix. In this
relation, the $A^{I}$'s are the 1-form gauge potentials and the 2-forms $%
F^{J}=dA^{J}$ their gauge curvatures.\newline
The variation of this topological field action with respect to the gauge
potentials reads as follows%
\begin{equation}
\delta \mathcal{S}_{\mathrm{CS}}=\frac{1}{4\pi }\int_{M_{3}}K_{IJ}\left(
\delta A^{I}\right) \wedge F^{J}+\frac{1}{4\pi }\int_{M_{3}}K_{IJ}A^{I}%
\wedge d\left( \delta A^{J}\right)
\end{equation}%
By using the relation
\begin{equation}
A^{I}\wedge d\left( \delta A^{J}\right) =dA^{I}\wedge \left( \delta
A^{J}\right) -d\left[ A^{I}\wedge \delta A^{J}\right]
\end{equation}%
we bring the above variation to the following remarkable form involving both
bulk and boundary terms%
\begin{equation}
\delta \mathcal{S}_{\mathrm{CS}}=\frac{1}{2\pi }\int_{M_{3}}K_{IJ}\left(
\delta A^{I}\right) \wedge F^{J}-\frac{1}{4\pi }\int_{\partial M_{3}}K_{IJ}%
\left[ A^{I}\wedge \delta A^{J}\right]
\end{equation}%
The action principle given by the vanishing condition $\delta \mathcal{S}_{%
\mathrm{cs}}=0$ decomposes then into two block terms: bulk and boundary.%
\newline
\textbf{A. Bulk Equations: }The 3D bulk term requires the vanishing of the
gauge curvatures%
\begin{equation}
K_{IJ}F^{J}=K_{IJ}dA^{J}=0\quad \Rightarrow \quad dA^{J}=0  \label{fee}
\end{equation}%
This flatness condition is globally solved by%
\begin{equation}
A^{J}=d\Phi ^{J}+\omega ^{J}
\end{equation}%
where the $\Phi ^{J}$'s are arbitrary real 3D scalar functions; and\textrm{\
where the }$\omega ^{J}$\textrm{'s are harmonic 1-forms}. Locally, this
solution restricts to $A^{J}=d\Phi ^{J}$. \newline
\textbf{B. Boundary Equations: }The 2D boundary term requires \textrm{\cite%
{29,34,35},}
\begin{equation}
K_{IJ}\left[ A^{I}\wedge \delta A^{J}\right] _{\partial M_{3}}=0\quad
\Rightarrow \quad K_{IJ}\left[ A_{t}^{I}\delta A_{x}^{J}-A_{x}^{I}\delta
A_{t}^{J}\right] _{\partial M_{3}}=0  \label{jki}
\end{equation}%
The validation of this constraint relation is achieved by imposing a
boundary condition among the components $A_{\mu }^{I}$ of the 1-form
potentials. A typical condition is given by the linear relations
\begin{equation}
\delta A_{t}^{J}=\Theta _{L}^{J}A_{x}^{L}  \label{kji}
\end{equation}%
where $\Theta _{L}^{J}$ are constant parameters. Because for Narain
lattices, K$_{IJ}$ has a signature (r,r), the matrix $\Theta _{L}^{J}$ is a
2r$\times $2r diagonal of the form%
\begin{equation}
\Theta _{L}^{J}=\upsilon _{+}\left( P^{+}\right) _{L}^{J}+\upsilon
_{-}\left( P^{-}\right) _{L}^{J}\quad \Leftrightarrow \quad \Theta =\upsilon
_{+}P^{+}+\upsilon _{-}P^{-}
\end{equation}%
with%
\begin{equation}
P^{+}=\left(
\begin{array}{cc}
I_{r} & 0_{r} \\
0_{r} & 0_{r}%
\end{array}%
\right) \quad ,\quad P^{-}=\left(
\begin{array}{cc}
0_{r} & 0_{r} \\
0_{r} & I_{r}%
\end{array}%
\right) \quad ,\quad \upsilon _{\pm }=\pm \upsilon
\end{equation}%
and where the constants $\upsilon _{\pm }=\pm \upsilon $ are interpreted as
the velocities of chiral and antichiral modes on the boundary. Putting (\ref%
{kji}) back into (\ref{jki}), we obtain
\begin{equation}
K_{IJ}\left[ A_{t}^{I}\delta _{L}^{J}-A_{x}^{I}\Theta _{L}^{J}\right]
_{\partial M_{3}}\delta A_{x}^{L}=0
\end{equation}%
For arbitrary $\delta A_{x}^{L},$ we end up with%
\begin{equation}
K_{IJ}\left[ \delta _{L}^{J}A_{t}^{I}-\Theta _{L}^{J}A_{x}^{I}\right]
_{\partial M_{3}}=0
\end{equation}%
describing the boundary dynamics. By using the local solution of the gauge
potential on the boundary that we take as $\left. A^{J}\right \vert
_{\partial M_{3}}=dX^{J},$ we bring the above boundary equations to the
following chiral field equations
\begin{equation}
\left[ \delta _{L}^{J}\partial _{t}-\Theta _{L}^{J}\partial _{x}\right]
Y_{J}=0\quad \Leftrightarrow \quad \left[ I_{2r}\partial _{t}-\Theta
\partial _{x}\right] Y=0  \label{bee}
\end{equation}%
where we have set $Y_{J}=K_{JI}X^{I}$. Explicit solutions of this first
order differential equation are obtained by substituting $\Theta =\upsilon
_{+}P^{+}+\upsilon _{-}P^{-}$ into (\ref{bee}), we get the two following
sets of r chiral and r antichiral equations%
\begin{equation}
\begin{tabular}{lll}
$\left[ \partial _{t}-\upsilon _{+}\partial _{x}\right] P^{+}Y$ & $=$ & $0$
\\
$\left[ \partial _{t}-\upsilon _{-}\partial _{x}\right] P^{-}Y$ & $=$ & $0$%
\end{tabular}%
\end{equation}%
Explicitly:%
\begin{equation}
\begin{tabular}{lllll}
$\left[ \partial _{t}-\upsilon _{+}\partial _{x}\right] Y_{i}$ & $=$ & $%
\left[ \partial _{t}-\upsilon \partial _{x}\right] Y_{i}$ & $=$ & $0$ \\
$\left[ \partial _{t}-\upsilon _{-}\partial _{x}\right] Y_{i+r}$ & $=$ & $%
\left[ \partial _{t}+\upsilon \partial _{x}\right] Y_{i+r}$ & $=$ & $0$%
\end{tabular}%
\quad ,\quad i=1,\ldots ,r
\end{equation}

\subsection{Implementing the Superalgebra $\mathfrak{g}_{2r}$}

In our construction of Narain-Chern-Simons theory, we use the root and
weight lattices associated with a Lie superalgebra $\mathfrak{g}$ of rank $%
N=2r$. These lattices provide an algebraic framework for describing the
Chern-Simons gauge-field action (\ref{sc}), its bulk equations of motion (%
\ref{fee}), and the boundary equations (\ref{bee}).

\subsubsection{Motivation for introducing $\mathfrak{g}_{2r}:$}

The motivation for employing finite-dimensional Lie superalgebras in the
study of Narain lattices rests on two observations.\newline
\textbf{A. The algebraic properties of the Chern-Simons level matrix}.%
\newline
The Chern-Simons level matrix $K_{IJ}$ appearing in the bulk action (\ref{sc}%
) is, in general, a symmetric, non-degenerate integral matrix with an
indefinite signature. In the Narain case, its signature is $(r,r)$. Thus,
\begin{equation}
K_{IJ}\in \mathbb{Z}\quad ,\quad K_{IJ}=K_{JI}\quad ,\quad \det K\neq 0\quad
,\quad \func{signature}(K)=(r,r)
\end{equation}%
For the corresponding lattice to be unimodular, one must impose the
additional condition
\begin{equation}
\left \vert \det K\right \vert =1
\end{equation}%
Furthermore, the evenness condition requires all diagonal entries of the
Gram matrix to be even:
\begin{equation}
K_{II}\in 2\mathbb{Z}
\end{equation}%
Together with the integrality of all matrix entries, this ensures that the
associated lattice is even and integral. Notice that the evenness condition
is independent of the sign of $K_{II}$. It is appropriate to the bosonic
Narain lattice considered here; more general spin Chern-Simons theories need
not have even diagonal entries.\newline
\textbf{B. The interpretation of the level matrix as a root-space Gram matrix%
}.\newline
Since $K$ is symmetric and non-degenerate, it can be interpreted as the Gram
matrix of a set of linearly independent vectors in a real vector space
equipped with an indefinite bilinear form. In particular, we consider a
realization in terms of graded simple-root vectors $\{ \mathbf{\alpha }%
_{I}\}_{I=1}^{N}$ associated with a Lie superalgebra $\mathfrak{g}$:
\begin{equation}
K_{IJ}=\langle \mathbf{\alpha }_{I},\mathbf{\alpha }_{J}\rangle ,\qquad
I,J=1,\ldots ,N.  \label{ijk}
\end{equation}%
Here, $N=2r$ is the number of chosen simple-root generators, and the
bilinear form is the one induced by the underlying indefinite lattice. The
corresponding integral root lattice is
\begin{equation}
R_{\mathfrak{g}}=\bigoplus_{I=1}^{N}\mathbb{Z}\, \mathbf{\alpha }_{I}
\end{equation}%
Because the bilinear form is indefinite, the squared lengths of its root
vectors need not have the same sign. In particular, depending on their
grading and on the chosen root system, one may encounter positive-length,
negative-length, and isotropic roots:
\begin{equation}
\langle \mathbf{\alpha }_{I},\mathbf{\alpha }_{I}\rangle
\begin{cases}
>0, & \text{ {\small positive-length root}} \\
=0, & \text{ {\small isotropic root}} \\
<0, & \text{ {\small negative-length root}}%
\end{cases}%
\end{equation}%
In Lie superalgebra realizations, isotropic roots are particularly important
because they can occur among the odd simple roots.\newline
The identification (\ref{ijk}) is a realization of the CS level matrix as a
root-space Gram matrix. It is an additional structural requirement on the
chosen Lie-superalgebra realization, rather than a property of every
arbitrary integral CS matrix. In particular, the Gram matrix $K_{IJ}$ should
not be confused with the super-Cartan matrix, whose entries are defined
using coroots and require special treatment for isotropic odd roots.

\subsubsection{Chern-Simons action in the root-space formulation.}

Substituting the root-space pairing (\ref{ijk}) into the Chern-Simons action
(\ref{sc}), we obtain
\begin{equation}
\mathcal{S}_{\mathrm{CS}}=\frac{1}{4\pi }\int_{M_{3}}K_{IJ}A^{I}\wedge
dA^{J}=\frac{1}{4\pi }\int_{M_{3}}\langle \boldsymbol{A}\wedge d\boldsymbol{A%
}\rangle  \label{ada}
\end{equation}%
where the Lie-superalgebra-valued gauge connection and its curvature are
expanded as
\begin{equation}
\boldsymbol{A}=\sum_{I=1}^{N}A^{I}\mathbf{\alpha }_{I}\quad ,\qquad
\boldsymbol{F}=dA=\sum_{I=1}^{N}F^{I}\mathbf{\alpha }_{I}  \label{pxe}
\end{equation}%
Here, the $A^{I}$ are ordinary Abelian gauge one-forms, while the $%
F^{I}=dA^{I}$ are their curvature two-forms. The notation $\langle
\boldsymbol{A}\wedge \boldsymbol{F}\rangle $ denotes the contraction of the
root-space indices using the bilinear form: $\langle \boldsymbol{A}\wedge
\boldsymbol{F}\rangle =K_{IJ}A^{I}\wedge F^{J}.$ To relate the gauge-field
components to the weight lattice, we introduce the basis $\{ \lambda ^{I}\}$
dual to the root basis, satisfying $\langle \mathbf{\lambda }^{I},\mathbf{%
\alpha }_{J}\rangle =\delta ^{I}{}_{J}.$ The metric-dual lattice is
\begin{equation}
R_{\mathfrak{g}}^{\ast }=\left \{ \mathbf{\lambda }\in R_{\mathfrak{g}%
}\otimes \mathbb{Q}\  \middle|\langle \mathbf{\lambda },\mathbf{\alpha }%
\rangle \in \mathbb{Z}\quad \text{for all }\mathbf{\alpha }\in R_{\mathfrak{g%
}}\right \} .
\end{equation}%
The dual basis vectors $\mathbf{\lambda }^{I}$ belong to this lattice.
Consequently, the gauge-field components can be recovered by pairing the
Lie-superalgebra-valued fields with the dual basis:
\begin{equation}
A^{I}=\langle \mathbf{\lambda }^{I},\boldsymbol{A}\rangle \quad ,\qquad
F^{I}=\langle \mathbf{\lambda }^{I},\boldsymbol{F}\rangle
\end{equation}%
Thus, the root basis determines the gauge-field expansion, while the dual
basis provides the corresponding component projections. When the root
lattice is unimodular, $R_{\mathfrak{g}}^{\ast }=R_{\mathfrak{g}}$.\newline
\textbf{A. Bulk and boundary variations}.\newline
The variation of the action (\ref{ada}) is
\begin{equation}
\delta \mathcal{S}_{\mathrm{CS}}=\frac{1}{2\pi }\int_{M_{3}}\langle \delta
\boldsymbol{A}\wedge \boldsymbol{F}\rangle -\frac{1}{4\pi }\int_{\partial
M_{3}}\langle \boldsymbol{A}\wedge \delta \boldsymbol{A}\rangle
\end{equation}%
Equivalently, in boundary coordinates $(t,x)$, and with the orientation
convention $dt\wedge dx$, the boundary contribution reads
\begin{equation}
\delta \mathcal{S}_{\mathrm{CS}}\big|_{\partial M_{3}}=-\frac{1}{4\pi }%
\int_{\partial M_{3}}dt\,dx\,K_{IJ}\left( A_{t}^{I}\delta
A_{x}^{J}-A_{x}^{I}\delta A_{t}^{J}\right)
\end{equation}%
The bulk equation of motion is therefore
\begin{equation}
\boldsymbol{F}=0
\end{equation}%
whereas the boundary variation must vanish under the prescribed boundary
conditions:
\begin{equation}
\left. \epsilon ^{\mu \nu }\langle A_{\mu },\delta A_{\nu }\rangle \right
\vert _{\partial M_{3}}=0
\end{equation}%
To make this condition explicit, we impose a linear boundary relation on the
allowed variations,
\begin{equation}
\delta A_{t}^{J}=\Theta ^{J}{}_{L}\, \delta A_{x}^{L}
\end{equation}%
where $\Theta $ is a constant $N\times N$ matrix. The boundary variation
then becomes
\begin{equation}
\delta \mathcal{S}_{\mathrm{CS}}\big|_{\partial M_{3}}=-\frac{1}{4\pi }%
\int_{\partial M_{3}}dt\,dx\,K_{IJ}\left( A_{t}^{I}\delta
_{L}^{J}-A_{x}^{I}\Theta ^{J}{}_{L}\right) \delta A_{x}^{L}
\end{equation}%
This expression specifies the boundary condition that must be satisfied for
the variational principle to be well defined.\newline
On a simply connected local patch, the flatness condition $\boldsymbol{F}=0$
implies that the connection is locally pure gauge: $A_{\mu }^{I}=\partial
_{\mu }X^{I},$ where $X^{I}(t,x)$ are real scalar fields on the boundary.
Since $A_{x}^{L}=\partial _{x}X^{L}$, the allowed variations satisfy
\begin{equation}
\delta A_{x}^{L}=\partial _{x}\delta X^{L}
\end{equation}%
Substituting these expressions into the boundary variation and integrating
by parts with respect to $x$, we find, up to an overall boundary
contribution from the spatial endpoints,
\begin{equation}
\delta \mathcal{S}_{\mathrm{CS}}\big|_{\partial M_{3}}=\frac{1}{4\pi }%
\int_{\partial M_{3}}dt\,dx\, \delta X^{L}\,K_{IJ}\partial _{x}\left[ \delta
^{J}{}_{L}\partial _{t}-\Theta ^{J}{}_{L}\partial _{x}\right] X^{I}
\end{equation}%
It is convenient to introduce the root-space vector
\begin{equation}
\boldsymbol{X}=\sum_{I=1}^{N}X^{I}\mathbf{\alpha }_{I}
\end{equation}%
and its pairings with the simple roots:
\begin{equation}
Y_{J}=\langle \mathbf{\alpha }_{J},\boldsymbol{X}\rangle =K_{JI}X^{I}
\end{equation}%
In terms of these variables, the boundary variation takes the compact form
\begin{equation}
\delta \mathcal{S}_{\mathrm{CS}}\big|_{\partial M_{3}}=\frac{1}{4\pi }%
\int_{\partial M_{3}}dt\,dx\, \delta X^{L}\, \partial _{x}\left[ \delta
^{J}{}_{L}\partial _{t}-\Theta ^{J}{}_{L}\partial _{x}\right] Y_{J}
\end{equation}%
Since the variations $\delta X^{L}$ are arbitrary, the resulting boundary
field equations are
\begin{equation}
\partial _{x}\left[ \delta ^{J}{}_{L}\partial _{t}-\Theta ^{J}{}_{L}\partial
_{x}\right] Y_{J}=0  \label{bed}
\end{equation}%
implying that $Y_{J}\left( x,t\right) $ can be splited like the sum $%
Z_{J}\left( x,t\right) +C_{J}\left( t\right) $. If this mode $C_{J}\left(
t\right) $ is fixed to zero, the above local propagating equations reduce to
\begin{equation}
\left[ \delta ^{J}{}_{L}\partial _{t}-\Theta ^{J}{}_{L}\partial _{x}\right]
Y_{J}=0\quad \Leftrightarrow \quad \left( I_{2r}\partial _{t}-\Theta
\partial _{x}\right) Y=0
\end{equation}%
where $Y$ denotes the column vector with components $Y_{J}$.\newline
\textbf{B. Chiral decomposition of the boundary equations}.\newline
We now assume that the boundary matrix $\Theta $ is diagonalizable and has
two eigenvalues, $+\upsilon $ and $-\upsilon $, with corresponding
complementary projectors $P^{+}$ and $P^{-}$. These projectors satisfy
\begin{equation}
(P^{\pm })^{2}=P^{\pm }\quad ,\qquad P^{+}P^{-}=P^{-}P^{+}=0\quad ,\qquad
P^{+}+P^{-}=I_{2r}
\end{equation}%
The identity $I_{2r}$ and boundary $\Theta $ matrices can then be written as
$I_{2r}=P^{+}+P^{-}$ and $\Theta =\upsilon P^{+}-\upsilon P^{-}.$
Substituting these expressions into (\ref{bed}), we obtain
\begin{equation}
(\partial _{t}-\upsilon \partial _{x})P^{+}Y+(\partial _{t}+\upsilon
\partial _{x})P^{-}Y=0
\end{equation}%
Applying the projectors separately gives two independent equations:%
\begin{equation}
\begin{tabular}{lll}
$(\partial _{t}-\upsilon \partial _{x})P^{+}Y$ & $=$ & $0$ \\
$(\partial _{t}+\upsilon \partial _{x})P^{-}Y$ & $=$ & $0$%
\end{tabular}%
\quad \Leftrightarrow \quad
\begin{tabular}{lll}
$(\partial _{t}-\upsilon \partial _{x})Y_{R}$ & $=$ & $0$ \\
$(\partial _{t}+\upsilon \partial _{x})Y_{L}$ & $=$ & $0$%
\end{tabular}%
\end{equation}%
where we defined the right- and left-moving fields by $Y_{R}=P^{+}Y$ and $%
Y_{L}=P^{-}Y.$ These equations exhibit the decomposition of the boundary
degrees of freedom into right-moving and left-moving sectors, as expected
for a Narain conformal field theory.

\subsubsection{The $U(1)^{N}$ Symmetry and the $N$-Torus $\mathbb{T}^{N}$}

The global structure of flat Abelian gauge connections is closely related to
the topology of the underlying three-dimensional manifold $M_{3}$ \textrm{%
\cite{27,37,38}}. Let $A^{I}$, $I=1,\ldots ,N$, denote a collection of $N$
Abelian gauge fields satisfying the flatness conditions
\begin{equation}
F^{I}=dA^{I}=0\qquad \text{in }M_{3}
\end{equation}%
Locally, these conditions imply that the gauge potentials are exact, $%
A^{I}=d\Phi ^{I}$. Globally, however, nontrivial topology may allow closed
but non-exact contributions. Accordingly, the gauge connections admit the
decomposition
\begin{equation}
A^{I}=d\Phi ^{I}+\omega ^{I}\quad ,\qquad I=1,\ldots ,N
\end{equation}%
where $\Phi ^{I}$ are scalar fields and $\omega ^{I}$ are closed one-forms
representing the nontrivial cohomology classes. Let $\{C_{J}\}$, $J=1,\ldots
,N$, be a basis of independent one-cycles generating the free part of the
first homology group $H_{1}(M_{3},\mathbb{Z})$, and let $\{ \omega ^{I}\}$
be a dual basis of closed one-forms, normalized according to
\begin{equation}
\oint_{C_{J}}\omega ^{I}=\delta _{J}^{I}
\end{equation}%
The corresponding period torus is defined by $T^{N}\simeq \prod_{J=1}^{N}%
\mathbb{S}_{J}^{1}$ where each $\mathbb{S}_{J}^{1}$ is associated with an
independent one-cycle $C_{J}$. An arbitrary integral one-cycle can be
expressed as
\begin{equation}
\mathcal{C}_{\mathbf{m}}=\sum_{J=1}^{N}m^{J}C_{J}\quad ,\qquad \mathbf{m}%
=(m^{1},\ldots ,m^{N})\in \mathbb{Z}^{N}
\end{equation}%
Integrating the gauge potentials along these cycles gives
\begin{equation}
\oint_{\mathcal{C}_{\mathbf{m}}}A^{I}=\oint_{C_{m}}d\Phi ^{I}+\oint_{%
\mathcal{C}_{\mathbf{m}}}\omega ^{I}=\sum_{J=1}^{N}m^{J}\oint_{C_{J}}\omega
^{I}=m^{I}
\end{equation}%
Here, the exact contribution $d\Phi ^{I}$ vanishes because the scalar fields
are assumed to be globally single-valued. Collecting the $N$ gauge fields
into a vector-valued one-form, we may write $A=d\Phi +\mathbf{\omega }$ with
\begin{equation}
\mathbf{\Phi }=\sum_{I=1}^{N}\Phi ^{I}\mathbf{\alpha }_{I}\quad ,\qquad
\mathbf{\omega }=\sum_{I=1}^{N}\omega ^{I}\mathbf{\alpha }_{I}
\end{equation}%
where $\{ \mathbf{\alpha }_{I}\}$ denotes a basis of the internal $N$%
-dimensional gauge-field space. The corresponding period vector is
\begin{equation}
\mathbf{r}_{m}=\oint_{C_{m}}\boldsymbol{A}=\sum_{I=1}^{N}m^{I}\mathbf{\alpha
}_{I}
\end{equation}%
Thus, the vectors $\mathbf{r}_{\mathbf{m}}=m^{I}\mathbf{\alpha }_{I},$ $%
\mathbf{m}\in \mathbb{Z}^{N},$ generate an integral lattice in the internal
gauge-field space. They encode the global topological sectors of the flat $%
U(1)^{N}$ connections and provide a natural lattice description of their
holonomy data.

\subsubsection{\textbf{Symmetry Transformations}}

The expansions in (\ref{pxe}) are defined with respect to the vector basis $%
\{ \alpha _{I}\}$ of the root lattice $R_{\mathfrak{g}}$ of the Lie
superalgebra $\mathfrak{g}$. The integral lattice structure is preserved
under unimodular changes of basis
\begin{equation}
\mathbf{\alpha }_{J}^{\prime }=\sum_{I=1}^{N}W_{I}{}^{J}\mathbf{\alpha }%
_{I}\quad ,\qquad W\in GL(N,\mathbb{Z})\quad ,\qquad |\det W|=1.
\end{equation}%
Since the vector-valued gauge potential $\boldsymbol{A}$ is independent of
the choice of basis, its expansion in the original and transformed bases
must coincide:
\begin{equation}
\boldsymbol{A}=\sum_{I=1}^{N}A^{I}\mathbf{\alpha }_{I}=\sum_{J=1}^{N}A^{%
\prime J}\mathbf{\alpha }_{J}^{\prime }
\end{equation}%
Using the basis transformation, we obtain
\begin{equation}
A^{\prime J}=\sum_{I=1}^{N}(W^{-1})_{I}{}^{J}A^{I}  \label{AA}
\end{equation}%
Similarly, the integer coordinates of a lattice vector transform according
to
\begin{equation}
m^{\prime J}=\sum_{I=1}^{N}(W^{-1})_{I}{}^{J}m^{I}\in \mathbb{Z\quad }%
,\qquad m^{I}\in \mathbb{Z}
\end{equation}%
The integrality of the transformed coordinates follows from the
unimodularity of $W$, which guarantees that $W^{-1}\in GL(N,\mathbb{Z})$. In
particular, the lattice vector
\begin{equation}
\mathbf{r}_{m}=\sum_{I=1}^{N}m^{I}\mathbf{\alpha }_{I}=\sum_{J=1}^{N}m^{%
\prime J}\mathbf{\alpha }_{J}^{\prime }
\end{equation}%
is invariant under the change of basis. Thus, the integral lattice $R_{%
\mathfrak{g}}$ is preserved, although the integer coordinates used to
represent its vectors change. Applying the same reasoning to the scalar and
one-form expansions,
\begin{equation}
\mathbf{\Phi }=\sum_{I=1}^{N}\Phi ^{I}\mathbf{\alpha }_{I}\quad ,\qquad
\mathbf{\omega }=\sum_{I=1}^{N}\omega ^{I}\mathbf{\alpha }_{I}
\end{equation}%
we obtain the corresponding transformations
\begin{equation}
\Phi ^{\prime J}=\sum_{I=1}^{N}(W^{-1})_{I}{}^{J}\Phi ^{I},\qquad \omega
^{\prime J}=\sum_{I=1}^{N}(W^{-1})_{I}{}^{J}\omega ^{I}.
\end{equation}%
Consequently, the decomposition $\mathbb{A}=d\mathbf{\Phi }+\mathbf{\omega }$
is invariant under unimodular integral changes of basis.

\subsection{Narain-like Lattice as the Root Lattice of $\mathfrak{sl}(2|1)$}

We begin by recalling that a $2r$-dimensional Narain lattice $\Lambda _{%
\mathrm{Narain}}$ is an even, integral and unimodular lattice of signature $%
(r,r)$. Let $\{ \mathbf{e}_{I}\}$, $I=1,\ldots ,2r$, be a basis of lattice
vectors, and denote by $n_{I}\in \mathbb{Z}$ their integer coordinates. A
generic lattice vector, or lattice site, can then be written as
\begin{equation}
\boldsymbol{x}_{\mathbf{n}}=\sum_{I=1}^{2r}n_{I}\mathbf{e}_{I}\quad ,\qquad
n_{I}\in \mathbb{Z}
\end{equation}%
The Narain lattice is therefore defined by
\begin{equation}
\Lambda _{\mathrm{Narain}}=\left \{ \boldsymbol{x}_{\mathbf{n}}\in \mathbb{R}%
^{2r}\; \middle|\; \boldsymbol{x}_{\mathbf{n}}=\sum_{I=1}^{2r}n_{I}e_{I},\;%
\boldsymbol{x}_{\mathbf{n}}^{T}K\boldsymbol{x}_{\mathbf{n}}\in 2\mathbb{Z}%
,\;n_{I}\in \mathbb{Z}\right \}
\end{equation}%
The integral bilinear form on this lattice is specified by the Gram matrix $%
K_{IJ}=\langle \mathbf{e}_{I},\mathbf{e}_{J}\rangle ,$ which, in the
standard hyperbolic basis, takes the form
\begin{equation}
K_{2r\times 2r}=%
\begin{pmatrix}
0 & I_{r} \\
I_{r} & 0%
\end{pmatrix}%
\quad ,\qquad I_{r}=(\delta _{ij})\quad ,\qquad i,j=1,\ldots ,r  \label{k2r}
\end{equation}%
Equivalently, in terms of the two sets of basis vectors $\mathbf{e}_{i}$ and
$\mathbf{e}_{r+j}$, its components are
\begin{equation}
K_{IJ}=%
\begin{pmatrix}
0 & \delta _{ij} \\
\delta _{ij} & 0%
\end{pmatrix}%
.
\end{equation}%
Introducing the integer vectors
\begin{equation}
\mathbf{n}=(n_{1},\ldots ,n_{r})^{T}\quad ,\qquad \mathbf{m}=(m_{1},\ldots
,m_{r})^{T}\quad ,\qquad \mathbf{n},\mathbf{m}\in \mathbb{Z}^{r}
\end{equation}%
we can decompose a generic lattice vector as
\begin{equation}
\boldsymbol{x}=(\mathbf{n},\mathbf{m})^{T}=\sum_{i=1}^{r}n_{i}\mathbf{e}%
_{i}+\sum_{i=1}^{r}m_{i}\mathbf{e}_{r+i}
\end{equation}%
Its norm with respect to the Narain bilinear form is
\begin{equation}
\boldsymbol{x}^{T}K\boldsymbol{x}=2\sum_{i=1}^{r}n_{i}m_{i}\in 2\mathbb{Z}
\end{equation}%
More generally, for two lattice vectors $\boldsymbol{x}=(n,m)^{T}$ and $%
\boldsymbol{y}=(n^{\prime },m^{\prime T})$, one obtains
\begin{equation}
\langle \boldsymbol{x},\boldsymbol{y}\rangle _{K}=\mathbf{n}^{T}\mathbf{m}%
^{\prime }+\mathbf{m}^{T}\mathbf{n}^{\prime }\in \mathbb{Z}
\end{equation}%
Thus, $\Lambda _{\mathrm{Narain}}$ is an even integral lattice. Moreover, $%
\det K=(-1)^{r},$ $|\det K|=1,$ which establishes its unimodularity. Its
signature is $(r,r)$, as required.

\subsubsection{Rank-Two Lie Superalgebras $\mathfrak{g}_{2}$}

We begin with the rank-two case, which corresponds to the leading value $r=1$
in the generic rank-$2r$ Lie superalgebra $\mathfrak{g}_{2r}$ considered
above. Our objective is to identify rank-two Lie superalgebra root lattices
whose integral bilinear forms satisfy the defining conditions of the
two-dimensional Narain lattice.\newline
\textbf{A. Rank-Two Candidates: }$\mathfrak{gl}(1|1)$ and $\mathfrak{sl}%
(2|1) $ and $\mathfrak{sl}(1|2).$\newline
Among the low-rank Lie superalgebras of $\mathfrak{gl}(p|q)$, we have:

\begin{itemize}
\item the four dimensional\textbf{\ }$\mathfrak{gl}(1|1)$ with rank 2 and
root R$_{\mathfrak{gl}(1|1)}$ and dual R$_{\mathfrak{gl}(1|1)}^{\ast }$
lattices obeying embedding sequence%
\begin{equation*}
R_{\mathfrak{gl}(1|1)}\subset \mathbb{Z}^{1,1}\subset R_{\mathfrak{gl}%
(1|1)}^{\ast }
\end{equation*}

\item the two eight-dimensional basic classical Lie superalgebras $\mathfrak{%
sl}(2|1)$ and $\mathfrak{sl}(1|2)$ with rank 2. They provide particularly
interesting candidates for realizing the full set of Narain lattice
conditions.
\end{itemize}

\paragraph{\textbf{(a) The case of }$\mathfrak{gl}(1|1)$.}

\begin{figure}[tbph]
\begin{center}
\includegraphics[width=8cm]{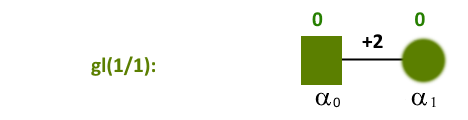}
\end{center}
\par
\vspace{-0.5cm}
\caption{Representation of the Gram (\protect \ref{gm}) of $\mathfrak{gl}%
(1|1) $ by the super diagram. The exotic square box designates the isotropic
odd $\mathbf{\protect \alpha }_{0}$ associated with the central $\mathfrak{gl}%
(1).$}
\label{super0}
\end{figure}

The first candidate is the four-dimensional Lie superalgebra $\mathfrak{gl}%
(1|1)$, whose even and odd generators give a rank-two Cartan sector.
Consider the following integral pairing matrix:
\begin{equation}
K_{\mathfrak{gl}(1|1)}=%
\begin{pmatrix}
0 & 2 \\
2 & 0%
\end{pmatrix}%
,\qquad \det K_{\mathfrak{gl}(1|1)}=-4  \label{gm}
\end{equation}%
We represent this matrix by the super diagram depicted by the Figure \textbf{%
\ref{super0} }where the isotropic odd vector $\mathbf{\alpha }_{0}$ is
represented by a filled square and the isotropic odd root $\mathbf{\alpha }%
_{1}$ by a ball as usual.
This matrix defines an even integral lattice, since its diagonal entries are
even and its off-diagonal entries are integers. However, it is not
unimodular: $\left \vert \det K_{\mathfrak{gl}(1|1)}\right \vert =4\neq 1.$
Consequently, the associated lattice is not self-dual and does not satisfy
the complete set of Narain lattice conditions. Thus, this candidate realizes
evenness and integrality, but fails the unimodularity requirement.

\paragraph{(b) The cases of $\mathfrak{sl}(2|1)$ and $\mathfrak{sl}(1|2)$.}

\begin{figure}[tbph]
\begin{center}
\includegraphics[width=12cm]{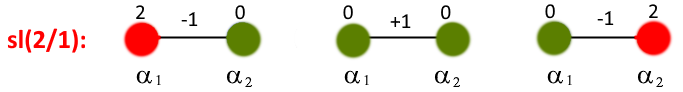}
\end{center}
\par
\vspace{-0.5cm}
\caption{The three super Dynkin diagrams of $\mathfrak{sl}(2|1)$ from which
we read the Gram matrices $C_{\mathfrak{sl}(2|1)}^{(a)}$.}
\label{super21}
\end{figure}

\begin{figure}[tbph]
\begin{center}
\includegraphics[width=12cm]{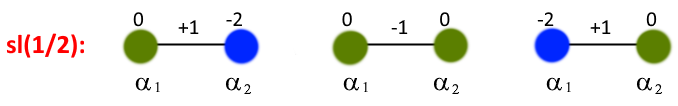}
\end{center}
\par
\vspace{-0.5cm}
\caption{The three super Dynkin diagrams of $\mathfrak{sl}(1|2)$ from which
we read the corresponding Gram matrices $C_{\mathfrak{sl}(1|2)}^{(a)}$.}
\label{super12}
\end{figure}

We now consider the two eight-dimensional rank-two Lie superalgebras $%
\mathfrak{sl}(2|1)$ and $\mathfrak{sl}(1|2)$. Their simple-root systems can
be modified by odd reflections, leading to three distinct choices of
simple-root bases for each algebra. For $\mathfrak{sl}(2|1)$, the super
Dynkin diagrams are given by the Figure \textbf{\ref{super21}}.
The corresponding Gram matrices are:
\begin{equation}
C_{\mathfrak{sl}(2|1)}^{(1)}=%
\begin{pmatrix}
2 & -1 \\
-1 & 0%
\end{pmatrix}%
,\quad C_{\mathfrak{sl}(2|1)}^{(2)}=%
\begin{pmatrix}
0 & 1 \\
1 & 0%
\end{pmatrix}%
,\quad C_{\mathfrak{sl}(2|1)}^{(3)}=%
\begin{pmatrix}
0 & -1 \\
-1 & 2%
\end{pmatrix}
\label{123}
\end{equation}%
Similarly, for $\mathfrak{sl}(1|2)$, the super Dynkin diagrams are given by
the Figure \textbf{\ref{super12}}
The Gram matrices are:
\begin{equation}
C_{\mathfrak{sl}(1|2)}^{(1)}=%
\begin{pmatrix}
0 & 1 \\
1 & -2%
\end{pmatrix}%
,\quad C_{\mathfrak{sl}(1|2)}^{(2)}=%
\begin{pmatrix}
0 & -1 \\
-1 & 0%
\end{pmatrix}%
,\quad C_{\mathfrak{sl}(1|2)}^{(3)}=%
\begin{pmatrix}
-2 & 1 \\
1 & 0%
\end{pmatrix}
\label{132}
\end{equation}%
All the above 3+3 Gram matrices satisfy
\begin{equation}
\det C_{\mathfrak{sl}(2|1)}^{(a)}=\det C_{\mathfrak{sl}(1|2)}^{(a)}=-1,%
\qquad a=1,2,3
\end{equation}%
Furthermore, their diagonal entries are even integers, while all
off-diagonal entries are integers. Hence, each matrix defines an even
integral unimodular lattice. Their signatures are also identical:
\begin{equation}
\func{sign}\left( C_{\mathfrak{sl}(2|1)}^{(a)}\right) =\func{sign}\left( C_{%
\mathfrak{sl}(1|2)}^{(a)}\right) =(1,1)
\end{equation}%
Consequently, all the six pairings satisfy the defining algebraic conditions
of the rank-two Narain lattice.

\paragraph{(c) Comparison with the rank-two Narain lattice.}

\begin{figure}[tbph]
\begin{center}
\includegraphics[width=12cm]{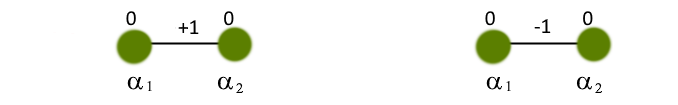}
\end{center}
\par
\vspace{-0.5cm}
\caption{The two distinguished super Dynkin diagrams of $\mathfrak{sl}(p|q)$
with p+q=3.}
\label{super1}
\end{figure}

For $r=1$, the general Narain Gram matrix (\ref{k2r}) reduces to the
hyperbolic matrix
\begin{equation}
K_{\mathrm{Narain}}=%
\begin{pmatrix}
0 & 1 \\
1 & 0%
\end{pmatrix}
\label{k11}
\end{equation}%
Comparing this matrix with the simple-root Gram matrices above, we
immediately find
\begin{equation}
K_{\mathrm{Narain}}=C_{\mathfrak{sl}(2|1)}^{(2)}=-C_{\mathfrak{sl}%
(1|2)}^{(2)}
\end{equation}%
Thus, the standard rank-two Narain lattice is directly realized by the
distinguished simple-root pairing of $\mathfrak{sl}(2|1)$, and equivalently
by the negative of the corresponding pairing of $\mathfrak{sl}(1|2)$ as
depicted by the Figure \textbf{\ref{super1}}.
More generally, the other simple-root pairings are integrally equivalent to
the same hyperbolic lattice. They therefore provide alternative simple-root
realizations of the rank-two Narain lattice.

\paragraph{(d) A new result: Six simple-root realizations of the rank-two
Narain lattice.}

\begin{figure}[tbph]
\begin{center}
\includegraphics[width=12cm]{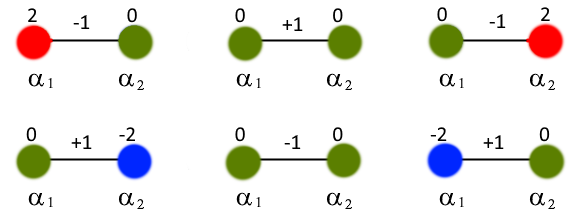}
\end{center}
\par
\vspace{-0.5cm}
\caption{Classification of the rank 2 Gram matrices by super Dynkin
diagrams. }
\label{super6}
\end{figure}

The preceding analysis shows that the simple-root systems of $\mathfrak{sl}%
(2|1)$ and $\mathfrak{sl}(1|2)$ provide six possible Gram-matrix
realizations of the rank-two Narain lattice. These realisations are
classified by the super Dynkin diagrams of $\mathfrak{sl}(p|q)$ with p+q=3
depicted by the Figure \textbf{\ref{super6}}.
The six Gram matrices can be organized into the compact notation
\begin{equation}
K^{(a)+}=C_{\mathfrak{sl}(2|1)}^{(a)}\quad ,\qquad K^{(a)-}=C_{\mathfrak{sl}%
(1|2)}^{(a)}\quad ,\qquad a=1,2,3  \label{res}
\end{equation}%
With the ordering adopted in (\ref{123}) and (\ref{132}), they satisfy
\begin{equation}
K^{(a)-}=-K^{(a)+}\quad ,\qquad a=1,2,3
\end{equation}%
In particular, the six matrices are related by integral changes of basis and
an overall reversal of the bilinear form. They all define even, unimodular
lattices of signature $(1,1)$. Therefore, the rank-two Narain lattice admits
six simple-root Gram-matrix realizations associated with the two Lie
superalgebras $\mathfrak{sl}(2|1)$, $\mathfrak{sl}(1|2)$ and classified by
the Figure \textbf{\ref{super6}}.\newline
\textbf{B. Integral Congruence Diagonalization}:\newline
In contrast with the ordinary bosonic Lie algebra $\mathfrak{sl}(3)$, which
possesses a unique Cartan matrix (up to the choice of simple-root ordering),
\begin{equation}
C_{\mathfrak{sl}(3)}=%
\begin{pmatrix}
2 & -1 \\
-1 & 2%
\end{pmatrix}%
,\qquad \det C_{\mathfrak{sl}(3)}=3\quad ,\qquad \dim \mathfrak{sl}(3)=8
\end{equation}%
the Lie superalgebra $\mathfrak{sl}(2|1)$ admits three distinct simple-root
systems related by odd reflections. These give rise to three symmetric
Cartan-like Gram matrices $C_{\mathfrak{sl}(2|1)}^{(a)}$, $a=1,2,3$, each
satisfying
\begin{equation}
\det C_{\mathfrak{sl}(2|1)}^{(a)}=-1
\end{equation}%
An analogous construction holds for $\mathfrak{sl}(1|2)$.\newline
These real symmetric matrices can be diagonalized through integral
congruence transformations. More precisely, we seek integer matrices $%
W_{(a)} $ such that
\begin{equation}
W_{(a)}^{T}C_{\mathfrak{sl}(2|1)}^{(a)}W_{(a)}=D_{(a)}\quad ,\qquad a=1,2,3
\end{equation}%
where the diagonal matrices are written as
\begin{equation}
D_{(a)}=%
\begin{pmatrix}
n_{a} & 0 \\
0 & m_{a}%
\end{pmatrix}%
\quad ,\qquad n_{a},m_{a}\in \mathbb{Z}
\end{equation}%
Taking determinants of the congruence relations gives
\begin{equation}
\det D_{(a)}=\left( \det W_{(a)}\right) ^{2}\det C_{\mathfrak{sl}(2|1)}^{(a)}
\end{equation}%
Since $\det C_{\mathfrak{sl}(2|1)}^{(a)}=-1$, we obtain
\begin{equation}
\left( {\det W_{(a)}}\right) {^{2}=-\det D_{(a)}}
\end{equation}%
For the three simple-root Gram matrices introduced above, we find the
following integer transformations:
\begin{eqnarray}
W_{(1)} &=&%
\begin{pmatrix}
1 & 1 \\
0 & +2%
\end{pmatrix}%
,\qquad D_{(1)}=%
\begin{pmatrix}
2 & 0 \\
0 & -2%
\end{pmatrix}
\notag \\
W_{(2)} &=&%
\begin{pmatrix}
1 & 1 \\
1 & -1%
\end{pmatrix}%
,\qquad D_{(2)}=%
\begin{pmatrix}
2 & 0 \\
0 & -2%
\end{pmatrix}
\\
W_{(3)} &=&%
\begin{pmatrix}
0 & 2 \\
1 & +1%
\end{pmatrix}%
,\qquad D_{(3)}=%
\begin{pmatrix}
2 & 0 \\
0 & -2%
\end{pmatrix}
\notag
\end{eqnarray}%
A direct calculation confirms that
\begin{equation}
W_{(a)}^{T}C_{\mathfrak{sl}(2|1)}^{(a)}W_{(a)}=%
\begin{pmatrix}
2 & 0 \\
0 & -2%
\end{pmatrix}%
,\qquad a=1,2,3
\end{equation}%
The three transformation matrices have determinants
\begin{equation}
\det W_{(1)}=2,\qquad \det W_{(2)}=-2,\qquad \det W_{(3)}=-2
\end{equation}%
Consequently, $\left \vert \det W_{(a)}\right \vert =2$ and $\left( \det
W_{(a)}\right) ^{2}=4.$ The diagonal form therefore has determinant $\det
D_{(a)}=-4,$ in agreement with the determinant relation above. In
particular, all three diagonal matrices have one positive and one negative
eigenvalue. Hence, the signature of the simple-root Gram matrices is
\begin{equation}
{\func{sign}\left( C_{\mathfrak{sl}(2|1)}^{(a)}\right) =(1,1),\qquad a=1,2,3}
\end{equation}

\subsubsection{Comments on Integral Diagonalisation}

We make three comments concerning the integral congruence diagonalization of
the symmetric Gram matrices $C_{\mathfrak{sl}(2|1)}^{(a)}$.\newline
\textbf{A. Non-unimodularity of the diagonalising matrices.}\newline
Although the three matrices $W_{(a)}$ have integer entries, they are not
unimodular. Indeed,
\begin{equation}
W_{(a)}\in M_{2}(\mathbb{Z}),\qquad \det W_{(1)}=2,\qquad \det W_{(2)}=\det
W_{(3)}=-2
\end{equation}%
Consequently,
\begin{equation}
W_{(a)}\notin GL(2,\mathbb{Z}),\qquad \left \vert \det W_{(a)}\right \vert =2
\end{equation}%
Thus, the transformations $W_{(a)}$ do not define unimodular changes of
basis of the original integral lattices. To make this point precise, let $\{%
\mathbf{\alpha }_{I}\}$ be a basis of the original lattice $\mathbb{L}_{a}$,
with Gram matrix
\begin{equation}
C_{IJ}^{(a)}=\langle \mathbf{\alpha }_{I},\mathbf{\alpha }_{J}\rangle
\end{equation}%
The columns of $W_{(a)}$ define new integral vectors
\begin{equation}
\mathbf{\beta }_{J}=\sum_{I=1}^{2}W_{(a)I}{}^{J}\mathbf{\alpha }_{I}
\end{equation}%
Their Gram matrix is
\begin{equation}
\langle \mathbf{\beta }_{I},\mathbf{\beta }_{J}\rangle
=(W_{(a)}^{T}C^{(a)}W_{(a)})_{IJ}=D_{IJ}^{(a)}
\end{equation}%
where
\begin{equation}
D^{(a)}=%
\begin{pmatrix}
2 & 0 \\
0 & -2%
\end{pmatrix}%
\end{equation}%
Since $W_{(a)}$ is not unimodular, the vectors $\{ \mathbf{\beta }_{1},%
\mathbf{\beta }_{2}\}$ generate a proper sublattice $\mathbb{L}_{a}^{\prime
}\subset \mathbb{L}_{a}$, whose index is $[\mathbb{L}_{a}:\mathbb{L}%
_{a}^{\prime }]=$ $\left \vert \det W_{(a)}\right \vert =2.$ In particular,
the diagonalization does not preserve the original lattice as an integral
lattice, but produces an index-two sublattice. This distinction is also
reflected in the transformation of lattice coordinates. If
\begin{equation}
\mathbf{\alpha }_{J}^{\prime }=W_{(a)I}{}^{J}\mathbf{\alpha }_{I}\quad
\Rightarrow \quad m^{\prime J}=(W_{(a)}^{-1})_{I}{}^{J}m^{I}
\end{equation}%
Although $W_{(a)}$ has integer entries, its inverse does not have integer
entries. Hence, an arbitrary integral coordinate vector $m^{I}$ need not be
mapped to an integral coordinate vector $m^{\prime J}$. This is precisely
why $W_{(a)}$ does not define an automorphism of the original integral
lattice.\newline
The determinant relation
\begin{equation}
\det D_{(a)}=(\det W_{(a)})^{2}\det C^{(a)}\quad \Rightarrow \quad \det
C^{(a)}=\frac{\det D_{(a)}}{(\det W_{(a)})^{2}}=-1
\end{equation}%
Thus, the original lattice is unimodular, whereas the diagonal sublattice
has determinant $-4$ and is therefore not unimodular. Nevertheless, the
integral congruence transformation preserves the integrality and evenness of
the Gram matrix. Indeed, $D_{(a)}$ has integer entries and even diagonal
entries. Furthermore, by Sylvester's law of inertia, the signature is
unchanged under the real invertible congruence transformation:
\begin{equation}
\func{sign}(C^{(a)})=\func{sign}(D_{(a)})=(1,1)
\end{equation}%
Therefore, the diagonalization preserves the signature, integrality and
evenness, but not unimodularity or self-duality.\newline
\textbf{B. Relation with Construction-A code lattices.}\newline
A natural comparison can be made with Construction A, which associates an
integral lattice with a binary linear code. Let
\begin{equation}
\mathcal{C}\subset \mathbb{F}_{2}^{\,2r}
\end{equation}%
be a binary linear code, whose codewords are denoted by
\begin{equation}
c=(c_{1},\ldots ,c_{2r})\quad ,\qquad c_{i}\in \mathbb{F}_{2}
\end{equation}%
The associated Construction-A lattice is
\begin{equation}
\Lambda _{\mathcal{C}}=\left \{ \boldsymbol{x}\in \mathbb{Z}^{2r}\; \middle%
|\; \boldsymbol{x}\bmod2\in \mathcal{C}\right \}
\end{equation}%
With the standard Euclidean bilinear form, the scaled lattice
\begin{equation}
\Lambda _{\mathcal{C}}^{A}=\frac{1}{\sqrt{2}}\Lambda _{\mathcal{C}}
\end{equation}%
is integral and unimodular when the code is self-dual. Additional conditions
on the code are required for the resulting lattice to be even.\newline
\textbf{(a) Link with Narain-CS Theory:} \newline
For a Narain lattice, however, the relevant bilinear form is indefinite. One
must therefore equip the construction with a split-signature metric, for
example
\begin{equation}
\eta =%
\begin{pmatrix}
I_{r} & 0 \\
0 & -I_{r}%
\end{pmatrix}%
\end{equation}%
The corresponding indefinite version of Construction A is then defined using
the pairing induced by $\eta $:
\begin{equation}
\langle \boldsymbol{x},\boldsymbol{y}\rangle _{\eta }=\frac{1}{2}\boldsymbol{%
x}^{T}\eta \boldsymbol{y}\quad ,\qquad \boldsymbol{x},\boldsymbol{y}\in
\Lambda _{\mathcal{C}}
\end{equation}%
For this pairing to define an integral unimodular lattice, the code must
satisfy the appropriate self-duality condition with respect to the binary
bilinear form. Evenness requires the additional condition that
\begin{equation}
\boldsymbol{x}^{T}\eta \boldsymbol{x}\in 4\mathbb{Z}\qquad ,\qquad
\boldsymbol{x}\in \Lambda _{\mathcal{C}}
\end{equation}%
Thus, the binary code must satisfy conditions adapted to the chosen
split-signature quadratic form. In the present two-dimensional example, the
diagonal Gram matrix obtained above is
\begin{equation}
D=%
\begin{pmatrix}
2 & 0 \\
0 & -2%
\end{pmatrix}%
\end{equation}%
At the level of Gram matrices, the scaling $\mathbf{\beta }_{I}\longmapsto $
$\mathbf{\tilde{\beta}}_{I}=$ $\frac{1}{\sqrt{2}}\beta _{I}$ gives
\begin{equation}
\langle \mathbf{\tilde{\beta}}_{I},\mathbf{\tilde{\beta}}_{J}\rangle =\frac{1%
}{2}D_{IJ}=\eta _{IJ}\quad \rightarrow \quad \eta =%
\begin{pmatrix}
1 & 0 \\
0 & -1%
\end{pmatrix}%
,\qquad \det \eta =-1
\end{equation}%
Hence, the scaled diagonal Gram matrix has the unimodular split form
characteristic of the elementary rank-two Narain lattice. It is important,
however, to distinguish this scaling of the Gram matrix from an integral
change of basis. Indeed, the matrices $W_{(a)}$ are replaced by $%
W_{(a)}^{\prime }=\frac{1}{\sqrt{2}}W_{(a)},$ which are no longer integer
matrices. Explicitly,
\begin{equation}
W_{(1)}^{\prime }=\frac{1}{\sqrt{2}}%
\begin{pmatrix}
1 & 1 \\
0 & 2%
\end{pmatrix}%
,\quad W_{(2)}^{\prime }=\frac{1}{\sqrt{2}}%
\begin{pmatrix}
1 & 1 \\
1 & -1%
\end{pmatrix}%
,\quad W_{(3)}^{\prime }=\frac{1}{\sqrt{2}}%
\begin{pmatrix}
0 & 2 \\
1 & 1%
\end{pmatrix}%
\end{equation}%
Consequently, this rescaling cannot be interpreted as an element of $GL(2,%
\mathbb{Z})$. In particular, it does not preserve the original integral
lattice or its charge lattice. It is therefore not, by itself, a legitimate
integral change of basis of compact Chern-Simons gauge fields. Indeed, the
Chern-Simons action
\begin{equation}
\mathcal{S}_{\mathrm{CS}}=\frac{1}{4\pi }\int_{M_{3}}K_{IJ}A^{I}\wedge dA^{J}
\end{equation}%
\textrm{is sensitive to the normalization and periodicities }of the compact
gauge fields. A non-integral rescaling of the gauge fields changes their
global periodicity and the associated charge lattice. Thus, although $%
D\mapsto \eta =D/2$ is a valid rescaling of the Gram matrix, its
implementation in the Chern-Simons theory requires a corresponding
redefinition of the gauge-field normalization and of the allowed charge
lattice.\newline
The connection with Construction-A code lattices should therefore be
understood as a possible lattice construction, subject to the appropriate
code and bilinear-form conditions, rather than as a consequence of the
diagonalization alone.\newline
\textbf{(b) Compact gauge fields and the normalization of the Chern-Simons
action}.\newline
The rescaling of the Gram matrix $D\mapsto \eta =D/2$ requires some care
when interpreted at the level of the Abelian Chern-Simons theory. The reason
is that compact gauge fields carry global information that is not encoded
solely in the local differential-form expression of the action. For a
compact $U(1)$ gauge field $A^{I}$, we adopt the standard normalization
\begin{equation}
A^{I}\longmapsto A^{I}+d\lambda ^{I}\quad ,\qquad \lambda ^{I}\sim \lambda
^{I}+2\pi
\end{equation}%
In this normalization, the holonomy around a closed curve $\gamma $ is
defined modulo $2\pi $,
\begin{equation}
\oint_{\gamma }A^{I}\sim \oint_{\gamma }A^{I}+2\pi n^{I}\quad ,\qquad
n^{I}\in \mathbb{Z}
\end{equation}%
and the Wilson lines are labelled by integer charge vectors $q\in \mathbb{Z}%
^{N}$:
\begin{equation}
W_{q}(\gamma )=\exp \left( iq_{I}\oint_{\gamma }A^{I}\right)
\end{equation}%
Thus, the normalization of the compact gauge fields fixes both the
periodicity lattice of their holonomies and the corresponding electric
charge lattice. Consider a real invertible change of gauge-field variables $%
A=S_{{}}\tilde{A}.$ The Chern-Simons action
\begin{equation}
\mathcal{S}_{\mathrm{CS}}=\frac{1}{4\pi }\int_{M_{3}}K_{IJ}A^{I}\wedge dA^{J}
\end{equation}%
then takes the form
\begin{equation}
\mathcal{S}_{\mathrm{CS}}=\frac{1}{4\pi }\int_{M_{3}}\tilde{K}_{IJ}\text{ }%
\tilde{A}^{I}\wedge d\tilde{A}^{J}\quad ,\qquad \tilde{K}=S^{T}KS
\end{equation}%
Although this transformation is allowed at the level of real-valued
differential forms, preserving the standard compact normalization of all the
gauge fields requires
\begin{equation}
S\mathbb{Z}^{N}=\mathbb{Z}^{N}\quad ,\qquad S\in GL(N,\mathbb{Z})
\end{equation}%
Consequently, only unimodular integral transformations constitute good
changes of basis of the standard compact $U(1)^{N}$ gauge fields. In the
present rank-two example, the diagonal matrix D can be transformed into
\begin{equation}
D=%
\begin{pmatrix}
2 & 0 \\
0 & -2%
\end{pmatrix}%
\quad \rightarrow \qquad \eta =\frac{1}{2}D=%
\begin{pmatrix}
1 & 0 \\
0 & -1%
\end{pmatrix}%
\end{equation}%
at the level of the local Chern-Simons action by introducing the rescaled
fields $A^{I}=\tilde{A}^{I}/\sqrt{2}.$ Indeed,
\begin{equation}
\frac{1}{4\pi }\int_{M_{3}}D_{IJ}A^{I}\wedge dA^{J}=\frac{1}{4\pi }%
\int_{M_{3}}\eta _{IJ}\text{ }\tilde{A}^{I}\wedge d\tilde{A}^{J}
\end{equation}%
However, this rescaling is not an element of $GL(2,\mathbb{Z})$. If the
original fields have the standard $2\pi $-periodic normalization, the
rescaled gauge parameters satisfy
\begin{equation}
\tilde{\lambda}^{I}\sim \tilde{\lambda}^{I}+2\pi \sqrt{2}\,n^{I}\quad
,\qquad n^{I}\in \mathbb{Z}
\end{equation}%
Accordingly, the rescaled fields do not have the standard compact $U(1)$
periodicities. Moreover, the Wilson lines transform according to
\begin{equation}
W_{q}(\gamma )=\exp \left( \frac{i}{\sqrt{2}}q_{I}\oint_{\gamma }\tilde{A}%
^{I}\right)
\end{equation}%
so that the corresponding charge vectors in the rescaled normalization are $%
\tilde{q}=q/\sqrt{2}.$ They are not, in general, integer vectors if the
rescaled fields are independently assigned the standard compact $U(1)$
normalization. Therefore, the transformation $D\mapsto \eta =D/2$ is a valid
rescaling of the local Gram matrix, but it is not an integral change of
basis of the original compact gauge theory. To interpret the resulting
matrix $\eta $ as the Chern-Simons matrix of a theory with standard compact $%
U(1)\times U(1)$ gauge fields, one must also specify the new periodicity
lattice and the corresponding Wilson-line charge lattice. In this sense, the
local quadratic form and the global integral structure of the Chern-Simons
theory must be treated together. \newline
\textbf{C. Bridging the different super Cartan-like Gram matrices}.\newline
Since the three diagonal matrices coincide,
\begin{equation}
D_{(1)}=D_{(2)}=D_{(3)}=%
\begin{pmatrix}
2 & 0 \\
0 & -2%
\end{pmatrix}%
\end{equation}%
one can construct integral transformations relating the three symmetric Gram
matrices $C_{\mathfrak{sl}(2|1)}^{(a)}$. Indeed, the relations
\begin{equation}
W_{(a)}^{T}C_{\mathfrak{sl}(2|1)}^{(a)}W_{(a)}=W_{(b)}^{T}C_{\mathfrak{sl}%
(2|1)}^{(b)}W_{(b)}\quad \Rightarrow \quad C_{\mathfrak{sl}%
(2|1)}^{(b)}=T_{ab}^{T}C_{\mathfrak{sl}(2|1)}^{(a)}T_{ab}
\end{equation}%
where we have set $T_{ab}=W_{(a)}W_{(b)}^{-1}$. \newline
Although the individual matrices $W_{(a)}$ are not unimodular, their
relative transformations $T_{ab}$ are unimodular for the three matrices
considered here. For example,
\begin{eqnarray}
T_{12} &=&W_{(1)}W_{(2)}^{-1}=%
\begin{pmatrix}
1 & 0 \\
1 & -1%
\end{pmatrix}%
,\qquad \det T_{12}=-1  \notag \\
T_{13} &=&W_{(1)}W_{(3)}^{-1}=%
\begin{pmatrix}
0 & 1 \\
1 & 0%
\end{pmatrix}%
,\qquad \det T_{13}=-1 \\
T_{23} &=&W_{(2)}W_{(3)}^{-1}=%
\begin{pmatrix}
0 & 1 \\
-1 & 1%
\end{pmatrix}%
,\qquad \det T_{23}=1  \notag
\end{eqnarray}%
The inverse transformations are also integral and unimodular. Hence,
\begin{equation}
T_{ab}\in GL(2,\mathbb{Z}),\qquad \det T_{ab}=\pm 1.
\end{equation}%
This is an important distinction. While each $W_{(a)}$ maps the original
lattice to an index-two sublattice, the relative transformations $T_{ab}$
are unimodular changes of basis. Therefore, the three Gram matrices $C_{%
\mathfrak{sl}(2|1)}^{(a)}$ describe integrally isometric presentations of
the same even unimodular lattice of signature $(1,1)$.

\subsubsection{Rank-$2r$ Lie Superalgebras $\mathfrak{g}_{2r}^{(n)}$}

For higher ranks, the Chern-Simons level matrix $K_{IJ}$ can be interpreted
as a quadratic pairing between graded simple roots of suitable Lie
superalgebras. In particular, a block matrix of the form
\begin{equation}
K_{IJ}=%
\begin{pmatrix}
0 & \delta _{il} \\
\delta _{kj} & 0%
\end{pmatrix}%
\quad \longleftrightarrow \quad
\begin{pmatrix}
\langle \mathbf{\alpha }_{i},\mathbf{\alpha }_{j}\rangle & \langle \mathbf{%
\alpha }_{i},\mathbf{\alpha }_{l}\rangle \\
\langle \mathbf{\alpha }_{k},\mathbf{\alpha }_{j}\rangle & \langle \mathbf{%
\alpha }_{k},\mathbf{\alpha }_{l}\rangle%
\end{pmatrix}%
\end{equation}%
can be realized as the Gram matrix $K_{IJ}=\langle \mathbf{\alpha }_{I},%
\mathbf{\alpha }_{J}\rangle ,$ where $\{ \mathbf{\alpha }_{I}\}$ is a
collection of graded simple roots and the pairing is the corresponding
invariant symmetric bilinear form.

\paragraph{A. Rank-$2r$ superalgebras $\mathfrak{g}_{2r}^{(n)}$.}

We construct a family of rank-$2r$ Lie superalgebras by taking direct sums
of the rank-two Lie superalgebras $\mathfrak{sl}(2|1)$ and $\mathfrak{sl}%
(1|2)$. For $n=0,\ldots ,r$, we define
\begin{equation}
\mathfrak{g}_{2r}^{(n)}=\mathfrak{sl}(2|1)^{\oplus (r-n)}\oplus \mathfrak{sl}%
(1|2)^{\oplus n}  \label{gn2r}
\end{equation}%
The corresponding product supergroup is
\begin{equation}
G_{2r}^{(n)}=SL(2|1)^{r-n}\times SL(1|2)^{n}
\end{equation}%
Here, the superscript denotes the number of direct product factors, rather
than a tensor-product power. The $2r\times 2r$ unimodular symmetric matrix $%
K_{2r\times 2r}$ introduced in Eq.~(\ref{k2r}) can be expressed as a direct
sum of $r$ rank-two blocks:
\begin{equation}
K_{2r\times 2r}=\underbrace{K_{2\times 2}\oplus \cdots \oplus K_{2\times 2}}%
_{r\  \mathrm{blocks}}  \label{4r}
\end{equation}%
The elementary building block is the hyperbolic matrix
\begin{equation}
K_{2\times 2}=%
\begin{pmatrix}
0 & 1 \\
1 & 0%
\end{pmatrix}%
\equiv U
\end{equation}%
In terms of the rank-two super algebraic Gram matrices, it can be
represented as
\begin{equation}
K_{2\times 2}=K^{(2,+)}=C_{\mathfrak{sl}(2|1)}^{(2)}=-C_{\mathfrak{sl}%
(1|2)}^{(2)}=K^{(2,-)}
\end{equation}%
Consequently, the standard rank-$2r$ matrix can be viewed as the Gram matrix
associated with the direct sum of $r$ copies of $\mathfrak{sl}(2|1)$:
\begin{equation}
K_{2r\times 2r}=\underbrace{K^{(2,+)}\oplus \cdots \oplus K^{(2,+)}}_{r\
\mathrm{blocks}}  \label{2rr}
\end{equation}%
or, equivalently, with $r$ copies of $\mathfrak{sl}(1|2)$:
\begin{equation}
K_{2r\times 2r}=\underbrace{K^{(2,-)}\oplus \cdots \oplus K^{(2,-)}}_{r\
\mathrm{blocks}}  \label{r2r}
\end{equation}%
However, the results obtained for the rank-two superalgebras show that the
elementary block is not unique. Indeed, there are three symmetric
simple-root Gram matrices associated with each of the two rank-two
superalgebras. Using the relation between the two families, these six
possibilities can be organized as
\begin{equation}
K^{(a,+)}=C_{\mathfrak{sl}(2|1)}^{(a)}\quad ,\qquad K^{(a,-)}=-C_{\mathfrak{%
sl}(2|1)}^{(a)}\quad ,\qquad a=1,2,3.
\end{equation}%
Equivalently, the negative-sign representatives can be expressed in terms of
the Gram matrices of $\mathfrak{sl}(1|2)$, with the appropriate ordering of
the simple-root systems.\newline
Thus, if all six elementary matrices are allowed independently in each
rank-two block, one obtains $6^{r}$ possible ordered block-diagonal
presentations:
\begin{equation}
K_{2r\times 2r}^{(s_{1},\ldots ,s_{r})}=K^{(s_{1})}\oplus \cdots \oplus
K^{(s_{r})}\quad ,\qquad s_{i}\in \{1,\ldots ,6\}  \label{sixr}
\end{equation}%
Here, the label $s_{i}$ specifies one of the six elementary Gram matrices in
the $i$-th block.\newline
For a fixed assignment of the superalgebra factors in Eq.~(\ref{gn2r}), only
the three simple-root presentations associated with each chosen factor are
available. Therefore, the number of ordered block-diagonal presentations for
a fixed assignment is $3^{r}$. The larger number
\begin{equation*}
6^{r}
\end{equation*}
is obtained when both signs, or equivalently both rank-two superalgebra
types, are allowed independently in every block.\newline
All these block-diagonal matrices have determinant $(-1)^{r}$ and signature $%
(r,r)$, since each rank-two block has determinant $-1$ and signature $(1,1)$%
. In particular,
\begin{equation}
\det K_{2r\times 2r}^{(s_{1},\ldots ,s_{r})}=\prod_{i=1}^{r}\det
K^{(s_{i})}=(-1)^{r}
\end{equation}

\paragraph{B. Example: Rank-four superalgebras $\mathfrak{g}_{4}^{(n)}$.}

For $r=2$, Eq.~(\ref{gn2r}) gives three possible direct-sum decompositions:
\begin{align}
\mathfrak{g}_{4}^{(0)}& =\mathfrak{sl}(2|1)\oplus \mathfrak{sl}(2|1)  \notag
\\
\mathfrak{g}_{4}^{(1)}& =\mathfrak{sl}(2|1)\oplus \mathfrak{sl}(1|2) \\
\mathfrak{g}_{4}^{(2)}& =\mathfrak{sl}(1|2)\oplus \mathfrak{sl}(1|2)  \notag
\end{align}%
The corresponding supergroups are
\begin{align}
G_{4}^{(0)}& =SL(2|1)\times SL(2|1),  \notag \\
G_{4}^{(1)}& =SL(2|1)\times SL(1|2), \\
G_{4}^{(2)}& =SL(1|2)\times SL(1|2).  \notag
\end{align}%
\textbf{(a) Rank-four Gram matrices for} $\mathfrak{g}_{4}^{(0)}$: Consider
first
\begin{equation}
\mathfrak{g}_{4}^{(0)}=\mathfrak{sl}(2|1)\oplus \mathfrak{sl}(2|1)
\end{equation}%
Each rank-two factor admits three simple-root Gram matrices, denoted by $C_{%
\mathfrak{sl}(2|1)}^{(a)}$, $a=1,2,3$. The corresponding $4\times 4$
block-diagonal matrices are
\begin{equation}
K^{(a,b)}=%
\begin{pmatrix}
C_{\mathfrak{sl}(2|1)}^{(a)} & 0 \\
0 & C_{\mathfrak{sl}(2|1)}^{(b)}%
\end{pmatrix}%
,\qquad a,b=1,2,3
\end{equation}%
Their determinants are
\begin{equation}
\det K^{(a,b)}=\det C_{\mathfrak{sl}(2|1)}^{(a)}\det C_{\mathfrak{sl}%
(2|1)}^{(b)}=1
\end{equation}%
There are therefore nine ordered block-diagonal presentations, corresponding
to the $3\times 3$ possible choices of the two rank-two Gram matrices.
\begin{figure}[tbph]
\begin{center}
\includegraphics[width=12cm]{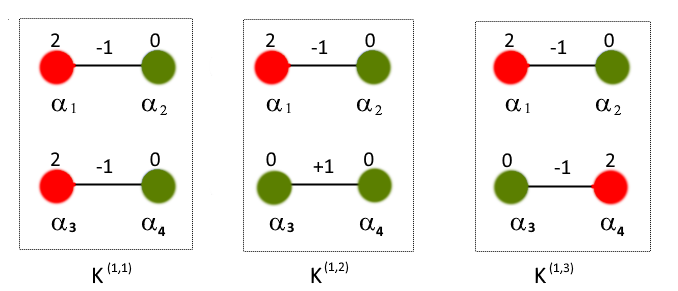}
\end{center}
\par
\vspace{-0.5cm}
\caption{Examples of rank 4 Gram matrices classified by disconnected super
Dynkin diagrams.}
\label{super4r}
\end{figure}
For example, choosing the first block to be $C_{\mathfrak{sl}(2|1)}^{(1)}$,
the three possible choices for the second block give
\begin{equation}
K^{(1,1)}=%
\begin{pmatrix}
2 & -1 & 0 & 0 \\
-1 & 0 & 0 & 0 \\
0 & 0 & 2 & -1 \\
0 & 0 & -1 & 0%
\end{pmatrix}%
,\quad K^{(1,2)}=%
\begin{pmatrix}
2 & -1 & 0 & 0 \\
-1 & 0 & 0 & 0 \\
0 & 0 & 0 & 1 \\
0 & 0 & 1 & 0%
\end{pmatrix}
\label{K11}
\end{equation}%
and
\begin{equation}
K^{(1,3)}=%
\begin{pmatrix}
2 & -1 & 0 & 0 \\
-1 & 0 & 0 & 0 \\
0 & 0 & 0 & -1 \\
0 & 0 & -1 & 2%
\end{pmatrix}
\label{K13}
\end{equation}%
Each matrix is integral and even, with
\begin{equation}
\det K^{(1,b)}=1\quad ,\qquad \func{signature}(K^{(1,b)})=(2,2).
\end{equation}%
The three above rank 4 Gram matrices $K^{(1,1)}$, $K^{(1,2)}$ and $K^{(1,3)}$
are described by the non connected super Dynkin diagrams of the Lie
superalgebra $\mathfrak{g}_{4}^{(0)}=\mathfrak{sl}(2|1)\oplus \mathfrak{sl}%
(2|1)$ depicted by the Figure \textbf{\ref{super4r}}. \newline
\textbf{(b) Other rank 4 Gram matrices for} $\mathfrak{g}_{4}^{(0)}.$

\begin{figure}[tbph]
\begin{center}
\includegraphics[width=12cm]{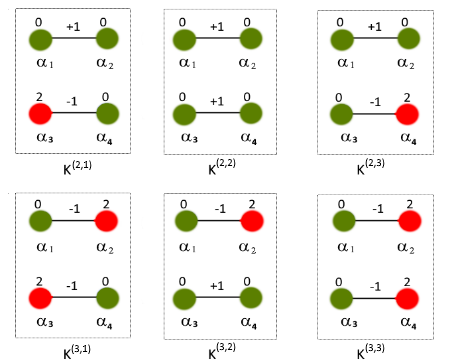}
\end{center}
\par
\vspace{-0.5cm}
\caption{Six other rank 4 Gram matrices classified by disconnected super
Dynkin diagrams of the superalgebra $\mathfrak{g}_{4}^{(0)}$.}
\label{super44}
\end{figure}

Along with the three (\ref{K11}-\ref{K13}), there are also 3+3 other rank 4
Gram matrices constructed out of the superalgebra $\mathfrak{g}_{4}^{(0)}$.
They are given by the 3+3 super Dynkin diagrams of the the Figure \textbf{%
\ref{super4r}}.

\section{Second Application: Rank-$3r$ Lattices}

\label{sec:6}

In this second application, we use the results obtained above for the root
lattices of Lie superalgebras to construct integral lattices of rank $3r$
equipped with non-degenerate symmetric bilinear forms of indefinite
signature. These lattices provide candidate constructions for generalized
Narain-type lattices $\Lambda _{p,q}$, characterized by
\begin{equation}
\func{sign}(K)=(p,q)\quad ,\qquad p+q=3r
\end{equation}%
where $K$ denotes the corresponding Gram matrix.\newline
The case $p\neq q$ is of particular interest here and will be referred to as
the non-diagonal or dis-symmetric case. It is important, however, to
distinguish the rank-$3r$ construction from the ordinary Narain lattice of
rank $2r$, whose signature is $(r,r)$. The latter was studied in the
previous section.

\subsection{Rank-Three Lattices}

At rank three, the bulk Abelian Chern-Simons theory associated with a
lattice of signature $(3-q,q)$ has gauge group
\begin{equation}
U(1)_{L}^{p}\times U(1)_{R}^{q}\quad ,\qquad p+q=3
\end{equation}%
and is characterized by a symmetric integral $3\times 3$ level matrix $K$.%
\newline
A natural algebraic realization is obtained by considering the Lie
superalgebras $\mathfrak{gl}(p|q)$, which admit the decomposition
\begin{equation}
\mathfrak{gl}(p|q)\simeq \mathfrak{gl}(1)\oplus \mathfrak{sl}(p|q)\quad
,\qquad p\neq q
\end{equation}%
Here, the additional $\mathfrak{gl}(1)$ factor accounts for the central
direction, while the $\mathfrak{sl}(p|q)$ factor supplies the graded
simple-root system. For total rank three, we consider the two non-trivial
cases
\begin{equation}
(p,q)=(2,1)\qquad \text{and}\qquad (p,q)=(1,2)
\end{equation}%
The corresponding rank-three Gram matrices are constructed by combining the
central $\mathfrak{gl}(1)$ direction with the simple-root Gram matrices of $%
\mathfrak{sl}(2|1)$ or $\mathfrak{sl}(1|2)$, respectively. Since each of
these rank-two Lie superalgebras admits three distinct simple-root systems
related by odd reflections, we obtain three candidate Gram matrices for each
signature. Thus, the rank-three construction gives three presentations of
signature $(2,1)$ and three presentations of signature $(1,2)$.

\paragraph{A. The case $(p,q)=(2,1)$.}

\begin{figure}[tbph]
\begin{center}
\includegraphics[width=12cm]{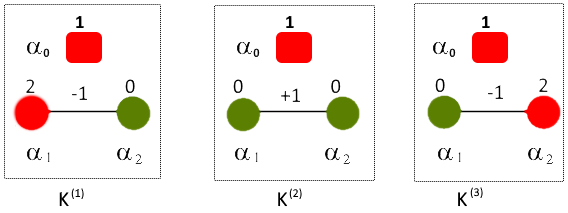}
\end{center}
\par
\vspace{-0.5cm}
\caption{Rank 3 Gram matrices (\protect \ref{68}) classified by disconnected
super Dynkin diagrams of the superalgebra $\mathfrak{gl}(2|1).$}
\label{super71}
\end{figure}

We begin with the rank 3 Lie superalgebra $\mathfrak{gl}(2|1)\simeq
\mathfrak{gl}(1)\oplus \mathfrak{sl}(2|1).$ The Lie sub- superalgebra $%
\mathfrak{sl}(2|1)$ admits three simple-root systems $\Pi _{\mathfrak{sl}%
(2|1)}^{(a)}$, each generated by two simple roots denoted like,
\begin{equation}
\Pi _{\mathfrak{sl}(2|1)}^{(a)}=\left \{ \alpha _{1}^{(a)},\alpha
_{2}^{(a)}\right \} \quad ,\qquad a=1,2,3
\end{equation}%
Using the convention that $p(\alpha )=0$ for an even root and $p(\alpha )=1$
for an odd root, their parity assignments are
\begin{align}
\Pi _{\mathfrak{sl}(2|1)}^{(1)}:& \qquad p(\alpha _{1}^{(1)})=0,\qquad
p(\alpha _{2}^{(1)})=1  \notag \\
\Pi _{\mathfrak{sl}(2|1)}^{(2)}:& \qquad p(\alpha _{1}^{(2)})=1,\qquad
p(\alpha _{2}^{(2)})=1 \\
\Pi _{\mathfrak{sl}(2|1)}^{(3)}:& \qquad p(\alpha _{1}^{(3)})=1,\qquad
p(\alpha _{2}^{(3)})=0  \notag
\end{align}%
Let $\gamma $ denote a generator of the central $\mathfrak{gl}(1)$
direction, normalized such that $\langle \gamma ,\gamma \rangle =1$ and $%
\langle \gamma ,\alpha _{I}^{(a)}\rangle =0.$ The three rank-three Gram
matrices are then
\begin{equation}
K_{\mathfrak{gl}(2|1)}^{(a)}=%
\begin{pmatrix}
1 & 0 & 0 \\
0 &  &  \\[-3mm]
0 &  &
\end{pmatrix}%
\oplus C_{\mathfrak{sl}(2|1)}^{(a)}\quad ,\qquad a=1,2,3
\end{equation}%
They are represeneted by the non connected super Dynkin diagrams depicted by
the Figure \textbf{\ref{super71}}. More explicitly, they are
\begin{eqnarray}
K_{\mathfrak{gl}(2|1)}^{(1)} &=&%
\begin{pmatrix}
1 & 0 & 0 \\
0 & 2 & -1 \\
0 & -1 & 0%
\end{pmatrix}%
,\qquad \det K_{\mathfrak{gl}(2|1)}^{(1)}=-1  \notag \\
K_{\mathfrak{gl}(2|1)}^{(2)} &=&%
\begin{pmatrix}
1 & 0 & 0 \\
0 & 0 & 1 \\
0 & 1 & 0%
\end{pmatrix}%
,\qquad \det K_{\mathfrak{gl}(2|1)}^{(2)}=-1  \label{68} \\
K_{\mathfrak{gl}(2|1)}^{(3)} &=&%
\begin{pmatrix}
1 & 0 & 0 \\
0 & 0 & -1 \\
0 & -1 & 2%
\end{pmatrix}%
,\qquad \det K_{\mathfrak{gl}(2|1)}^{(3)}=-1  \notag
\end{eqnarray}%
Notice that these matrices have the structure (\ref{obey}) namely
\begin{equation}
\mathcal{K}=\left(
\begin{array}{cc}
L & M \\
M^{T} & K%
\end{array}%
\right) \quad ,\quad \det \mathcal{K}=\pm \det \left( L-MK^{-1}M^{T}\right)
\end{equation}%
with $L=1$ and $M=0.$ Observe that for the particular case where the
submatrices are related like $MK^{-1}M^{T}=\xi L$ with integer $\xi \neq $ $%
1,$ we have
\begin{equation}
\det \mathcal{K}=\left( 1-\xi \right) ^{\text{rankL}}\det L
\end{equation}%
Notice also that all the above three matrices $K_{\mathfrak{gl}(2|1)}^{(a)}$
are integral and unimodular, with signature
\begin{equation}
\func{sign}\left( K_{\mathfrak{gl}(2|1)}^{(a)}\right) =(2,1)\quad ,\qquad
a=1,2,3
\end{equation}%
However, they are not even integral lattices. Indeed, for an integral
lattice with Gram matrix $K$, evenness requires
\begin{equation}
\mathbf{m}^{T}K\mathbf{m}\in 2\mathbb{Z},\qquad \forall \mathbf{m}\in
\mathbb{Z}^{3}
\end{equation}%
In the present case, the vector $\mathbf{m}=(1,0,0)^{T}$ has norm
\begin{equation}
\mathbf{m}^{T}K_{\mathfrak{gl}(2|1)}^{(a)}\mathbf{m}=1
\end{equation}%
Thus, the central $\mathfrak{gl}(1)$ direction makes the resulting
unimodular lattice odd. One may attempt to restore evenness by changing the
normalization of the central generator: $\langle \gamma ,\gamma \rangle =2.$
The resulting Gram matrix is
\begin{equation}
\tilde{K}_{\mathfrak{gl}(2|1)}^{(a)}=%
\begin{pmatrix}
2 & 0 & 0 \\
0 &  &  \\[-3mm]
0 &  &
\end{pmatrix}%
\oplus C_{\mathfrak{sl}(2|1)}^{(a)}
\end{equation}%
For example, for the first simple-root system,
\begin{equation}
\tilde{K}_{\mathfrak{gl}(2|1)}^{(1)}=%
\begin{pmatrix}
2 & 0 & 0 \\
0 & 2 & -1 \\
0 & -1 & 0%
\end{pmatrix}%
,\qquad \det \tilde{K}_{\mathfrak{gl}(2|1)}^{(1)}=-2
\end{equation}%
This matrix is even and integral, but it is no longer unimodular.
\begin{equation}
\det \tilde{K}_{\mathfrak{gl}(2|1)}^{(a)}\neq \pm 1
\end{equation}%
The same conclusion holds for the other two simple-root systems. Therefore,
in this rank-three construction, the choice between an odd unimodular
lattice and an even non-unimodular lattice is controlled by the
normalization of the central $\mathfrak{gl}(1)$ direction.

\paragraph{\textbf{B. The case} $(p,q)=(1,2)$.}

In this case, the generalized lattice $\Lambda _{1,2}$ is constructed from
the root lattice associated with the Lie superalgebra $\mathfrak{gl}%
(1|2)\simeq \mathfrak{gl}(1)\oplus \mathfrak{sl}(1|2).$ Since the Lie
superalgebra $\mathfrak{sl}(1|2)$ admits three inequivalent choices of
simple-root systems, denoted by $\Pi _{\mathfrak{sl}(1|2)}^{(a)}$, we obtain
three corresponding Gram matrices, defined by
\begin{equation}
K_{IJ}^{(a)}=\langle \mathbf{\alpha }_{I},\mathbf{\alpha }_{J}\rangle
^{(a)}\quad ,\qquad a=1,2,3
\end{equation}

\begin{figure}[tbph]
\begin{center}
\includegraphics[width=12cm]{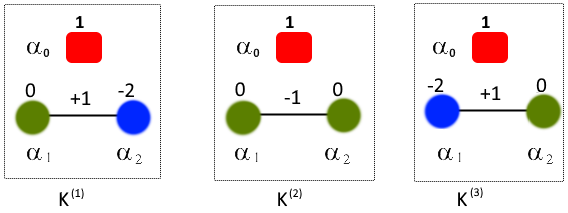}
\end{center}
\par
\vspace{-0.5cm}
\caption{Rank 3 Gram matrices (\protect \ref{618}) classified by disconnected
super Dynkin diagrams of the superalgebra $\mathfrak{gl}(1|2).$}
\label{super72}
\end{figure}
They are represented by the non connected super Dynkin diagrams depicted by
the Figure \textbf{\ref{super72}}. Explicitly, these matrices are
\begin{eqnarray}
K_{\mathfrak{sl}(1|2)}^{(1)} &=&%
\begin{pmatrix}
1 & 0 & 0 \\
0 & 0 & 1 \\
0 & 1 & -2%
\end{pmatrix}%
,\qquad \det K_{\mathfrak{sl}(1|2)}^{(1)}=-1  \notag \\
K_{\mathfrak{sl}(1|2)}^{(2)} &=&%
\begin{pmatrix}
1 & 0 & 0 \\
0 & 0 & -1 \\
0 & -1 & 0%
\end{pmatrix}%
,\qquad \det K_{\mathfrak{sl}(1|2)}^{(2)}=-1  \label{618} \\
K_{\mathfrak{sl}(1|2)}^{(3)} &=&%
\begin{pmatrix}
1 & 0 & 0 \\
0 & -2 & 1 \\
0 & 1 & 0%
\end{pmatrix}%
,\qquad \det K_{\mathfrak{sl}(1|2)}^{(3)}=-1  \notag
\end{eqnarray}%
All three matrices are symmetric, integral and unimodular. Moreover, they
have the same signature,
\begin{equation}
\func{sign}(K_{\mathfrak{sl}(1|2)}^{(a)})=(2,1)\qquad ,\qquad a=1,2,3
\end{equation}%
However, these quadratic forms are odd rather than even: there exist
integral vectors $\mathbf{v}\in \mathbb{Z}^{3}$ such that
\begin{equation}
\mathbf{v}^{T}K_{\mathfrak{sl}(1|2)}^{(a)}\mathbf{v}\notin 2\mathbb{Z}
\end{equation}%
Consequently, although they satisfy the integrality and unimodularity
requirements, they do not define even integral lattices. This distinction is
important when identifying the resulting lattices with generalized Narain
lattices subject to an evenness condition.

\subsection{Rank 3r Lattices}

A direct way to construct higher rank 3r lattices is given by taking tensor
products of supergroups $GL(2|1)$ and $GL(1|2).$ Because these supergroups
have rank 3, it follows that the following r+1 candidates:
\begin{equation}
\mathfrak{G}_{3r}^{\left( n\right) }=GL(2|1)^{r-n}\times GL(1|2)^{n}\quad
,\quad n=0,\ldots ,r
\end{equation}%
with matrix forms
\begin{equation}
K_{\mathfrak{G}_{3r}^{\left( n\right) }}^{\left(
a_{1},...,a_{r-n},b_{1},...,b_{n}\right) }=\underbrace{K_{gl(2|1)}^{\left(
a_{1}\right) }\oplus \ldots \oplus K_{gl(2|1)}^{\left( a_{r-n}\right) }}%
_{r-n}\oplus \underbrace{K_{gl(1|2)}^{\left( b_{1}\right) }\ldots \oplus
K_{gl(1|2)}^{\left( b_{n}\right) }}_{n}
\end{equation}%
\textbf{A. Examples} \textbf{for }$r=2$: For rank 6 lattices, we have the
following supergroups%
\begin{eqnarray}
\mathfrak{G}_{6}^{\left( 0\right) } &=&GL(2|1)^{2}  \notag \\
\mathfrak{G}_{6}^{\left( 1\right) } &=&GL(2|1)\times GL(1|2) \\
\mathfrak{G}_{6}^{\left( 2\right) } &=&GL(1|2)^{2}  \notag
\end{eqnarray}%
and the corresponding $\Lambda _{p,q}$ lattices given by
\begin{eqnarray}
\mathfrak{G}_{6}^{\left( 0\right) } &:&\Lambda _{2,4}=\Lambda _{1,2}\oplus
\Lambda _{1,2}  \notag \\
\mathfrak{G}_{6}^{\left( 1\right) } &:&\Lambda _{3,3}=\Lambda _{1,2}\oplus
\Lambda _{2,1} \\
\mathfrak{G}_{6}^{\left( 2\right) } &:&\Lambda _{4,2}=\Lambda _{2,1}\oplus
\Lambda _{2,1}  \notag
\end{eqnarray}%
Notice that the Gram matrices associated with these lattices can be also
represented by non connected super Dynkin diarams. Notice also that here the
$\Lambda _{3,3}=\Lambda _{1,2}\oplus \Lambda _{2,1}$ is different from%
\begin{equation}
\Lambda _{3,3}=\Lambda _{1,1}\oplus \Lambda _{1,1}\oplus \Lambda _{1,1}
\end{equation}%
which is a unimodular even integer lattice.\newline
\textbf{B. Matrix forms} for r=2:\newline
$\star $ \textbf{Case} $n=0:$ For the case of $\mathfrak{G}_{6}^{\left(
0\right) }=GL(2|1)^{2},$ the matrix form $K_{\mathfrak{g}_{6}^{\left(
0\right) }}^{\left( a_{1},a_{2}\right) }$ is given by
\begin{equation}
K_{\mathfrak{g}_{6}^{\left( 0\right) }}^{\left( a_{1},a_{2}\right) }=\left(
\begin{array}{cc}
K_{gl(2|1)}^{\left( a_{1}\right) } & 0 \\
0 & K_{gl(2|1)}^{\left( a_{2}\right) }%
\end{array}%
\right)
\end{equation}%
$\star $ \textbf{Case} $n=1:$ Here we have%
\begin{equation}
K_{\mathfrak{g}_{6}^{\left( 0\right) }}^{\left( a_{1},b_{1}\right) }=\left(
\begin{array}{cc}
K_{gl(2|1)}^{\left( a_{1}\right) } & 0 \\
0 & K_{gl(1|2)}^{\left( b_{1}\right) }%
\end{array}%
\right)
\end{equation}%
$\star $ \textbf{Case} $n=2:$ Similarly, we have%
\begin{equation}
K_{\mathfrak{g}_{6}^{\left( 0\right) }}^{\left( b_{1},b_{2}\right) }=\left(
\begin{array}{cc}
K_{gl(1|2)}^{\left( b_{1}\right) } & 0 \\
0 & K_{gl(1|2)}^{\left( b_{2}\right) }%
\end{array}%
\right)
\end{equation}

\section{Perspectives and Conclusion}

\label{sec:7}

In this work, we have investigated a constructive framework for establishing
a connection between the root-lattice structures of Lie superalgebras,
generalized Narain compactifications and Abelian Chern-Simons theories in
compact three dimensions. The central idea has been to use the quadratic
forms associated with the root systems of Lie superalgebras as algebraic
building blocks for constructing integral lattices $\Lambda _{p,q}$ of
indefinite signature, which subsequently provide the topological data
underlying the bulk Chern-Simons theory and its associated boundary
conformal field theory.\newline
\begin{equation}
\begin{tabular}{ccccc}
& CS Theory U(1)$^{p}\times $U(1)$^{q}$ & $\leftrightarrow $ & Generalised
Narain $\Lambda _{\left( p,q\right) }$ &  \\
& $\downarrow $ &  & $\downarrow $ &  \\
& \multicolumn{3}{c}{Root-lattice structures of Lie superalgebras gl(p$|$q)}
&
\end{tabular}%
\end{equation}%
A first important aspect of our construction concerns the role of Lie
superalgebra root systems in generating lattice quadratic forms. Starting
from the simple-root systems $\left \{ \mathbf{\alpha }_{I}\right \} $ and
their associated Gram matrices $K_{IJ}=\left \langle \mathbf{\alpha }_{I},%
\mathbf{\alpha }_{J}\right \rangle $, we have explored the possibility of
realizing the lattice data through integral and rational congruence
transformations.%
\begin{equation}
K=W^{T}\eta W\quad ,\quad \text{signature(K)=(p,q) }\quad ,\quad \eta
=I_{p}\oplus \left( -I_{q}\right) \equiv P_{+}-P_{-}
\end{equation}%
In particular, the existence of different simple-root systems, related
through changes of simple-root bases, provides several possible Gram-matrix
descriptions $K^{\left( a\right) }$ of the same underlying superalgebraic
structure $\mathfrak{g}$. This observation offers a useful algebraic
mechanism for generating families of integral quadratic forms and
investigating their signatures, determinants and arithmetic properties.%
\newline
An essential distinction in this analysis is the one between rational
diagonalization and integral equivalence. Although a rational congruence
transformation $D=W^{T}KW$ can reveal the inertia and diagonal structure of
an indefinite quadratic form, it does not necessarily preserve the integral
lattice or its unimodularity ($\det W\neq \pm 1$). Consequently,
integrality, evenness and unimodularity must be examined independently when
identifying a given root lattice with a Narain lattice. These conditions are
particularly important in distinguishing ordinary Narain lattices $\Lambda
_{r,r}$ from more general integral lattices $\Lambda _{p,q}$ associated with
Lie superalgebras.\newline
On the physical side, we have established the connection between these
lattice quadratic forms and Abelian Chern-Simons gauge theories. The Gram
matrix $K_{IJ}=\mathbf{\alpha }_{I}.\mathbf{\alpha }_{J}$ of the underlying
lattice plays the role of the Chern-Simons coupling matrix,
\begin{equation}
\mathcal{S}_{\mathrm{CS}}=\frac{1}{4\pi }\int_{M_{3}}K_{IJ}A^{I}dA^{J}=\frac{%
1}{4\pi }\int_{M_{3}}\boldsymbol{A}d\boldsymbol{A}\quad ,\quad \boldsymbol{A}%
=A^{I}\mathbf{\alpha }_{I}
\end{equation}%
where the number $\left( p+q\right) $ of Abelian gauge fields is determined
by the rank of the corresponding lattice R$_{\mathfrak{gl}\left( p|q\right)
} $. The bulk equations of motion impose the flatness condition $F^{I}=0$,
away from possible sources or topological defects, while the boundary
variation induces a two-dimensional dynamical theory%
\begin{equation}
\mathcal{S}_{\mathrm{edge}}=\frac{1}{4\pi }\int_{\partial M_{3}}\boldsymbol{A%
}\delta \boldsymbol{A}\quad \text{with}\quad d\boldsymbol{A}=0
\end{equation}%
By considering three-dimensional manifolds $M_{3}$ with boundaries $\partial
M_{3}$, particularly solid handlebodies whose boundary surfaces support the
corresponding edge degrees of freedom, we have derived the associated
boundary bosonic action $\mathcal{S}_{\mathrm{edge}}\left[ \boldsymbol{X}%
\right] $ by using the local solution $\boldsymbol{A}=d\boldsymbol{X}$ for
the flatness $d\boldsymbol{A}=0$. The resulting equations of motion $\delta
\mathcal{S}_{\mathrm{edge}}/\delta X^{I}=0$ can be expressed in terms of the
matrix operator
\begin{equation}
\left[ I_{N}\partial _{t}+\upsilon _{+}P^{+}\partial _{x}+\upsilon
_{-}P^{-}\partial _{x}\right] X\quad \text{,}\quad p+q=N\quad \text{and}%
\quad \upsilon _{\pm }=\pm \upsilon
\end{equation}%
describing the propagation of the boundary modes. Its spectral decomposition
separates the right-moving $X_{R}=P^{+}X$ and left-moving $X_{L}=P^{-}X$
sectors and makes explicit the relationship between the signature (p,q) of
the bulk quadratic form $K_{IJ}$ and the chirality of the boundary theory.%
\begin{equation}
\left( \partial _{t}+\upsilon \partial _{x}\right) X_{R}=0\quad \text{,}%
\quad \left( \partial _{t}-\upsilon \partial _{x}\right) X_{L}=0
\end{equation}%
This bulk-boundary correspondence provides a natural interpretation of the
lattice signature (p,q). For a quadratic form K of signature $(p,q)$, the
boundary theory contains $p$ and $q$ chiral bosonic directions of opposite
chirality, respectively. Accordingly, the net chiral imbalance is
characterized by
\begin{equation}
\nu =p-q\qquad ,\qquad c_{L}-c_{R}=p-q
\end{equation}%
with the sign depending on the convention adopted for the orientation and
the assignment of left- and right-moving sectors. Thus, the signature
difference of the root-lattice quadratic form determines the gravitational
anomaly index of the boundary theory.\newline
Our analysis also suggests several extensions beyond the conventional
balanced Narain construction. In particular, the study of rank-three
root-lattice building blocks associated with $\mathfrak{gl}(2|1)$ and $%
\mathfrak{gl}(1|2)$ illustrates how Lie superalgebras can generate
unimodular integral quadratic forms with non-balanced signatures. Their
different simple-root systems provide additional possibilities for
constructing higher-rank block-diagonal forms. However, the distinction
between odd and even integral lattices remains essential: unimodularity
alone \emph{does not guarantee the} \emph{evenness} required in the standard
bosonic Narain construction. Odd unimodular forms naturally lead to a
different class of lattice theories, for which spin Chern-Simons structures
may be relevant.\newline
Several directions deserve further investigation. First, it would be
interesting to develop a systematic classification of the root-lattice Gram
matrices of Lie superalgebras according to their signature, determinant,
parity and integral equivalence classes. Such a classification could provide
a more general criterion for identifying which super algebraic constructions
lead to even unimodular Narain lattices and which instead define odd or
non-unimodular generalizations.\newline
Second, the boundary theory deserves a more detailed investigation,
particularly concerning the realization of its fermionic current algebra,
the associated Kac-Moody levels and the consistency conditions imposed by
anomaly cancellation. In this context, one should distinguish the
gravitational anomaly coefficient, determined by the signature of the
Chern-Simons matrix, from the gauge anomaly coefficient, which depends on
the charges of the boundary fermions and their representations. Likewise,
the interpretation of the signature index as a first Chern number requires
additional topological data, such as a nontrivial background gauge bundle or
a quantized magnetic flux, and does not follow from the signature alone.%
\newline
Finally, extending the construction to higher-genus boundary surfaces and
more general handlebody topologies may provide a useful setting for studying
the interplay between lattice arithmetic, bulk topological sectors and
boundary conformal field theories. The role of nontrivial Wilson lines,
topological defects and background gauge fields could also lead to a richer
description of the topological sectors and their associated boundary
responses.\newline
In conclusion, the present framework establishes Lie superalgebra root
lattices as a useful algebraic starting point for constructing and studying
Narain-Chern-Simons systems. It brings together three complementary
structures:

$\bullet $ the arithmetic properties of indefinite lattices,

$\bullet $ the topological dynamics of Abelian Narain-Chern-Simons gauge
fields; and

$\bullet $ the chiral conformal dynamics of their boundary degrees of
freedom. \newline
This perspective provides a constructive route towards exploring generalized
lattice conformal field theories and their topological realizations, while
opening new possibilities for investigating the role of Lie superalgebras in
the bulk-boundary correspondence.

\end{document}